\pdfoutput=1
\documentclass[11pt,a4paper]{article}

\usepackage[utf8]{inputenc}
\usepackage[T1]{fontenc}
\usepackage{lmodern}
\usepackage[margin=1.0in]{geometry}
\usepackage{amsmath,amssymb,amsfonts,bm,mathtools}
\usepackage{slashed}
\usepackage{graphicx}
\usepackage{booktabs}
\usepackage{array}
\usepackage{xcolor}
\usepackage{cite}
\usepackage{microtype}
\usepackage[
  colorlinks=true,
  linkcolor=blue!60!black,
  citecolor=teal!70!black,
  urlcolor=blue!60!black,
  pdftitle={Finite Temperature Axion Electrodynamics, Dyons, and Anomalies in Topological Insulators},
  pdfauthor={Claudio Coriano and Rajesh R. Parwani}
]{hyperref}

\numberwithin{equation}{section}

\newcommand{\Tr}{\operatorname{Tr}}
\newcommand{\tr}{\operatorname{tr}}
\newcommand{\sgn}{\operatorname{sgn}}
\newcommand{\re}{\operatorname{Re}}

\newcommand{\dd}{\mathrm{d}}
\newcommand{\ee}{\mathrm{e}}
\newcommand{\ii}{\mathrm{i}}
\newcommand{\eff}{\mathrm{eff}}
\newcommand{\stat}{\mathrm{stat}}
\newcommand{\bulk}{\mathrm{bulk}}
\newcommand{\surf}{\mathrm{surf}}
\newcommand{\CS}{\mathrm{CS}}
\newcommand{\gCS}{\mathrm{gCS}}
\newcommand{\BZ}{\mathrm{BZ}}
\newcommand{\LLL}{\mathrm{LLL}}
\newcommand{\img}{\mathrm{img}}

\begin{document}

\begin{titlepage}
\thispagestyle{empty}
\vspace*{0.6cm}

\begin{center}
{\LARGE\bfseries
Finite Temperature Axion Electrodynamics,\\[0.35em]
Dyons, and Anomalies in Topological Insulators
}

\vspace{1.1cm}

{\large\bfseries Claudio Corian\`o$^{1,2,3}$ and Rajesh R. Parwani$^{1}$}

\vspace{0.55cm}

{\itshape\small
$^{1}$Dipartimento di Matematica e Fisica ``Ennio De Giorgi'', Universit\`a del Salento,\\
Via Arnesano, 73100 Lecce, Italy\\[0.25em]
$^{2}$INFN Sezione di Lecce, Via Arnesano, 73100 Lecce, Italy\\[0.25em]
$^{3}$CNR-Nanotec, Istituto di Nanotecnologia, Centro Ecotekne, 73100 Lecce, Italy
}
\end{center}

\vspace{0.6cm}

\begin{abstract}
\noindent
We derive the finite-temperature static surface Hall conductivity and charge penetration profile of a three-dimensional topological or axion insulator with a uniform complex bulk Dirac mass of modulus $|m|$ and phase $\theta$, occupying a half-space. In a perpendicular static magnetic field, all higher Landau levels cancel identically under an anticommuting unitary symmetry that preserves the vacuum boundary condition, while the remaining lowest Landau level maps unitarily onto the lowest partial wave of a relativistic Dirac magnetic monopole at boundary angle $-\theta$. At nonzero temperature the static effective axion angle is a smooth $2\pi$-periodic function of $\theta$, governed by the same thermal function as the induced charge of a Dirac monopole. The response crosses over from linear thermal smoothing near $\theta = \pi$, when the surface mass is small compared with the thermal energy and the bulk remains gapped, to a global $\sin\theta$ law above the bulk mass scale. Finite-bandwidth slab calculations reproduce these features qualitatively, with appreciable corrections to the continuum amplitude. We place these results alongside cubic anomaly inflow, vacuum-cavity shell neutrality, and flat-boundary spatial compactification. Because static and dynamical responses separate as temperature rises, we identify the conditions required for a comparison of static capacitive St\v{r}eda charging and low-frequency optical Faraday or Kerr rotation.
\end{abstract}

\vspace{0.35cm}

\vfill
\end{titlepage}

\clearpage
\setcounter{page}{2}
{\footnotesize\tableofcontents}
\clearpage

\section{Introduction}
\label{sec:intro}

Topological quantum field theories and quantum anomalies, originally discovered in high-energy particle physics, have found concrete realizations in three-dimensional (3D) topological insulators (TIs) and magnetic axion insulators \cite{QiHughesZhang2008,EssinMooreVanderbilt2009,LiWangQiZhang2010,Witten2016,SekineNomura2021}. The role of axial, gravitational, and global anomalies in condensed matter is reviewed in Ref.~\cite{AroucaCappelliHansson2022}. At long wavelengths and zero temperature, the electromagnetic response of a gapped 3D time-reversal-invariant topological insulator is governed by \emph{axion electrodynamics} \cite{Wilczek1987}, in which the conventional Maxwell action is augmented by a topological $\theta$-term:
\begin{equation}
S_{\mathrm{EM}} = \int \dd^4x \left[ -\frac{1}{4} F_{\mu\nu} F^{\mu\nu} + \frac{e^2}{16\pi^2}\,\theta(x)\,F_{\mu\nu}\tilde{F}^{\mu\nu} \right],
\label{eq:intro_axion_action}
\end{equation}
The dual field-strength tensor\footnote{We use natural units $\hbar = c = k_B = 1$ in formal field-theoretic derivations (so $h = 2\pi$ and $\alpha = e^2/(4\pi)$ in Heaviside--Lorentz units), and restore $\hbar$, $c$, $v_F$, and $k_B$ explicitly whenever presenting condensed-matter transport formulas and experimental estimates.} is defined by
\begin{equation*}
\tilde{F}^{\mu\nu} = \frac{1}{2}\epsilon^{\mu\nu\rho\sigma}F_{\rho\sigma}.
\end{equation*} On a closed oriented four-dimensional spin manifold, the Pontryagin number 
\begin{equation*}
\frac{e^2}{16\pi^2}\int \dd^4x\,F_{\mu\nu}\tilde{F}^{\mu\nu}
\end{equation*}
is quantized in integers (while on a general $\mathrm{spin}^c$ manifold with a $\mathrm{spin}^c$ connection, the combined electromagnetic and gravitational topological density integrates to an integer by the Atiyah--Singer index theorem \cite{Witten2016}), rendering the quantum partition function invariant under shifts $\theta \to \theta + 2\pi$. Because both time reversal $\mathcal{T}$ and spatial inversion $\mathcal{P}$ reverse the sign of $\mathbf{E}\cdot\mathbf{B}$ and hence map $\theta \to -\theta \pmod{2\pi}$, any insulator respecting either $\mathcal{T}$ or $\mathcal{P}$ must carry a quantized axion angle: $\theta = 0$ for a trivial band insulator, or $\theta = \pi \pmod{2\pi}$ for a strong 3D topological insulator. When both $\mathcal{T}$ and $\mathcal{P}$ are broken---for instance, by suitable antiferromagnetic order lacking combined time-reversal-plus-translation symmetry---the bulk axion angle $\theta$ can depart continuously from $\{0,\pi\}$ across the circle $(-\pi, \pi]$ \cite{LiWangQiZhang2010,SekineNomura2021}.

Related anomaly-based response theories have been developed for Weyl semimetals. Their axionic electrodynamics and Callan--Harvey boundary cancellation were analyzed in Ref.~\cite{GoswamiTewari2013}, and anomaly-induced charge and energy transport in Ref.~\cite{Landsteiner2014}. Axial-field formulations and fermionic dualities for interacting Weyl semimetals were developed in Ref.~\cite{GrushinPalumbo2020}. A distinct trace-anomaly contribution to transverse thermoelectric response was studied in Ref.~\cite{ChernodubCortijoVozmediano2018}. The relation between the axial anomaly pole, collective chiral density waves, and a local bosonic effective action was developed in Ref.~\cite{MottolaSadofyev2021}. An effective theory of collective axion dynamics in Weyl semimetals, with explicit anomaly matching, was subsequently developed in Ref.~\cite{MottolaSadofyevStergiou2024}. These collective fields describe dynamical degrees of freedom rather than the prescribed static mass phase used in the present gapped half-space problem.

One of the central consequences of the $\theta$-term in relativistic quantum field theory is the \emph{Witten effect} \cite{Witten1979}. A Dirac magnetic monopole \cite{Dirac1931,WuYang1975} of magnetic charge $g$ satisfies the Dirac quantization condition
\begin{equation*}
2q \equiv eg/(2\pi) \in \mathbb{Z}
\end{equation*}
or $q = eg = n/2$ in Gaussian units. Immersed in a vacuum with axion angle $\theta$, it binds a fractional electric charge
\begin{equation}
Q(0) = -e\left(\frac{\theta}{2\pi} + n\right)(2q), \qquad n \in \mathbb{Z},
\label{eq:intro_witten}
\end{equation}
converting the magnetic monopole into a \emph{dyon}. At the fermionic microscopic level, Eq.~\eqref{eq:intro_witten} arises from vacuum polarization of massive Dirac electrons in the monopole background \cite{KazamaYangGoldhaber1977,Goldhaber1977,GoldstoneWilczek1981,Yamagishi1983,NiemiSemenoff1986}: the radial Dirac Hamiltonian in the lowest angular momentum channel $j = |q| - \frac{1}{2}$ requires a one-parameter family of self-adjoint boundary conditions at the monopole core parameterized by $\theta$, which is unitarily equivalent via a chiral rotation to a bulk complex Dirac mass 
\begin{equation*}
m = m_4 + \ii m_5 = |m|\,\ee^{\ii\theta}
\end{equation*}
with a fixed $\mathcal{CP}$-preserving core boundary condition. At zero temperature, the induced charge $Q(\theta, T=0)$ is therefore a $2\pi$-periodic \emph{sawtooth} function of $\theta$: it varies linearly as $-e(2q)\theta/(2\pi)$ for $\theta \in (-\pi, \pi)$ and suffers a sharp discontinuity of magnitude $2qe$ at the $\mathcal{CP}$-even point $\theta = \pm\pi$, where a localized mid-gap bound state crosses zero energy ($E_b = 0$).

The finite-temperature induced charge of a Dirac monopole was first obtained in Ref.~\cite{CorianoParwaniMonopole}. Evaluating the Matsubara trace over both the localized bound state and the continuum scattering states in the $j = |q|-\frac{1}{2}$ partial wave yielded the closed-form series
\begin{equation}
Q(T) = -\frac{e x}{\pi}(2q)\sin\theta \sum_{n=0}^{\infty} \frac{1}{(2n+1)^2 + x^2 + x\cos\theta\sqrt{(2n+1)^2 + x^2}}, \qquad x = \frac{M}{\pi T}.
\label{eq:intro_cp}
\end{equation}
This formula displays the thermal smoothing of the charge discontinuity. For any nonzero temperature $T > 0$, thermal fluctuations smooth the discontinuity at $\theta = \pm\pi$, turning $Q(T)$ into an analytic, strictly $2\pi$-periodic function vanishing at $\theta = 0$ and $\theta = \pi$. At high temperature ($T \gg M$), the linear $\theta$-dependence of Eq.~\eqref{eq:intro_witten} turns into a pure harmonic sine law suppressed as $1/T$,
\begin{equation}
Q(T) \simeq -\frac{e M}{8 T}(2q)\sin\theta \qquad (T \gg M).
\label{eq:intro_cp_highT}
\end{equation}
The spatial polarization cloud around the monopole is compressed within the thermal Compton wavelength, decaying asymptotically as 
\begin{equation*}
\rho(r) \sim r^{-2}\exp\bigl(-2r\sqrt{M^2+\pi^2 T^2}\bigr).
\end{equation*} The induced monopole charge \eqref{eq:intro_cp} was subsequently confirmed in Ref.~\cite{DunneFeinberg2000} by a different method based on the $s$-wave diagonal resolvent. That work also derived the corresponding finite-temperature $\mathcal{CP}$-odd effective action in a constant temporal background $A_0$. As also shown in Ref.~\cite{GoldhaberParwaniSingh1996}, the detailed finite-temperature angular dependence of a magnetic monopole is sensitive to the microscopic core structure and fermion multiplet content (for example, an isodoublet coupled to a point-like 't~Hooft--Polyakov monopole yields $\sin 2\theta$ and $(M/T)^2$ scaling at high $T$).

Three-dimensional topological and axion insulators provide a condensed-matter arena where the Dirac mass $|m|$ is not the $0.511\,\mathrm{MeV}$ electron mass ($\sim 6 \times 10^9\,\mathrm{K}$), but an engineered band-inversion scale of order
\begin{equation*}
|m| \sim 1\text{--}150\,\mathrm{meV}.
\end{equation*}
The full bulk band gap is
\begin{equation*}
E_g = 2|m| \sim 2\text{--}300\,\mathrm{meV},
\end{equation*} corresponding to $\sim20\text{--}3500\,\mathrm K$. Translating Eq.~\eqref{eq:intro_cp} into the physics of topological insulators, however, requires clarifying several conceptual and technical points, as well as separating genuinely new bulk-plus-boundary results from prior monopole, zero-temperature half-space, and $(2+1)$-dimensional Dirac surface formulas.

Two distinct condensed-matter phenomena are often grouped together under ``dyons in topological insulators.'' When a point electric charge $q_e$ is placed in vacuum in front of a gapped TI surface \cite{QiLiZangZhang2009}, its tangential electric field drives a circular surface Hall current vortex 
\begin{equation*}
\mathbf{J}_{\surf} = \sigma_{xy}\,\mathbf{E}_\parallel\times\hat{\mathbf{z}}
\end{equation*}
whose vacuum magnetic field mimics an \emph{image magnetic monopole} $g_{\img} \propto \sigma_{xy} q_e$ inside the insulator, accompanying the dielectric image electric charge; conversely, an external magnetic monopole outside a flat TI surface induces a surface Hall charge density $\rho_{\surf} = \sigma_{xy} B_z$. By contrast, inserting a magnetic monopole into the \emph{bulk} of a 3D topological insulator \cite{RosenbergFranz2010} binds a Jackiw--Rebbi-like zero mode \cite{JackiwRebbi1976} and supports a bulk dyon branch of fractional electric charge $Q = \pm e/2 \pmod{e}$ with a specified zero-mode occupation. A regulated zero-temperature core construction is analyzed in Ref.~\cite{MonopoleCore2023}; its solenoid-end protocol provides a flux--charge analogue with a return-flux path. An artificial-monopole geometry in a topological-insulator film was also proposed in Ref.~\cite{RosenbergFranz2010} as a route to testing fractional monopole charge. We place both realizations in a unified framework and formulate Callan--Harvey anomaly inflow \cite{CallanHarvey1985} on a compact \emph{cubic} topological insulator $V = [0,L]^3$. We show how the bulk $\theta$-term descends to a closed-boundary $(2+1)$-dimensional Chern--Simons action summed over the six cubic faces, how the gauge-invariant Atiyah--Patodi--Singer $\eta$-invariant combines with the bulk $\theta = \pi$ action via the APS index theorem to restore time-reversal invariance without adding a separate boundary Chern--Simons phase, how careful Pauli--Villars regularization of the gapped surface cone avoids double-counting the half-integer level, and how a tilted external magnetization (e.g., along a cubic body diagonal) gaps all six faces while producing a closed loop of chiral one-dimensional hinge modes \cite{Schindler2018}.

Our main new theoretical contribution consists of three connected results for a $(3+1)$-dimensional topological/axion insulator half-space in a perpendicular static magnetic field: the exact cancellation of all higher Landau levels ($N \ge 1$), the unitary isomorphism mapping the remaining $N = 0$ lowest Landau level onto the Dirac monopole channel of Refs.~\cite{CorianoParwaniMonopole,DunneFeinberg2000}, and the resulting finite-temperature static surface Hall response and spatial charge profile. At zero temperature, the connection between four-dimensional bag or chiral-bag boundary conditions (including thin domain walls and half-space coordinate-space polarization tensors with axial masses) and induced $(2+1)$-dimensional electromagnetic and gravitational boundary Chern--Simons levels has already been established in Refs.~\cite{KurkovVassilevich2017,KurkovVassilevich2018,FialkovskyKurkovVassilevich2019,MateosGuilarteVassilevich2019}. In particular, Ref.~\cite{FialkovskyKurkovVassilevich2019} analyzed Dirac fermions in a half-space with MIT bag boundary conditions and general scalar and axial masses $(m_4,m_5)$ at $T=0$ and $B=0$. Integrating their physical nonlocal polarization kernel over the boundary gives the complete linear angular Hall response, as shown in Section~\ref{sec:three_regimes}. Their renormalized action also contains a local quarter-level Pauli--Villars contact term, so a comparison requires matching the electromagnetic reference and surface orientation. Here we work at nonzero temperature in a perpendicular magnetic field $\mathbf{B} = B\hat{\mathbf{z}}$. Modeling a 3D massive Dirac fermion with uniform bulk complex mass 
\begin{equation*}
m = m_4 + \ii m_5 = |m|\,\ee^{\ii\theta}
\end{equation*}
occupying $z<0$ and interfaced with trivial vacuum ($m_4\to+\infty$, $m_5=0$) at $z>0$, we work at $\mu=0$ without an electrostatic potential. Equation~\eqref{eq:higher_LL_sym} then pairs all higher Landau levels ($N\geq1$) under an anticommuting unitary symmetry
\begin{equation*}
\mathcal{U} = \tau_y \otimes \sigma_x
\end{equation*}
preserving the boundary condition. The $N = 0$ lowest Landau level is defined on the depth coordinate $r = -z \in [0,\infty)$ with vacuum boundary condition
\begin{equation*}
\ii\alpha_z\beta\psi(0) = +\psi(0).
\end{equation*}
It maps unitarily onto the $j=|q|-\frac12$ radial monopole channel in the $q>0$ convention at boundary angle $-\theta$, with the Landau-level area degeneracy $|eB|/(2\pi)$ replacing $2|q|$. The boundary Green's function, paralleling the monopole resolvent of Ref.~\cite{DunneFeinberg2000}, gives the charge profile at positive depth. For a nonvanishing response its asymptotic decay length is
\begin{equation*}
\xi_T = (2\sqrt{|m|^2+\pi^2 T^2})^{-1}
\end{equation*}
at $T>0$. Its depth integral gives the ultraviolet-finite static St\v{r}eda coefficient \cite{Streda1982}, governed by a dimensionless, strictly $2\pi$-periodic effective angle:
\begin{equation}
\begin{aligned}
\sigma_{xy}^{\stat}(\theta, T) &= \frac{e^2}{2\pi h}\,\theta_{\eff}^{\stat}(\theta, T), \\
\theta_{\eff}^{\stat}(\theta, T) &= 2x\sin\theta \sum_{n=0}^{\infty} \frac{1}{(2n+1)^2 + x^2 + x\cos\theta\sqrt{(2n+1)^2 + x^2}},
\end{aligned}
\label{eq:intro_main_result}
\end{equation}
with $x = |m|/(\pi T)$. Thus the monopole series of Ref.~\cite{CorianoParwaniMonopole}, and subsequently confirmed in the real-energy representation of Ref.~\cite{DunneFeinberg2000}, governs the static surface response of a topological insulator half-space with a uniform complex Dirac mass. This result accounts simultaneously for the localized surface bound state (when $\cos\theta < 0$) and the full $(3+1)$-dimensional bulk scattering continuum. Near the topological insulator point $\theta = \pi$ ($m_4 < 0$, small $|m_5| \ll |m|$), in the mid-gap temperature window $|m_5| \ll T \ll |m|$, Eq.~\eqref{eq:intro_main_result} reduces to the standard $(2+1)$-dimensional surface $\tanh$ response together with a continuum offset $-\epsilon = \theta - \pi$,
\begin{equation}
\theta_{\eff}^{\stat}(\pi - \epsilon, T) = \pi\tanh\!\left(\frac{|m|\sin\theta}{2T}\right) - \epsilon + \mathcal{O}\!\left(\epsilon\,\ee^{-|m|/T}\right) \;\xrightarrow{\;|m_5|\ll T \ll |m|\;}\; \frac{\pi|m|}{2T}\sin\theta.
\end{equation}
Because $|\pi - \theta| \ll 1$ throughout this mid-gap regime, $\sin\theta$ cannot be distinguished from linear $\pi - \theta$ there: what is probed below the bulk gap is the thermal smoothing of the $\theta = \pi$ jump governed by the standard surface $\tanh(m_5/2T)$ law. By contrast, probing the genuine global $\sin\theta$ harmonic dependence across the full circle $\theta \in [-\pi, \pi]$ requires the high-temperature regime $T \gtrsim |m|$, where continuum scattering states cancel half of the bound-state prefactor and produce 
\begin{equation*}
\theta_{\eff}^{\stat}(\theta, T) \simeq (\pi|m|/4T)\sin\theta.
\end{equation*}

Finite-temperature topological response requires a distinction between its kinematic channels and its global gauge dependence, because temperature breaks the zero-temperature universality. Static electrostatic and magnetostatic observables ($\omega = 0, \mathbf{q} \to 0$) obey Eq.~\eqref{eq:intro_main_result} ($\sim T^{-1}$), whereas the clean-limit homogeneous Hall conductivity and terahertz optical rotation ($\mathbf{q} = 0, \omega \to 0$) are governed by the standard $(2+1)$-dimensional Berry-curvature integral and exhibit a logarithmic enhancement $\propto (|m_5|/T)\ln(2T/|m_5|)$. Meanwhile, a \emph{smooth} bulk domain wall ($W \gg |m|^{-1}$) has a $\theta$-independent static one-loop susceptibility $G(|m|/T)$ decaying quadratically as $(|m|/T)^2$; we clarify how this coexists with the $T$-independence of the global Fujikawa index through Euclidean electric Landau levels. 

Anomaly-pole descriptions of nonlocal effective actions are established for the parity-even $TJJ$ trace anomaly \cite{GiannottiMottola2009,ArmillisCorianoDelleRose2010,ArmillisCorianoDelleRoseQCD2010} and for correlators of vector and axial currents \cite{ArmillisCorianoDelleRose2009,CorianoLionettiMaglio2023}. Conformal-anomaly contributions to thermodynamics have also been studied through the $TTT$ vertex, which generates pressure anisotropy in a temperature-inhomogeneous gas of charged massless particles \cite{ChernodubCorianoMaglio2020}. In the distinct parity-odd gravitational channel, the nonlocal 
\begin{equation*}
\langle T_{\mu\nu} T_{\rho\sigma} J_5^\lambda\rangle
\end{equation*}
anomaly-pole representation \cite{CorianoLionettiMaglio2024} reproduces the cancellation with the local gravitational $\theta$-term in the massless limit. The electromagnetic and gravitational response framework was developed in Ref.~\cite{RyuMooreLudwig2012}, while the relation between thermal transport, geometry, and anomalies is reviewed in Ref.~\cite{ChernodubEtAl2022}. We retain the distinction between the gravitational Chern--Simons action and uniform thermal Hall transport emphasized in Ref.~\cite{Stone2012}, and use the energy-magnetization formula of Ref.~\cite{QinNiuShi2011} to obtain the crossover from the quantized $c = \frac{1}{2}$ low-$T$ slope to a temperature-independent mid-gap plateau
\begin{equation*}
\kappa_{xy} \to (k_B\ln 2/h)m_5.
\end{equation*}

We also examine finite-temperature temporal holonomy dependence by introducing a constant Polyakov-loop twist 
\begin{equation*}
\alpha = \int_0^\beta e A_4\,\dd\tau \in [-\pi, \pi],
\end{equation*} building directly on Refs.~\cite{DunneLeeLu1997,DeserGriguoloSeminara1997,FoscoRossiniSchaposnik1997,DunneFeinberg2000}. Averaging the shifted Matsubara series over the holonomy twist converts the discrete Matsubara sum into the continuous zero-temperature frequency integral (also following directly in two lines from the spectral effective action of Ref.~\cite{DunneFeinberg2000}):
\begin{equation}
\frac{1}{2\pi}\int_{-\pi}^{\pi}\dd\alpha\;\theta_{\eff}^{\stat}(\theta, x; \alpha) = \theta \qquad \forall\; x = \frac{|m|}{\pi T} \in (0,\infty),\quad \theta \in (-\pi,\pi).
\label{eq:intro_sum_rule}
\end{equation}
We determine the large-gauge winding of the isolated induced boundary contribution, distinguished from the complete regulated determinant, and derive how a spherical TI shell with matched trivial-vacuum cavity and exterior boundary conditions achieves exact cancellation of its $\mathcal{CP}$-odd charge,
\begin{equation*}
Q_{\mathrm{core}}(\alpha) + Q_{\surf}(\alpha) = 0
\end{equation*}
and large-gauge closure wherever the determinant is defined. The isolated half-line formulas require a limiting prescription at a zero mode. General monopole cores can have different boundary data, and a cube without a monopole requires the complete closed-boundary charge accounting.

Finally, because heating a crystal above its bulk mass scale introduces strong 3D Debye screening and eventually activates heavy lattice doublers, we examine both lattice regularization and zero-temperature geometric routes to $\sin\theta$ modulation. Using the Euclidean $\mathrm{SO}(3)$ symmetry of the flat half-space Dirac operator and boundary condition 
\begin{equation*}
\gamma_3^E\psi|_{z=0} = +\psi|_{z=0},
\end{equation*} we map inverse temperature onto a compactified spatial boundary circumference $L$ with antiperiodic boundary conditions, 
\begin{equation*}
\beta = (k_B T)^{-1} \longleftrightarrow L/(\hbar v_F),
\end{equation*} with the gauge sources and spin structure transformed together. This gives a response coefficient $\mathcal K_L$ for the flat quotient; the physical component on the $+z$ face is $\sigma_{yx}=-\mathcal K_L$. The global $\sin\theta$ dependence is a leading small-circumference asymptote. Cylindrical TI nanowires \cite{BardarsonBrouwerMoore2010,ZhangVishwanath2010} provide only a conjectured approximation to the near-$\pi$ surface regime: their curved, finite radial geometry is not the flat quotient, and their controlled planar limit cannot reach the global small-circumference regime. Uniform circumferential gapping requires a suitable bulk mass or radial surface texture. The induced circulating current would be probed through its axial magnetic moment rather than a four-terminal Hall voltage. We also study the 3D cubic Wilson--Dirac lattice model at zero and nonzero temperature, finding qualitative thermal smoothing and periodic angular structure with finite-bandwidth corrections. The experimental perspective identifies the mass control, screening and geometric requirements for field-induced charging and its comparison with optical response.

Section~\ref{sec:cubic_inflow} fixes our Dirac conventions and analyzes Callan--Harvey anomaly inflow, surface regularization, and chiral hinge modes on a cubic topological insulator. Section~\ref{sec:dyon_review} reviews the finite-temperature Dirac dyon calculation of Ref.~\cite{CorianoParwaniMonopole}, discusses core model dependence following Ref.~\cite{GoldhaberParwaniSingh1996}, and connects it to bulk monopoles in crystalline axion insulators \cite{RosenbergFranz2010}. Section~\ref{sec:exact_duality} proves the unitary isomorphism between the 3D TI half-space lowest Landau level and the monopole channel (with the relative sign $\theta \leftrightarrow -\theta$), constructs the exact boundary Green's function, and maps out the thermal regimes. Section~\ref{sec:limits_holonomy} computes the smooth bulk 1-loop susceptibility, resolves the order-of-limits issue with the Fujikawa index, contrasts static and clean-limit homogeneous responses, and analyzes finite-$T$ large gauge invariance via the holonomy twist-averaging identity. Section~\ref{sec:geometric_lattice} develops the zero-temperature Euclidean $\mathrm{SO}(3)$ spatial-compactification map, analyzes its conjectured approximate cylindrical nanowire realization and limitations, and presents zero- and finite-temperature 3D cubic Wilson--Dirac lattice calculations. Section~\ref{sec:grav_ttj5} examines the gravitational axion response, the $\langle TTJ_5\rangle$ anomaly-pole matching, and the finite-temperature surface thermal Hall crossover. Section~\ref{sec:experiments} discusses prospective tests of the periodic response and the material, screening, and geometric requirements for an experimental realization. Concluding remarks are given in Section~\ref{sec:conclusions}, and five appendices contain supporting derivations.

\section{Bulk Dirac Fermions, Chiral Anomalies, and Anomaly Inflow on a Cubic Topological Insulator}
\label{sec:cubic_inflow}

In this section we establish our field-theoretic conventions, fix the exact normalization of the four-dimensional electromagnetic and gravitational $\theta$-terms, and analyze bulk-to-boundary Callan--Harvey anomaly inflow on a finite \emph{cubic} topological insulator $V = [0, L]^3$. Special attention is paid to large gauge transformations in the presence of an interior magnetic monopole and to the emergence of chiral hinge modes when adjacent faces of the cube carry opposite signs of surface Hall conductivity.

\subsection{Complex Dirac Mass and Discrete Symmetries}
\label{sec:complex_mass}

Near the band-inversion point (typically the $\Gamma$ point of the Brillouin zone in $\mathrm{Bi}_2\mathrm{Se}_3$, $\mathrm{Bi}_2\mathrm{Te}_3$, and $\mathrm{MnBi}_2\mathrm{Te}_4$), the long-wavelength bulk electronic excitations of a three-dimensional topological or axion insulator are described by a four-component Dirac fermion $\psi$ coupled to background electromagnetic ($A_\mu$) and gravitational ($\omega_\mu^{ab}$) fields. In Minkowski signature $(+,-,-,-)$, the bulk action reads
\begin{equation}
S_{\bulk} = \int_{\mathcal{M}_4} \dd^4x\,\sqrt{-g}\;\bar{\psi}\left(\ii\gamma^\mu D_\mu - m_4 - \ii m_5 \gamma^5\right)\psi,
\label{eq:mink_action}
\end{equation}
with covariant derivative and chiral matrix
\begin{equation}
D_\mu = \partial_\mu + \ii e A_\mu + \frac{1}{4}\omega_\mu^{ab}\gamma_{ab}, \qquad
\gamma^5 = \ii\gamma^0\gamma^1\gamma^2\gamma^3.
\end{equation}
In flat space and in the standard Dirac representation ($\beta = \gamma^0$, $\alpha_j = \gamma^0\gamma^j$), the single-particle bulk Dirac Hamiltonian is
\begin{equation}
H_{\bulk} = \bm{\alpha}\cdot(-\ii\nabla - e\mathbf{A}) + e A_0 + m_4 \beta + m_5\,(\ii\beta\gamma^5).
\label{eq:H_bulk_mink}
\end{equation}
The five Hermitian $4\times 4$ matrices
\begin{equation*}
\Gamma_A \in \{\alpha_1,\alpha_2,\alpha_3,\beta,\ii\beta\gamma^5\}
\end{equation*}
satisfy the five-dimensional Clifford algebra
\begin{equation}
\{\Gamma_A, \Gamma_B\} = 2\delta_{AB}\,\mathbb{I}_4, \qquad A,B \in \{1,\dots,5\}.
\label{eq:clifford5}
\end{equation}
Consequently, the bulk dispersion relation depends only on the modulus of the complex mass:
\begin{equation}
\begin{gathered}
m \equiv m_4 + \ii m_5 = |m|\,\ee^{\ii\theta}, \\
E_{\bulk}(\mathbf{k}) = \pm\sqrt{\mathbf{k}^2 + |m|^2}, \\
|m| = \sqrt{m_4^2 + m_5^2}, \qquad \theta = \arg(m_4 + \ii m_5).
\end{gathered}
\label{eq:bulk_disp}
\end{equation}

The Euclidean continuation uses $\tau = \ii t \in [0,\beta]$, the Hermitian gamma matrices of Appendix~\ref{app:clifford}, and orientation $\epsilon_{1234}=+1$. The chiral matrix agrees with Minkowski $\gamma^5$ up to unitary equivalence, with trace convention
\begin{equation}
\tr\!\left(\gamma_5^E\gamma_\mu^E\gamma_\nu^E\gamma_\rho^E\gamma_\sigma^E\right) = -4\epsilon_{\mu\nu\rho\sigma}.
\label{eq:eucl_clifford}
\end{equation}
In these conventions the Euclidean bulk action is
\begin{equation}
S_{\bulk}^E = \int_{\mathcal{M}_4^E} \dd^4x\,\sqrt{g}\;\bar{\psi}\left(\gamma_\mu^E D_\mu^E + m_4 + \ii m_5 \gamma_5^E\right)\psi,
\label{eq:eucl_action}
\end{equation}
where 
\begin{equation*}
D_\mu^E = \partial_\mu + \ii e A_\mu^E + \frac{1}{4}\omega_\mu^{ab}\gamma_{ab}^E
\end{equation*}
and $A_4^E = -\ii A_0$.

The physical meaning of $m_4$ and $m_5$ in crystalline topological insulators is fixed by discrete symmetries. Spatial inversion $\mathcal P$ acts as
\begin{equation*}
\psi(t,\mathbf{x}) \to \gamma^0\psi(t,-\mathbf{x}).
\end{equation*}
It leaves $m_4\bar\psi\psi$ even while reversing the pseudoscalar mass $\bar\psi\ii\gamma^5\psi$, so that
\begin{equation*}
\mathcal P:\theta\to-\theta\pmod{2\pi}.
\end{equation*}
Time reversal $\mathcal T$ acts antiunitarily as
\begin{equation*}
\mathcal T=\ii\gamma^1\gamma^3\mathcal K,
\end{equation*}
with $\mathcal T^2=-1$ for spin-$\frac12$ electrons. It likewise leaves $m_4\bar\psi\psi$ invariant and reverses $\bar\psi\ii\gamma^5\psi$, giving
\begin{equation*}
\mathcal T:\theta\to-\theta\pmod{2\pi}.
\end{equation*}
Both masses are even under the combined $\mathcal{PT}$ symmetry. A continuously tunable bulk angle $\theta\notin\{0,\pi\}$ therefore requires breaking $\mathcal T$ and $\mathcal P$ individually, while $\mathcal{PT}$ may remain preserved. A suitable antiferromagnetic pattern can generate the pseudoscalar mass through a signed component of the N\'eel order parameter, provided its orbital and sublattice coupling has the matrix structure $\ii\beta\gamma^5$ \cite{LiWangQiZhang2010,SekineNomura2021}. This identification must be established microscopically: antiferromagnetic order or a surface exchange gap alone does not determine a uniform bulk $m_5$. In particular, the inversion symmetry and combined time-reversal--translation symmetry of the bulk antiferromagnetic phase of $\mathrm{MnBi}_2\mathrm{Te}_4$ retain a quantized angle rather than a generic continuously variable mass phase \cite{SekineNomura2021}. The scalar mass $m_4$ measures the inverted ($m_4<0$) or normal ($m_4>0$) band ordering at $\Gamma$.

\subsection{Chiral Rotation, Fujikawa Jacobian, and Exact Normalization}
\label{sec:fujikawa_norm}

Under a local chiral $\mathrm{U}(1)_5$ rotation with parameter $\alpha(x)$,
\begin{equation}
\psi(x) \longrightarrow \ee^{\ii \alpha(x)\gamma^5 / 2}\psi(x), \qquad \bar{\psi}(x) \longrightarrow \bar{\psi}(x)\,\ee^{\ii \alpha(x)\gamma^5 / 2},
\label{eq:chiral_rot}
\end{equation}
the complex mass term transforms as
\begin{equation}
\bar{\psi}\,|m|\,\ee^{\ii\theta\gamma^5}\psi \;\longrightarrow\; \bar{\psi}\,|m|\,\ee^{\ii(\theta + \alpha)\gamma^5}\psi.
\label{eq:mass_transform}
\end{equation}
Choosing $\alpha(x)=-\theta(x)$ rotates the bulk mass to a purely real, $\mathcal T$- and $\mathcal P$-even mass $|m|$. The kinetic term acquires the axial-vector St\"uckelberg coupling
\begin{equation*}
+\frac{1}{2}(\partial_\mu\theta)\bar{\psi}\gamma^\mu\gamma^5\psi,
\end{equation*}
and the regularized path-integral measure transforms nontrivially \cite{Fujikawa1979}. At a physical boundary the same rotation also transforms the fermion domain; the boundary angle must be retained after making the bulk mass real, as in Section~\ref{sec:lll_isomorphism}. We use a gauge-invariant heat-kernel regulator $\exp(\slashed D_E^2/\Lambda^2)$, or a $\theta$-independent Pauli--Villars regulator with real mass
\begin{equation*}
M_{\mathrm{PV}}=+\Lambda\to+\infty.
\end{equation*}
The Minkowski Levi-Civita convention is $\varepsilon_{0123}=+1$, with $\varepsilon^{0123}=-1$. The covariant tensor and duals are
\begin{equation*}
\begin{aligned}
\epsilon^{\mu\nu\rho\sigma}&=\varepsilon^{\mu\nu\rho\sigma}/\sqrt{-g},\\
\tilde F^{\mu\nu}&=\frac12\epsilon^{\mu\nu\rho\sigma}F_{\rho\sigma},\\
\tilde R^{\alpha\beta\mu\nu}&=\frac12\epsilon^{\mu\nu\rho\sigma}R^{\alpha\beta}{}_{\rho\sigma}.
\end{aligned}
\end{equation*}
With these conventions, the Fujikawa Jacobian generates the topological effective action through
\begin{equation}
\mathcal{D}\psi\,\mathcal{D}\bar{\psi} \;\longrightarrow\; \mathcal{D}\psi\,\mathcal{D}\bar{\psi}\;\exp\!\left(\ii S_\theta^{\mathrm{EM}} + \ii S_\theta^{\mathrm{grav}}\right).
\end{equation}
In Minkowski signature, the two actions are
\begin{align}
S_\theta^{\mathrm{EM}} &= \frac{e^2}{16\pi^2} \int_{\mathcal{M}_4} \dd^4x\,\sqrt{-g}\,\theta(x)\,F_{\mu\nu}\tilde{F}^{\mu\nu}, \label{eq:S_theta_EM}\\
S_\theta^{\mathrm{grav}} &= -\frac{1}{384\pi^2} \int_{\mathcal{M}_4} \dd^4x\,\sqrt{-g}\,\theta(x)\,R_{\alpha\beta\mu\nu}\tilde{R}^{\alpha\beta\mu\nu}. \label{eq:S_theta_grav}
\end{align}
Introducing the Chern--Simons topological current density $K^\mu$, the electromagnetic Pontryagin density is a total divergence:
\begin{equation}
\varepsilon^{\mu\nu\rho\sigma} F_{\mu\nu} F_{\rho\sigma} = 4\,\partial_\mu K^\mu,
\qquad K^\mu \equiv \varepsilon^{\mu\nu\rho\sigma} A_\nu \partial_\rho A_\sigma.
\label{eq:FFtilde_identity}
\end{equation}
The electromagnetic axion action is
\begin{equation}
\begin{aligned}
S_\theta^{\mathrm{EM}}
&= \frac{\alpha}{\pi}\int \dd^4x\,\theta(x)\,\mathbf{E}\cdot\mathbf{B}
&&\text{(Heaviside--Lorentz)},\\[0.4em]
S_\theta^{\mathrm{EM}}
&= \frac{\alpha}{4\pi^2}\int \dd^4x\,\theta(x)\,\mathbf{E}\cdot\mathbf{B}
&&\text{(Gaussian)}.
\end{aligned}
\label{eq:S_theta_EB}
\end{equation}
Varying the total electromagnetic action 
\begin{equation*}
S_{\mathrm{EM}} = \int \dd^4x\,[\frac{1}{2}(\mathbf{E}^2 - \mathbf{B}^2) + \frac{\alpha}{\pi}\theta\,\mathbf{E}\cdot\mathbf{B} - A^0\rho_{\mathrm{free}} + \mathbf{A}\cdot\mathbf{J}_{\mathrm{free}}]
\end{equation*}
with respect to $A^0$ yields the modified Gauss law
\begin{equation}
\nabla\cdot\mathbf{E} = \rho_{\mathrm{free}} - \frac{\alpha}{\pi}\nabla\theta\cdot\mathbf{B} - \frac{\alpha}{\pi}\theta\,(\nabla\cdot\mathbf{B}).
\label{eq:modified_gauss}
\end{equation}
For a unit Dirac magnetic monopole,
\begin{equation*}
\nabla\cdot\mathbf{B} = g\delta^3(\mathbf{r})
\end{equation*}
with $eg=2\pi$. The last term then induces a localized electric charge density 
\begin{equation*}
\rho_{\mathrm{ind}} = -\frac{e\theta}{2\pi}\delta^3(\mathbf{r}),
\end{equation*} matching Eq.~\eqref{eq:intro_witten}, whereas at a flat TI interface the angle is $\theta=\theta_0$ for $z<0$ and $\theta=0$ for $z>0$. Hence
\begin{equation*}
\nabla\theta = -\theta_0\delta(z)\hat{\mathbf{z}}
\end{equation*}
and the middle term induces 
\begin{equation*}
\rho_{\surf} = +\frac{\alpha}{\pi}\theta_0 B_z\delta(z),
\end{equation*} matching the microscopic calculation of Section~\ref{sec:exact_duality}.

Writing $F$ and $\mathcal R$ for the electromagnetic and matrix-valued curvature two-forms, Eqs.~\eqref{eq:S_theta_EM}--\eqref{eq:S_theta_grav} take the differential-form representation
\begin{equation}
S_\theta^{\mathrm{EM}} = -\frac{e^2}{8\pi^2}\int_{\mathcal{M}_4} \theta\,F\wedge F, \qquad
S_\theta^{\mathrm{grav}} = -\frac{1}{192\pi^2}\int_{\mathcal{M}_4} \theta\,\tr(\mathcal{R}\wedge\mathcal{R}).
\label{eq:S_theta_forms}
\end{equation}
After Euclidean continuation, the Fujikawa phase enters the path integral as
\begin{equation*}
\exp\bigl(+\ii\int_X \theta\,\mathcal{I}_4\bigr).
\end{equation*}
On any closed oriented four-dimensional spin manifold $X$, the electromagnetic Pontryagin integral and the gravitational integral,
\begin{equation*}
\begin{gathered}
\frac{e^2}{8\pi^2}\int F\wedge F, \\
\frac{1}{192\pi^2}\int \tr(\mathcal{R}\wedge\mathcal{R}) = -\frac{1}{24}\int p_1(\mathcal{R})
\end{gathered}
\end{equation*}
are each integers (by the even intersection form and Rohlin's theorem), rendering $\ee^{\ii S_\theta^{\mathrm{EM}}}$ and $\ee^{\ii S_\theta^{\mathrm{grav}}}$ separately invariant under $\theta \to \theta + 2\pi$. On a more general $\mathrm{spin}^c$ manifold with a $\mathrm{spin}^c$ connection (allowing half-integer electromagnetic fluxes on non-spin two-cycles, such as $\mathbb{CP}^2$), it is the combined Atiyah--Singer index density
\begin{equation}
\mathcal{I}_4 = \frac{e^2}{8\pi^2}\,F\wedge F + \frac{1}{192\pi^2}\,\tr(\mathcal{R}\wedge\mathcal{R})
\label{eq:spinc_index_density}
\end{equation}
that integrates to an integer, preserving $2\pi$-periodicity of the total topological action \cite{Witten2016}.

\subsection{Anomaly Descent on a Cubic Topological Insulator}
\label{sec:cubic_descent}

We now specialize to a compact three-dimensional topological insulator occupying a \emph{cube}
\begin{equation}
V = [0, L]^3 = \left\{(x,y,z)\in\mathbb{R}^3 \;:\; 0 \le x,y,z \le L\right\},
\label{eq:cube_def}
\end{equation}
embedded in vacuum ($\mathbb{R}^3 \setminus V$), so that 
\begin{equation*}
\mathcal{M}_4 = \mathbb{R}_t \times V
\end{equation*}
(or $S^1_\beta \times V$ at finite temperature). Its boundary $\partial V \cong S^2$ consists of six square faces $F_\alpha$ ($\alpha = 1,\dots,6$) with constant outward unit normals
\begin{equation*}
\hat{\mathbf{n}}_\alpha \in \{\pm\hat{\mathbf{x}}, \pm\hat{\mathbf{y}}, \pm\hat{\mathbf{z}}\}.
\end{equation*}
The faces meet along twelve one-dimensional edges (hinges)
\begin{equation*}
E_{\alpha\beta} = F_\alpha \cap F_\beta
\end{equation*}
and eight corners.

Taking the axion angle to equal a constant $\theta_0$ inside the cube and $0$ outside,
\begin{equation}
\theta(\mathbf{x}) = \theta_0\,\chi_V(\mathbf{x}) = \theta_0 \prod_{a=1}^{3} \Theta(x_a)\,\Theta(L - x_a),
\label{eq:theta_cube}
\end{equation}
its distributional gradient is supported exclusively on the six faces:
\begin{equation}
\partial_i \theta(\mathbf{x}) = -\theta_0 \sum_{\alpha=1}^{6} \hat{n}_{\alpha,i}\,\delta_{F_\alpha}(\mathbf{x}),
\label{eq:grad_theta_cube}
\end{equation}
where $\delta_{F_\alpha}(\mathbf{x})$ is the surface delta distribution on face $F_\alpha$. Integrating Eq.~\eqref{eq:S_theta_EM} by parts via Eq.~\eqref{eq:FFtilde_identity} (assuming smooth $\dd F = 0$ inside $V$ and fields vanishing at infinity) and substituting Eq.~\eqref{eq:grad_theta_cube} yields the boundary action summed over the six cubic faces:
\begin{equation}
S_\theta^{\mathrm{cube}} = \frac{\theta_0}{2\pi}\,\frac{e^2}{4\pi} \sum_{\alpha=1}^{6} \int_{\mathbb{R}_t \times F_\alpha} \dd^3x\;\hat{n}_{\alpha,i}\,\varepsilon^{i\nu\rho\sigma} A_\nu \partial_\rho A_\sigma.
\label{eq:cube_cs_sum}
\end{equation}
Introducing local right-handed boundary coordinates $(\xi^0 = t, \xi^1, \xi^2)$ on each face $F_\alpha$ oriented such that 
\begin{equation*}
\hat{\mathbf{e}}_1 \times \hat{\mathbf{e}}_2 = +\hat{\mathbf{n}}_\alpha
\end{equation*}
(with $\epsilon^{012} = +1$), Eq.~\eqref{eq:cube_cs_sum} becomes the closed-boundary $(2+1)$-dimensional Chern--Simons action
\begin{equation}
S_{\CS}^{\bulk\to\surf} = k_{\bulk}\,\frac{e^2}{4\pi}\sum_{\alpha=1}^{6}\int_{\mathbb{R}_t \times F_\alpha} \dd^3\xi\;\epsilon^{ijk} A_i \partial_j A_k
= k_{\bulk}\,\frac{e^2}{4\pi}\oint_{\partial\mathcal{M}_4} A \wedge \dd A,
\label{eq:cube_cs_closed}
\end{equation}
with bulk-induced level $k_{\bulk} = \theta_0/(2\pi)$ (where $\partial\mathcal{M}_4$ carries the local boundary orientation $(\xi^0,\xi^1,\xi^2)$).

This level characterizes the topological contribution generated by the chiral Jacobian. Compactifying Euclidean time leaves its anomaly coefficient unchanged, but does not make it the complete finite-temperature response. The thermal determinant also contains holonomy dependence and nonlocal terms; its static surface coefficient is evaluated in Section~\ref{sec:exact_duality}. The measurable half-quantized face levels discussed below refer to the zero-temperature limit with an insulating bulk at $\theta_0=\pi$ and a gapped surface.

Under \emph{small} (topologically trivial) gauge transformations 
\begin{equation*}
A_\mu \to A_\mu + \partial_\mu\Lambda
\end{equation*}
with single-valued $\Lambda(x)$, the variation of each face term produces a line integral around its four-edge perimeter $\partial F_\alpha$:
\begin{equation}
\delta_\Lambda S_{\CS}^{\bulk\to\surf} = \sum_{\alpha=1}^{6} k_{\bulk,\alpha}\,\frac{e^2}{4\pi}\int_{\mathbb{R}_t \times \partial F_\alpha} \Lambda\,\dd A.
\label{eq:edge_variation}
\end{equation}
Because every edge 
\begin{equation*}
E_{\alpha\beta} = F_\alpha \cap F_\beta
\end{equation*}
is shared by two adjacent faces with opposite induced orientations, Eq.~\eqref{eq:edge_variation} reorganizes into a sum over the twelve edges:
\begin{equation}
\delta_\Lambda S_{\CS}^{\bulk\to\surf} = \sum_{\langle\alpha\beta\rangle} \left(k_{\bulk,\alpha} - k_{\bulk,\beta}\right)\frac{e^2}{4\pi}\int_{\mathbb{R}_t \times E_{\alpha\beta}} \Lambda\,\dd A.
\label{eq:edge_cancel}
\end{equation}
For a uniform bulk angle $\theta_0$ inside the cube, 
\begin{equation*}
k_{\bulk,\alpha} = k_{\bulk,\beta} = \theta_0/(2\pi)
\end{equation*}
on all six faces, so every edge contribution cancels identically and Eq.~\eqref{eq:cube_cs_closed} is strictly invariant under all small gauge transformations.

\subsection{Large Gauge Transformations, Monopoles, and the Parity Anomaly}
\label{sec:large_gauge_cube}

The situation changes qualitatively under \emph{large} gauge transformations when the closed surface $\partial V\cong S^2$ encloses a quantized magnetic flux. This occurs when a Dirac magnetic monopole of charge $g$ sits inside a small excised core cavity $B_\epsilon\subset V$. The oriented boundary decomposes as
\begin{equation*}
\partial(V\setminus B_\epsilon)=\partial V\sqcup(-\partial B_\epsilon),
\end{equation*}
and the enclosed flux is
\begin{equation}
\Phi_B = \sum_{\alpha=1}^{6}\int_{F_\alpha} \mathbf{B}\cdot\dd\mathbf{S}_\alpha = \frac{2\pi n}{e}, \qquad n = 2q \in \mathbb{Z}.
\label{eq:cube_monopole_flux}
\end{equation}
Compactifying Euclidean time on a circle $S^1_\beta$ of circumference $\beta = 1/T$ gives
\begin{equation*}
\partial\mathcal{M}_4^E = S^1_\beta \times \partial V \cong S^1_\beta \times S^2,
\end{equation*}
Consider a large $\mathrm{U}(1)$ gauge transformation winding once around $S^1_\beta$:
\begin{equation}
A_\tau \longrightarrow A_\tau + \partial_\tau\Lambda(\tau), \qquad \Lambda(\tau) = \frac{2\pi\tau}{\beta e}, \qquad \ee^{\ii e \Lambda(\beta)} = \ee^{\ii e \Lambda(0)} = 1.
\label{eq:large_gauge_tr}
\end{equation}
To test the isolated exterior-boundary Chern--Simons functional \eqref{eq:cube_cs_closed} on $\partial V$ alone without missing the Dirac-string transition function on $S^2$, we vary Eq.~\eqref{eq:cube_cs_closed} with respect to $A_i$. The current definition and spatial index conventions are
\begin{equation*}
J^i = -\delta S_{\CS}/\delta A_i, \qquad A_1 = -A^1, \qquad A_2 = -A^2,
\end{equation*}
so that
\begin{equation*}
\partial_1 A_2 - \partial_2 A_1 = -B_n.
\end{equation*}
The resulting boundary Hall current and surface charge density are
\begin{equation}
J^i = -k_{\bulk}\,\frac{e^2}{2\pi}\,\epsilon^{ijk}\partial_j A_k, \qquad
\rho_{\surf} = J^0 = \sigma_{xy}^{\bulk}\,B_n, \qquad
\sigma_{xy}^{\bulk} = k_{\bulk}\,\frac{e^2}{h},
\label{eq:cs_current_cube}
\end{equation}
with 
\begin{equation*}
\mathbf{J}_{\surf} = \sigma_{xy}^{\bulk}\,\mathbf{E}_\parallel \times \hat{\mathbf{n}}_\alpha
\end{equation*}
satisfying 
\begin{equation*}
\partial_t\rho_{\surf} + \nabla_\parallel\cdot\mathbf{J}_{\surf} = 0
\end{equation*}
by Faraday's law. Integrating $\rho_{\surf}$ over the six faces of the cube yields the total exterior boundary charge induced by the flux $\Phi_B$,
\begin{equation}
Q_{\surf} = \sum_{\alpha=1}^{6}\int_{F_\alpha}\rho_{\surf}\,\dd S_\alpha = k_{\bulk}\,n e.
\label{eq:Q_surf_cube}
\end{equation}
Since $J^0 = -\delta S_{\CS}/\delta A_0$ and 
\begin{equation*}
\dd t\,\delta A_0 = \dd\tau\,\delta A_\tau
\end{equation*}
under $\delta A_\tau = 2\pi/(\beta e)$ (with $\dd t = -\ii\dd\tau$ and $\delta A_0 = +\ii\delta A_\tau$), the isolated exterior Chern--Simons functional \eqref{eq:cube_cs_closed} shifts by
\begin{equation}
\Delta_{\mathrm{LGT}} S_{\CS}^{\bulk\to\surf} = -\frac{2\pi}{e}\,Q_{\surf} = -\theta_0 n.
\label{eq:large_gauge_shift}
\end{equation}
Integrating
\begin{equation*}
\int_{V\setminus B_\epsilon}\theta_0 F\tilde{F}
\end{equation*}
by parts in the presence of an interior monopole also produces the opposing inner-cavity boundary term on $-\partial B_\epsilon$, whose shift $+\theta_0 n$ cancels Eq.~\eqref{eq:large_gauge_shift} in the bulk integral.

For a strong 3D topological insulator ($\theta_0 = \pi$, $k_{\bulk} = \frac{1}{2}$), Eq.~\eqref{eq:large_gauge_shift} produces a sign flip for any odd monopole charge $n$:
\begin{equation}
\exp\!\left(\ii \Delta_{\mathrm{LGT}} S_{\CS}^{\bulk\to\surf}\right) = (-1)^n.
\label{eq:half_level_anomaly}
\end{equation}
Equation~\eqref{eq:half_level_anomaly} reflects the well-known fact that a half-level $(2+1)$-dimensional Chern--Simons action is not gauge invariant on a closed 3-manifold carrying odd magnetic flux, signaling the \emph{parity anomaly} of the single massless $(2+1)$-dimensional Dirac fermion residing on a closed boundary $Y = \partial X$ \cite{Redlich1984,NiemiSemenoff1983,Witten2016} (see also Refs.~\cite{KurkovVassilevich2017,MateosGuilarteVassilevich2019} for explicit zero-temperature heat-kernel and $\eta$-function analyses on four-dimensional manifolds with local and chiral-bag boundaries). The connection between the parity anomaly and the survival of the quantum anomalous Hall phase in orbital magnetic fields was established in Ref.~\cite{BoettcherEtAl2019}.

In a gauge-invariant Pauli--Villars regularization, the boundary Dirac partition function does \emph{not} take the form of a naive half-level Chern--Simons term; instead, it carries the Atiyah--Patodi--Singer $\eta$-invariant phase
\begin{equation}
Z_{\surf}[A] = |\det(\ii\slashed{D}_{3\mathrm{D}})|\,\exp\!\left(-\frac{\ii\pi}{2}\,\eta(\ii\slashed{D}_{3\mathrm{D}}[A])\right), \qquad
\eta(\ii\slashed{D}_{3\mathrm{D}}) = \lim_{s\to 0}\sum_{\lambda \neq 0} \sgn(\lambda)|\lambda|^{-s} + h,
\label{eq:aps_eta}
\end{equation}
where $\eta$ includes the zero-mode contribution used in the index theorem, and
\begin{equation*}
h = \dim\ker(\ii\slashed{D}_{3\mathrm{D}}).
\end{equation*}
Because any gauge transformation $A \to A + \dd\Lambda$---small or large, including Eq.~\eqref{eq:large_gauge_tr}---conjugates $\ii\slashed{D}_{3\mathrm{D}}$ by the unitary operator $\ee^{-\ii e\Lambda}$, its spectrum, $h$, and $\eta$-invariant are unchanged. Thus $Z_{\surf}[A]$ is gauge invariant but breaks time reversal by itself. Away from zero modes, $h=0$ and time reversal sends $\eta\to-\eta$; when $h>0$ the determinant vanishes and its phase requires a limiting prescription. To apply the index theorem, take a smooth Euclidean four-manifold $X$ with boundary $Y=\partial X$, a smoothly extending $\mathrm{U}(1)$ (or $\mathrm{spin}^c$) bundle, and product metric and connection in a boundary collar. The cube is understood with smoothed corners for this index argument. The four-dimensional index uses the spectral boundary condition of the theorem, distinct from the physical local vacuum boundary condition used in Sections~\ref{sec:exact_duality} and \ref{sec:eucl_so3_duality}. The anomaly phase is then combined with the bulk $\theta=\pi$ phase,
\begin{equation*}
\exp\bigl(\ii\pi\int_X \mathcal{I}_4\bigr),
\end{equation*}
with $\mathcal{I}_4$ given by Eq.~\eqref{eq:spinc_index_density}, without adding a separate boundary Chern--Simons phase on top of $\eta$. For a nonproduct collar the corresponding local boundary transgression must also be included. Under the stated product assumptions, the Atiyah--Patodi--Singer index theorem gives
\begin{equation}
\mathcal{I}(X) = \int_X \left(\frac{e^2}{8\pi^2}\,F\wedge F + \frac{1}{192\pi^2}\,\tr(\mathcal{R}\wedge\mathcal{R})\right) - \frac{1}{2}\,\eta(\ii\slashed{D}_{3\mathrm{D}}[A]) \in \mathbb{Z},
\label{eq:aps_index_thm}
\end{equation}
so the combined bulk-plus-boundary partition function collapses to \cite{Witten2016}
\begin{equation}
Z_{\mathrm{total}}[A, g] = |\det(\ii\slashed{D}_{3\mathrm{D}})|\,\exp\!\left(-\frac{\ii\pi}{2}\,\eta(\ii\slashed{D}_{3\mathrm{D}}[A])\right)\exp\!\left(\ii\pi\int_X \mathcal{I}_4\right)
= |\det(\ii\slashed{D}_{3\mathrm{D}})|\,(-1)^{\mathcal{I}(X)},
\label{eq:anomaly_cancellation}
\end{equation}
which is simultaneously real (hence time-reversal invariant) and strictly gauge invariant. Note that because the solid cube $V = [0, L]^3$ is contractible ($H^2(V; \mathbb{Z}) = 0$), a smooth $\mathrm{U}(1)$ bundle on $X = S^1_\beta \times V$ carries zero net monopole flux ($n = 0$); when an interior monopole ($n \neq 0$) is present, the smooth bulk manifold is 
\begin{equation*}
X' = S^1_\beta \times (V \setminus B_\epsilon),
\end{equation*} whose boundary 
\begin{equation*}
Y' = (S^1_\beta \times \partial V) \sqcup (-S^1_\beta \times \partial B_\epsilon)
\end{equation*}
carries both outer and inner surface fermions. For a trivial-vacuum cavity core ($n = 1$, derived microscopically in Section~\ref{sec:holonomy_sum_rule}), at $T = 0$ with $\theta \to \pi^-$, the inner core Witten charge $Q_{\mathrm{core}} = -\frac{e}{2}$ is balanced by the compensating exterior surface charge $Q_{\surf} = +\frac{e}{2}$.

\subsection{Cubic Faces vs.\ Hinges: Secondary Anomaly Inflow Cascade}
\label{sec:cubic_hinges}

Consider first a bulk fixed at $\theta_0=\pi$, with its surface cones gapped by surface-localized time-reversal-breaking perturbations. Write their projected coefficients as $m_{5,\alpha}$ on each face $F_\alpha$; these coefficients need not be a uniform bulk pseudoscalar mass. To express the face Hamiltonian, choose an oriented local frame $(\hat{\mathbf e}_{1,\alpha},\hat{\mathbf e}_{2,\alpha},\hat{\mathbf n}_\alpha)$ and face-dependent Pauli matrices $\sigma_j^{(\alpha)}$. The projection of Section~\ref{sec:half_space_surface} then has the form
\begin{equation*}
H_{\surf,\alpha} = k_1\sigma_2^{(\alpha)}-k_2\sigma_1^{(\alpha)}+m_{s,\alpha}\sigma_3^{(\alpha)}.
\end{equation*}
With $m_{s,\alpha}=-m_{5,\alpha}$, a single gapped $(2+1)$-dimensional Dirac fermion contributes the Hall level
\begin{equation*}
-\frac{1}{2}\sgn(m_{s,\alpha}) = +\frac{1}{2}\sgn(m_{5,\alpha})
\end{equation*}
at zero temperature. With the bulk at $\theta_0 = +\pi$ contributing $k_{\bulk} = +\frac{1}{2}$ via Eq.~\eqref{eq:cube_cs_closed}, we regulate the surface fermion gauge-invariantly by a Pauli--Villars field of positive $m_{5,\mathrm{PV}} > 0$, or equivalently
\begin{equation*}
M_{s,\mathrm{PV}} = -m_{5,\mathrm{PV}} < 0.
\end{equation*}
This gives an integer surface Chern--Simons level:
\begin{equation}
k_{\surf}^{\mathrm{PV}}(m_{5,\alpha}) = -\frac{1}{2}\left[\sgn(m_{s,\alpha}) - \sgn(M_{s,\mathrm{PV}})\right] = \frac{1}{2}\left[\sgn(m_{5,\alpha}) - 1\right] \in \{0, -1\}.
\label{eq:k_surf_pv}
\end{equation}
Adding the bulk inflow level $k_{\bulk} = +\frac{1}{2}$ yields the gauge-invariant, half-quantized \emph{total} Hall level on face $F_\alpha$,
\begin{equation}
k_{\mathrm{total},\alpha} = k_{\bulk} + k_{\surf}^{\mathrm{PV}}(m_{5,\alpha}) = \frac{1}{2}\sgn(m_{5,\alpha}) = -\frac{1}{2}\sgn(m_{s,\alpha}) = \pm\frac{1}{2},
\qquad \sigma_{xy,\alpha} = \frac{e^2}{2h}\,\sgn(m_{5,\alpha}).
\label{eq:k_total_face}
\end{equation}
This agrees with the one-sided half-quantized limit of the complete half-space response in Section~\ref{sec:exact_duality}, taken as $T\to0$ before the bulk pseudoscalar mass tends to zero, and with the insulating limits of Sections~\ref{sec:static_vs_dynamic} and \ref{sec:thermal_hall_finiteT}.

\begin{figure}[t]
\centering
\includegraphics[width=0.98\textwidth]{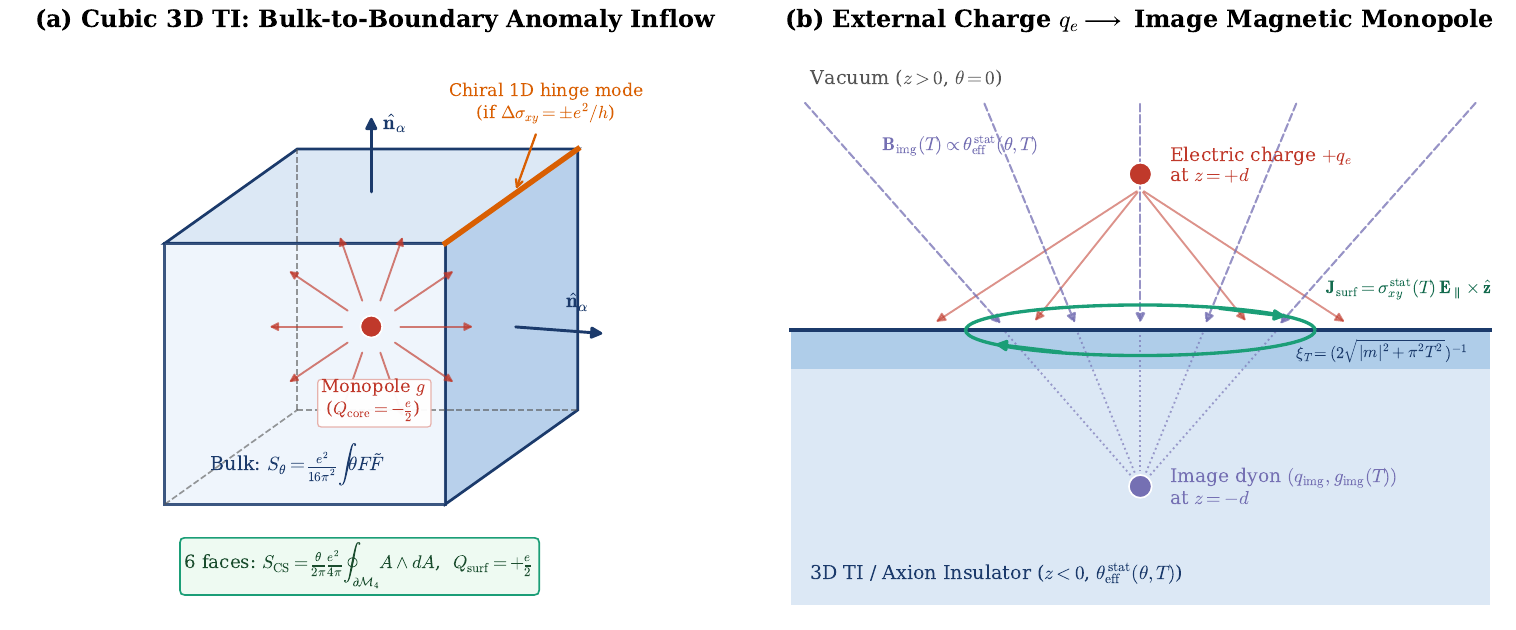}
\caption{\textbf{The two dyon geometries and anomaly inflow in a 3D topological insulator.} (a) A finite cubic TI occupying $V=[0,L]^3$: the bulk $\theta$-term descends to a closed-boundary $(2+1)$D Chern--Simons action on the six faces with outward normals $\hat{\mathbf{n}}_\alpha$, while the bulk $\theta=\pi$ action combines with the surface $\eta$-invariant via the APS index theorem. An interior magnetic monopole $g$ inside a trivial-vacuum cavity binds bulk Witten charge $Q_{\mathrm{core}} = -e/2$ at $T=0$ ($\theta \to \pi^-$), balanced by $Q_{\surf}=+e/2$ across the uniformly gapped exterior boundary. If adjacent faces carry opposite signs of surface Hall conductivity ($\Delta\sigma_{xy}=\pm e^2/h$), a secondary anomaly inflow forces a 1D chiral hinge mode along the shared edge (highlighted in orange). (b) External electric charge $+q_e$ placed at $z=+d$ above a flat TI surface ($z<0$): radial electric fields $\mathbf{E}_\parallel$ drive a circular Hall current vortex $\mathbf{J}_{\surf}$ compressed within the thermal Compton depth $\xi_T$, whose vacuum magnetic field mimics an image magnetic monopole $g_{\img}(T)$ at $z=-d$.}
\label{fig:cubic_geometry}
\end{figure}

The cubic geometry distinguishes a uniform outward gap from a gap generated by a tilted external magnetization. In the isotropic surface model, a magnetic coating contributes a mass proportional to $\mathbf M\cdot\hat{\mathbf n}_\alpha$. Coating all six faces with outward-pointing magnetization can therefore give $m_{5,\alpha}$ of identical sign while leaving the bulk at $\theta_0=\pi$. Then
\begin{equation*}
k_{\mathrm{total},\alpha} = \frac{1}{2}\sgn(m_{5,\alpha})
\end{equation*}
is identical on all six faces, with no anomaly-enforced chiral hinge modes and with the quantized zero-temperature magnetoelectric response of the gapped $\theta_0=\pi$ bulk (Fig.~\ref{fig:cubic_geometry}(a)).

A uniform nonzero \emph{bulk} pseudoscalar mass also gaps the ideal Dirac boundary on every face, but changes the bulk phase according to Eq.~\eqref{eq:bulk_disp}. Its complete face response is Eq.~\eqref{eq:theta_eff_exact}; at zero temperature and $-\pi<\theta<\pi$ the corresponding Hall level is
\begin{equation*}
k_{\mathrm{total}}=\frac{\theta}{2\pi}.
\end{equation*}
It is generally not half-quantized. For $m_4<0$ and $m_5>0$,
\begin{equation*}
\theta=\pi-\arctan\!\left(\frac{m_5}{|m_4|}\right),
\end{equation*}
so even a small ratio $m_5/|m_4|$ produces a continuum correction to the surface half level. Identical bulk parameters on all faces still produce no face-level mismatch. This uniformly gapped geometry must be distinguished from the exactly quantized surface-coating construction.

Applying a uniform external magnetization strictly along $\hat{\mathbf{z}}$ leaves the four side faces gapless because
\begin{equation*}
\mathbf{M}\cdot\hat{\mathbf{n}}_\alpha = 0,
\end{equation*}
and separates the top and bottom faces so that they share no edge. To gap all six faces simultaneously while creating adjacent domain walls, apply a uniform magnetization tilted along a generic cubic body diagonal,
\begin{equation}
\mathbf{M} = \frac{M_0}{\sqrt{3}}\left(\hat{\mathbf{x}} + \hat{\mathbf{y}} + \hat{\mathbf{z}}\right).
\end{equation}
Then 
\begin{equation*}
m_{5,\alpha} \propto \mathbf{M}\cdot\hat{\mathbf{n}}_\alpha = +M_0/\sqrt{3} > 0
\end{equation*}
on the three faces $(+x,+y,+z)$ ($k_{\mathrm{total}} = +\frac{1}{2}$) and $-M_0/\sqrt{3} < 0$ on the three opposite faces $(-x,-y,-z)$ ($k_{\mathrm{total}} = -\frac{1}{2}$). Along the closed six-edge loop separating these two triplets of adjacent faces, the integer level jump 
\begin{equation*}
\Delta k_{\mathrm{total}} = k_{\mathrm{total},\alpha} - k_{\mathrm{total},\beta} = +1
\end{equation*}
renders the $(2+1)$-dimensional surface Chern--Simons action non-invariant under small gauge transformations via Eq.~\eqref{eq:edge_cancel}:
\begin{equation}
\delta_\Lambda S_{\CS}^{\mathrm{total}} = \frac{e^2}{4\pi}\int_{\mathbb{R}_t\times E_{\alpha\beta}} \Lambda\,E_\parallel\,\dd x_\parallel\,\dd t \neq 0,
\label{eq:hinge_anomaly}
\end{equation}
where $E_\parallel$ is the electric field along the edge. Equation~\eqref{eq:hinge_anomaly} is the $(1+1)$-dimensional chiral $\mathrm{U}(1)$ anomaly of a single chiral Dirac fermion. Gauge invariance of the cubic crystal therefore demands a topologically protected chiral one-dimensional hinge mode circulating around this closed six-edge loop, realizing a secondary 
\begin{equation*}
(3+1)\mathrm{D} \to (2+1)\mathrm{D} \to (1+1)\mathrm{D}
\end{equation*}
Callan--Harvey anomaly cascade \cite{Schindler2018}.

\section{The Dirac Dyon at Finite Temperature Revisited}
\label{sec:dyon_review}

Before establishing the exact correspondence with three-dimensional topological insulators, we review the microscopic fermionic origin of the Witten effect and its finite-temperature modification derived in Ref.~\cite{CorianoParwaniMonopole}, paying close attention to the structure of the bound state near $\theta = \pi$ and its direct realization when a magnetic monopole is inserted inside a crystalline axion insulator \cite{RosenbergFranz2010}.

\subsection{Self-Adjoint Extension, Complex Mass, and Lowest Partial Wave}
\label{sec:dyon_sae}

Consider a massive $(3+1)$-dimensional Dirac fermion of mass $M > 0$ moving in the static magnetic field of a point Dirac monopole located at the origin. In Heaviside--Lorentz units, the field and quantization condition are
\begin{equation*}
\mathbf{B} = g\mathbf{r}/(4\pi r^3), \qquad 2q = eg/(2\pi) \in \mathbb{Z}, \qquad q \neq 0.
\end{equation*}
For the explicit radial matrices and boundary-angle convention below we choose $q>0$, so that $2q=2|q|$ is the positive channel multiplicity \cite{DunneFeinberg2000}. The opposite magnetic orientation follows by charge conjugation of the full Hamiltonian and its domain, which reverses the induced charge and transforms the radial boundary condition. The displayed positive-$q$ radial convention is to be applied after that transformation.
Including the electromagnetic field angular momentum, the conserved total angular momentum operator is
\begin{equation}
\mathbf{J} = \mathbf{r}\times(-\ii\nabla - e\mathbf{A}) + \frac{1}{2}\bm{\Sigma} - q\hat{\mathbf{r}},
\end{equation}
whose eigenvalues begin at $j = |q| - \frac{1}{2}$ (with degeneracy $2j+1 = 2|q|$) rather than $\frac{1}{2}$ \cite{KazamaYangGoldhaber1977}.

The induced vacuum electric charge simplifies because every higher partial wave $j \ge |q| + \frac{1}{2}$ possesses an exact spectral symmetry pairing each positive-energy eigenstate $+E$ with a negative-energy eigenstate $-E$ of identical radial density. Consequently, all partial waves with $j \ge |q| + \frac{1}{2}$ cancel identically in the thermally averaged charge operator
\begin{equation}
Q(T) = -\frac{e}{2}\,\Tr\!\left[\tanh\!\left(\frac{H}{2T}\right)\right].
\label{eq:Q_trace_def}
\end{equation}
Only the lowest partial wave $j = |q| - \frac{1}{2}$ lacks this spectral symmetry. Factoring out the $(2|q|)$-fold degenerate monopole harmonics $\eta_{j,m}(\hat{\mathbf{r}})$ and rescaling the radial two-component spinor by $1/r$, the radial Hamiltonian on the half-line $r \in (0, \infty)$ reduces to an effective $(1+1)$-dimensional massive Dirac operator \cite{KazamaYangGoldhaber1977,Yamagishi1983}:
\begin{equation}
H_{\mathrm{rad}} = -\ii\sigma_y\frac{\dd}{\dd r} + M\sigma_z, \qquad r \in (0,\infty).
\label{eq:H_rad_dyon}
\end{equation}

Because $r=0$ is a boundary of the half-line, a rotationally invariant self-adjoint domain is specified by a common core angle $\theta \in (-\pi, \pi]$ for all lowest-channel harmonics \cite{KazamaYangGoldhaber1977,Goldhaber1977,Yamagishi1983}:
\begin{equation}
\left(\cos\theta\,\sigma_x + \sin\theta\,\sigma_z\right)\chi(0) = +\chi(0).
\label{eq:dyon_bc}
\end{equation}
Each radial spinor belongs to $H^1((0,\infty),\mathbb C^2)$ and obeys Eq.~\eqref{eq:dyon_bc}. Its boundary matrix anticommutes with $\sigma_y$, so its one-dimensional $+1$ eigenspace is maximal among subspaces on which the Dirac boundary form vanishes. No further boundary condition is required at infinity. More general core domains can mix the degenerate angular channels if rotational symmetry is relaxed.
For our condensed-matter application, the constant chiral rotation
\begin{equation*}
\chi(r) = \ee^{\ii(\theta/2)\sigma_y}\tilde{\chi}(r)
\end{equation*}
maps the boundary angle $\theta$ in Eq.~\eqref{eq:dyon_bc} directly into a bulk complex chiral mass with a fixed $\mathcal{CP}$-preserving core boundary condition,
\begin{equation*}
m_4 + \ii m_5\gamma^5 = M\,\ee^{\ii\theta\gamma^5}, \qquad
\sigma_x\tilde{\chi}(0) = +\tilde{\chi}(0).
\end{equation*}
This equivalence connects the self-adjoint extension parameter $\theta$ to the bulk chiral mass phase in continuum single-flavor models \cite{Yamagishi1983,ParwaniGoldhaber1991}, although as discussed in Section~\ref{sec:rosenberg_franz_T} below, the detailed finite-temperature response of non-Abelian or lattice-regulated monopoles depends sensitively on core structure and multiplet content \cite{GoldhaberParwaniSingh1996}.

\subsection{Bound State, Continuum Asymmetry, and the Exact Thermal Charge}
\label{sec:dyon_exact_Q}

Solving $H_{\mathrm{rad}}\chi = E\chi$ with boundary condition \eqref{eq:dyon_bc} reveals a localized bound-state sector and a continuum scattering sector in the $j = |q|-\frac{1}{2}$ channel. A normalizable exponentially decaying eigenstate
\begin{equation*}
\chi_b(r) \propto \ee^{-\kappa r}, \qquad \kappa > 0,
\end{equation*}
exists if and only if $\cos\theta < 0$ (i.e., $\frac{\pi}{2} < |\theta| \le \pi$), with inverse decay length and energy
\begin{equation}
\kappa = -M\cos\theta > 0, \qquad E_b = M\sin\theta.
\label{eq:dyon_bound_state}
\end{equation}
As $\theta$ varies across $(\frac{\pi}{2}, \pi]$, the bound state detaches from the continuum threshold $E = +M$ at $\theta = \frac{\pi}{2}$. As $\theta$ increases toward $\pi$, $E_b$ descends across the bulk gap, reaching an exact zero mode $E_b = 0$ at the $\mathcal{CP}$-even point $\theta = \pi$ (where $\kappa = M$). Crossing $\theta = \pi$ to $\theta = \pi + \epsilon$ pushes $E_b = -M\sin\epsilon$ below zero energy, flipping its ground-state occupation from empty to filled and causing a sudden jump of $2qe$ in the zero-temperature charge.

In the continuum scattering sector,
\begin{equation*}
|E| = \omega_k = \sqrt{k^2 + M^2} \ge M,
\end{equation*}
the positive- and negative-energy scattering phase shifts $\delta_\pm(k;\theta)$ differ whenever $\sin\theta \neq 0$, generating a non-vanishing continuum spectral asymmetry
\begin{equation*}
\Delta\rho(k;\theta) = \frac{1}{\pi}\frac{\dd}{\dd k}[\delta_+(k)-\delta_-(k)].
\end{equation*}

Combining the bound state and continuum contributions in Eq.~\eqref{eq:Q_trace_def} and deforming the energy integral into the complex frequency plane picks up the simple Matsubara poles of $\tanh(\beta\omega/2)$ at
\begin{equation*}
\omega = \ii\omega_n = \ii(2n+1)\pi T, \qquad n \in \mathbb{Z}.
\end{equation*}
In this way, the exact finite-temperature induced electric charge of a Dirac monopole was first obtained in Ref.~\cite{CorianoParwaniMonopole}:
\begin{equation}
\begin{gathered}
Q(T) = -\frac{e x}{\pi}\,(2q)\,\sin\theta \sum_{n=0}^{\infty} \frac{1}{(2n+1)^2 + x^2 + x\cos\theta\sqrt{(2n+1)^2 + x^2}}, \\
x = \frac{M}{\pi T}.
\end{gathered}
\label{eq:cp_exact_sec3}
\end{equation}
This result was subsequently confirmed in Ref.~\cite{DunneFeinberg2000} by constructing the $s$-wave diagonal resolvent on the half-line and obtaining an equivalent Sommerfeld--Watson real-energy integral representation. The same work also derived the non-extensive $\mathcal{CP}$-odd effective action in a constant temporal background $A_0$. The temperature limits and spatial localization of the induced charge follow from Eq.~\eqref{eq:cp_exact_sec3}, with detailed asymptotic proofs provided in Appendix~\ref{app:asymptotics}.

In the zero-temperature limit $T \to 0$, $x \to \infty$, converting the sum to a Riemann integral with $u = (2n+1)/x$ yields the zero-temperature linear law \eqref{eq:intro_witten} for $\theta \in (-\pi, \pi)$:
\begin{equation}
\begin{aligned}
\lim_{x\to\infty} Q(T) &= -\frac{e}{2\pi}(2q)\sin\theta \int_0^\infty \frac{\dd u}{u^2 + 1 + \cos\theta\sqrt{u^2 + 1}} \\
&= -\frac{e\theta}{2\pi}(2q).
\end{aligned}
\label{eq:cp_zero_T}
\end{equation}

At $\theta = \pi/2$, Eq.~\eqref{eq:cp_exact_sec3} admits a closed form for all temperatures:
\begin{equation}
Q\!\left(\theta = \frac{\pi}{2}, T\right) = -\frac{e}{4}(2q)\tanh\!\left(\frac{M}{2T}\right).
\label{eq:cp_pi_over_2}
\end{equation}

The low-temperature mid-gap regime near $\theta = \pi$ is defined by $|M\sin\theta| \ll T \ll M$. When $\theta = \pi - \epsilon$ with $0 < |\epsilon| \ll 1$ and $x \gg 1$, the low-frequency Matsubara modes ($2n+1 \ll x$) isolate the bound-state contribution (Appendix~\ref{app:asymptotics}):
\begin{equation}
\begin{aligned}
Q(\theta \approx \pi, T) &\;\simeq\; -\frac{e}{2}(2q)\tanh\!\left(\frac{M\sin\theta}{2T}\right) \\
&\;\xrightarrow{|M\sin\theta|\ll T \ll M}\; -\frac{e M}{4T}(2q)\sin\theta.
\end{aligned}
\label{eq:cp_midgap}
\end{equation}
The prefactor $1/4$ is twice the high-temperature prefactor $1/8$ below. Note, however, that because $|\epsilon| = |\pi - \theta| \ll 1$ in this regime, $\sin\theta \simeq \pi - \theta$ is indistinguishable from linear dependence on the deviation from $\pi$; only the high-temperature regime $T \gtrsim M$ probes the global $\sin\theta$ angular profile across $(-\pi, \pi]$. At the exact $\mathcal{CP}$-even ($\mathcal{T}$-invariant) point $\theta = \pi$, $Q(\pi, T) \equiv 0$ for every $T > 0$, because the two degenerate dyon states ($Q = \pm \frac{e}{2}(2q)$) enter the thermal ensemble with equal Boltzmann weight.

In the high-temperature limit $T \gg M$, $x \ll 1$, keeping the leading $\mathcal{O}(x)$ term in Eq.~\eqref{eq:cp_exact_sec3} yields
\begin{equation}
Q(T) \;\simeq\; -\frac{e M}{8 T}(2q)\sin\theta \qquad (T \gg M).
\label{eq:cp_high_T_sec3}
\end{equation}
The factor-of-$2$ reduction from Eq.~\eqref{eq:cp_midgap} ($1/4$) to Eq.~\eqref{eq:cp_high_T_sec3} ($1/8$) reflects the thermal excitation of continuum scattering states at $|E| \ge M$, whose spectral asymmetry has the opposite sign to the bound state and cancels half of its high-$T$ charge.

The induced charge density around the monopole is exponentially localized within the thermal Compton wavelength, falling off at large distances as
\begin{equation}
\rho_{\mathrm{mon}}(r, T) \;\sim\; \frac{\ee^{-2 r \sqrt{M^2 + \pi^2 T^2}}}{r^2},
\label{eq:cp_localization}
\end{equation}
where the lowest Matsubara frequency $\omega_0 = \pi T$ acts as an effective thermal screening mass in the spatial decay exponent.

For comparison, Ref.~\cite{CorianoParwaniMonopole} also evaluated the induced electric charge around an Aharonov--Bohm flux tube of fractional flux $F = e\Phi/(2\pi)$ ($|F| < 1$) in $(2+1)$-dimensional $\mathrm{QED}_3$ with a single massive Dirac fermion of mass $M$ (extending the zero-temperature fractional-charge analyses of Refs.~\cite{deSousaGerbert1989,ParwaniGoldhaber1991}), obtaining
\begin{equation}
Q_{\mathrm{AB}}(T) = -e\,\frac{F}{2}\,\sgn(M)\tanh\!\left(\frac{|M|}{2T}\right).
\label{eq:Q_AB_2d}
\end{equation}
As we shall see in Sections~\ref{sec:exact_duality} and \ref{sec:limits_holonomy}, both Eq.~\eqref{eq:cp_exact_sec3} and Eq.~\eqref{eq:Q_AB_2d} reappear in the physics of 3D topological insulators: Eq.~\eqref{eq:cp_exact_sec3} governs the full $(3+1)$-dimensional bulk-plus-boundary static response, while Eq.~\eqref{eq:Q_AB_2d} reproduces its standard $(2+1)$-dimensional surface-bound-state limit ($T \ll |m|$) with
\begin{equation*}
M \to m_s = -m_5 = -|m|\sin\theta.
\end{equation*}

\subsection{Core Model Dependence and Monopoles Inside Crystalline Axion Insulators}
\label{sec:rosenberg_franz_T}

For a specified gapped ground-state branch and electromagnetic reference, Eq.~\eqref{eq:intro_witten} constrains the fractional charge modulo $e$. It does not determine the microscopic core spectrum or the occupation of exactly degenerate levels. The relation between a vacuum angle and an effective core domain was also studied for an infinitely heavy $\mathrm{SU}(2)$ dyon coupled to one fermion isodoublet in Ref.~\cite{Yamagishi1983II}. The resulting boundary condition is Abelian and charge conserving, with no charge-exchange scattering. In the cases examined there, a Dirac mass permits a twofold ground-state degeneracy associated with fermion-number conjugation, whereas the Higgs-mass problem has a nondegenerate ground state with zero fermion number and lacks the characteristic zero mode. These results concern a different microscopic system from the single Abelian fermion used here; they do not identify its core angle or determine its thermal charge.

The finite-temperature response is correspondingly sensitive to the core domain and fermion content. A single Abelian Dirac fermion with boundary condition \eqref{eq:dyon_bc} obeys Eq.~\eqref{eq:cp_exact_sec3}, with high-temperature behavior proportional to $(M/T)\sin\theta$. A point-like 't~Hooft--Polyakov monopole coupled to an $\mathrm{SU}(2)$ isodoublet instead gives $(M/T)^2\sin 2\theta$ \cite{GoldhaberParwaniSingh1996}. The monopole series therefore cannot be transferred to an arbitrary extended core by matching only the bulk gap.

For crystalline insulators, the zero-temperature lattice calculation in Ref.~\cite{RosenbergFranz2010} established the connection between an interior monopole and fractional charge at the topological point. Reference~\cite{MonopoleCore2023} provides a complementary microscopic construction with smeared magnetic flux and Wilson regularization. In the notation of the present paper, its Hamiltonian with no pseudoscalar mass or electrostatic potential can be written, in units $\hbar=v_F=1$ and in the analytic parameter regime used there, as
\begin{equation*}
\begin{gathered}
H_{\mathrm{reg}}=\bm{\alpha}\cdot\bm{\pi}
+\beta\left(m_4+\frac{\bm{\pi}^{2}}{\Lambda_{\mathrm{UV}}}\right),
\qquad \bm{\pi}=-\ii\bm{\nabla}-e\mathbf A,\\[0.4em]
m_4<0,\qquad m_5=0,\qquad \Lambda_{\mathrm{UV}}>4|m_4|.
\end{gathered}
\end{equation*}
The covariant-Laplacian contribution is an operator, not an independently varied scalar order parameter. Its positive core contribution produces a small trivial region within the topological bulk. For flux smeared within a radius much smaller than $\Lambda_{\mathrm{UV}}^{-1}$, the interface remains at the regulator scale. The bound modes are consequently states on an inner spherical interface rather than states supported at a singular point. Their index is fixed by the enclosed flux. The inner modes pair with modes on the outer interface. Within the two-mode description of well-separated interfaces, the chiral symmetry fixes equal core and outer components in the mixed near-zero states. The numerical cumulative probability has a plateau near one half \cite{MonopoleCore2023}.

This mode-weight statement must be distinguished from the normal-ordered spectral charge used in Eq.~\eqref{eq:cp_exact_sec3}. Half the probability of one occupied eigenstate near the core does not by itself specify the reference-subtracted charge of the entire filled spectrum. The chemical potential, zero-mode occupation and order of limits must also be fixed. In the neutral thermal ensemble considered here, the response at exactly $\theta=\pi$ vanishes for every $T>0$, whereas the gapped one-sided zero-temperature branches approach half-integral charge. The zero-temperature core construction does not supply the finite-temperature occupation of its full spectrum, nor does it establish that its regulator-selected domain coincides with \eqref{eq:dyon_bc} for a general complex bulk mass. Its use of an additional chiral symmetry also requires care when comparing with a Hamiltonian containing nonzero $m_5$.

A thermal monopole law can therefore be imported into a crystalline model only after matching the low-energy radial operator and its domain. In the trivial-vacuum-core idealization developed in Section~\ref{sec:holonomy_sum_rule}, the identification is
\begin{equation*}
M=|m|,\qquad \theta=\arg(m_4+\ii m_5).
\end{equation*}
A general lattice core need not realize that domain, even when temperature is well below the bandwidth. The planar interface considered next has its boundary condition fixed by the bulk-to-vacuum mass jump, which makes the finite-temperature correspondence precise without assuming a universal monopole-core regularization.

\section{Duality Between the 3D Topological Insulator Surface and the Dirac Monopole}
\label{sec:exact_duality}

In this section we derive our main theoretical result: a unitary isomorphism between the finite-temperature static Hall response of a $(3+1)$-dimensional topological/axion insulator half-space (or a macroscopic face of a cubic TI) and the Dirac dyon problem of Section~\ref{sec:dyon_review}. This isomorphism yields a UV-finite, dimensionless, strictly $2\pi$-periodic effective axion angle $\theta_{\eff}^{\stat}(\theta, T)$ that incorporates both the localized surface Dirac cone and the full continuum of bulk scattering states.

\subsection{Half-Space Dirac Fermion and Exact Surface Spectrum}
\label{sec:half_space_surface}

Consider a three-dimensional topological/axion insulator occupying the lower half-space $z < 0$, interfaced at $z = 0$ with the trivial exterior vacuum ($z > 0$). In the continuum Dirac description \eqref{eq:H_bulk_mink}, the interior ($z < 0$) carries a constant complex mass
\begin{equation*}
m_4 + \ii m_5 = |m|\,\ee^{\ii\theta}, \qquad |m| > 0,
\end{equation*}
while the exterior vacuum ($z > 0$) is modeled as a topologically trivial insulator with $m_4 = +M_{\mathrm{vac}} \to +\infty$ and $m_5 = 0$:
\begin{equation}
\begin{gathered}
H = \alpha_x k_x + \alpha_y k_y - \ii\alpha_z\partial_z + m_4(z)\beta + m_5(z)\,(\ii\beta\gamma^5), \\
(m_4, m_5) = \begin{cases}
(|m|\cos\theta,\; |m|\sin\theta), & z < 0,\\
(M_{\mathrm{vac}} \to +\infty,\; 0), & z > 0.
\end{cases}
\end{gathered}
\label{eq:H_halfspace}
\end{equation}
We work at $\mu=0$, with no electrostatic potential or additional interface operators. The exterior mass is sent to infinity at fixed interior mass, temperature, and magnetic field before the thermal trace is taken. Applying this ideal boundary to a finite-gap material requires these energies, including the magnetic scale $\sqrt{|eB|}$, to be small compared with the exterior gap and the microscopic cutoff. A finite wall width or an independent surface potential requires its own matching calculation.
For $z > 0$, normalizable solutions with finite energy $|E| \ll M_{\mathrm{vac}}$ decay exponentially into the vacuum as
\begin{equation*}
\psi(z) \sim \ee^{-M_{\mathrm{vac}} z}\chi_0, \qquad
(\ii\alpha_z + \beta)\chi_0 = 0.
\end{equation*}
Multiplying from the left by $\beta$ yields the exact MIT-bag / vacuum boundary condition at $z = 0$:
\begin{equation}
\mathcal{P}_{\mathrm{bc}}\,\psi(x, y, 0^-) = +\psi(x, y, 0^-), \qquad \mathcal{P}_{\mathrm{bc}} \equiv \ii\alpha_z\beta.
\label{eq:mit_bag_bc}
\end{equation}
In the standard Dirac representation (Appendix~\ref{app:clifford}), $\mathcal{P}_{\mathrm{bc}}$ is Hermitian, squares to $\mathbb{I}_4$, and satisfies the algebraic relations
\begin{equation}
\begin{gathered}
[\mathcal{P}_{\mathrm{bc}}, \alpha_x] = [\mathcal{P}_{\mathrm{bc}}, \alpha_y] = [\mathcal{P}_{\mathrm{bc}}, \ii\beta\gamma^5] = 0, \\
\{\mathcal{P}_{\mathrm{bc}}, \alpha_z\} = \{\mathcal{P}_{\mathrm{bc}}, \beta\} = 0.
\end{gathered}
\label{eq:Pbc_comm}
\end{equation}
In each tangential-momentum or Landau block the domain consists of square-integrable $H^1$ spinors in the normal coordinate satisfying Eq.~\eqref{eq:mit_bag_bc}. The anticommutator with $\alpha_z$ makes the boundary form vanish for any pair of spinors in this domain. Since the $+1$ eigenspace has half the spinor dimension, it is maximal with this property and defines a self-adjoint boundary condition. The positive exterior mass selects this domain from the possible self-adjoint extensions.

The localized $(2+1)$-dimensional surface states for $z < 0$ follow by substituting the decaying ansatz
\begin{equation*}
\psi(z) = \ee^{+\kappa z}\chi, \qquad \kappa > 0, \qquad
\mathcal{P}_{\mathrm{bc}}\chi = +\chi
\end{equation*}
into Eq.~\eqref{eq:H_halfspace}. Since $\mathcal{P}_{\mathrm{bc}}\chi = +\chi$ implies $\alpha_z\chi = \ii\beta\chi$, the transverse operator acts as
\begin{equation}
\left(-\ii\kappa\alpha_z + m_4\beta\right)\chi = (\kappa + m_4)\beta\chi.
\label{eq:surface_decay_cond}
\end{equation}
Because $\beta\chi$ lies in the $-1$ eigenspace of $\mathcal{P}_{\mathrm{bc}}$, while $(\alpha_x k_x + \alpha_y k_y + m_5\ii\beta\gamma^5)\chi$ lies in the $+1$ eigenspace, the two sectors are orthogonal and must vanish separately. Thus a normalizable surface bound state exists \emph{if and only if}
\begin{equation}
\kappa = -m_4 = -|m|\cos\theta > 0 \quad\Longleftrightarrow\quad \cos\theta < 0 \qquad \left(\frac{\pi}{2} < |\theta| \le \pi\right),
\label{eq:surface_existence}
\end{equation}
precisely the same criterion as Eq.~\eqref{eq:dyon_bound_state} for the Dirac monopole. Projecting the tangential operators onto an orthonormal basis of the $+1$ eigenspace of $\mathcal{P}_{\mathrm{bc}}$ yields the exact $(2+1)$-dimensional surface Dirac Hamiltonian and dispersion:
\begin{equation}
\begin{aligned}
H_{\surf}(k_x, k_y) &= (\mathbf{k}\times\bm{\sigma})_z - (|m|\sin\theta)\,\sigma_z, \\
E_{\surf}(\mathbf{k}_\parallel) &= \pm\sqrt{k_\parallel^2 + |m|^2\sin^2\theta}.
\end{aligned}
\label{eq:H_surf_exact}
\end{equation}
Equations~\eqref{eq:surface_existence}--\eqref{eq:H_surf_exact} imply that at the time-reversal-invariant strong TI point $\theta = \pi$ ($m_4 = -|m|, m_5 = 0$), the surface Dirac cone is strictly gapless ($m_s = -m_5 = 0$) with penetration depth $\kappa^{-1} = |m|^{-1}$. Turning on a uniform bulk pseudoscalar mass automatically gaps the surface Dirac cone on every face of a crystal, with the uniform outward mass given by
\begin{equation*}
m_5 = |m|\sin\theta \neq 0, \qquad m_s = -|m|\sin\theta.
\end{equation*}
As $\theta$ decreases toward $\pi/2$ ($m_4 \to 0^-$), the surface gap $|m_5|$ approaches the bulk gap $|m|$ while the localization length
\begin{equation*}
\kappa^{-1} = (|m||\cos\theta|)^{-1}
\end{equation*}
diverges, merging the surface state smoothly into the bulk continuum at $\theta = \pi/2$.

\subsection{Exact Lowest-Landau-Level Reduction and Isomorphism to the Dirac Monopole}
\label{sec:lll_isomorphism}

To determine the exact static surface Hall conductivity $\sigma_{xy}^{\stat}(\theta, T)$---including \emph{both} the surface bound state (when $\cos\theta < 0$) and the entire $(3+1)$-dimensional bulk scattering continuum---we apply a uniform static magnetic field $\mathbf{B} = B\hat{\mathbf{z}}$ ($eB > 0$) perpendicular to the surface and use the exact St\v{r}eda thermodynamic relation \cite{Streda1982}:
\begin{equation}
\begin{aligned}
\sigma_{xy}^{\stat}(\theta, T) &= \left.\frac{\partial \rho_{\surf}(B, T)}{\partial B}\right|_{\mu = 0}, \\
\rho_{\surf}(B, T) &= \int_{-\infty}^{0}\dd z\;\rho(z; B, T),
\end{aligned}
\label{eq:streda_def}
\end{equation}
where the thermally averaged induced electric charge density per unit volume for fermions of charge $q_e = +e$ is
\begin{equation*}
\rho(z; B, T) = +\frac{e}{2}\langle[\psi^\dagger(z),\psi(z)]\rangle_T,
\end{equation*}
using the identity
\begin{equation*}
\frac{1}{2}\langle[\psi^\dagger,\psi]\rangle_T = -\frac{1}{2}\Tr[\tanh(H/2T)].
\end{equation*}

The kinetic momenta in the $(x,y)$ plane,
\begin{equation*}
\pi_x = -\ii\partial_x - e A_x, \qquad \pi_y = -\ii\partial_y - e A_y,
\end{equation*}
satisfy $[\pi_x, \pi_y] = \ii e B$ and define the magnetic ladder operators
\begin{equation}
a = \frac{\pi_x + \ii\pi_y}{\sqrt{2 e B}}, \qquad a^\dagger = \frac{\pi_x - \ii\pi_y}{\sqrt{2 e B}}, \qquad [a, a^\dagger] = 1.
\label{eq:ladder_ops}
\end{equation}
Then the in-plane kinetic term takes the form
\begin{equation}
\alpha_x \pi_x + \alpha_y \pi_y = \sqrt{2 e B}\left(\frac{\alpha_x - \ii\alpha_y}{2}\,a + \frac{\alpha_x + \ii\alpha_y}{2}\,a^\dagger\right).
\label{eq:inplane_kinetic}
\end{equation}
The $z$-component of the Dirac spin operator is
\begin{equation*}
\Sigma_z \equiv -\ii\alpha_x\alpha_y = \mathrm{diag}(\sigma_z, \sigma_z).
\end{equation*}
It commutes with the entire transverse Hamiltonian and with the boundary projector:
\begin{equation}
[\Sigma_z, \alpha_z] = [\Sigma_z, \beta] = [\Sigma_z, \ii\beta\gamma^5] = [\Sigma_z, \mathcal{P}_{\mathrm{bc}}] = 0.
\label{eq:Sigmaz_comm}
\end{equation}
Expanding any eigenstate of $H$ in the orthonormal harmonic-oscillator basis $|N\rangle$, with
\begin{equation*}
a^\dagger a |N\rangle = N|N\rangle,
\end{equation*}
and degeneracy $\frac{eB}{2\pi}$ per unit area for each $N \ge 0$, separates the spectrum into higher Landau levels and the lowest Landau level. Every state with $N \ge 1$ couples spin-up ($\Sigma_z = +1$) in oscillator level $|N\rangle$ to spin-down ($\Sigma_z = -1$) in level $|N-1\rangle$. In the four-dimensional $(|N,\uparrow\rangle, |N-1,\downarrow\rangle)$ block at fixed $z$, projecting the matrices of Appendix~\ref{app:clifford} yields
\begin{equation}
H_N = \begin{pmatrix} H_\perp(z) & \sqrt{2 N e B}\,\sigma_x \\ \sqrt{2 N e B}\,\sigma_x & H_\perp'(z) \end{pmatrix},
\end{equation}
with transverse blocks and boundary conditions
\begin{equation}
\begin{aligned}
H_\perp(z) &= -\ii\sigma_x\partial_z + m_4\sigma_z - m_5\sigma_y, & \sigma_y\chi_\uparrow(0) &= +\chi_\uparrow(0), \\
H_\perp'(z) &= +\ii\sigma_x\partial_z + m_4\sigma_z - m_5\sigma_y, & \sigma_y\chi_\downarrow(0) &= -\chi_\downarrow(0).
\end{aligned}
\end{equation}
The $m_5$ matrix $-\sigma_y$ enters both spin blocks with the same sign, while the kinetic term $\pm\ii\sigma_x\partial_z$ and boundary condition $\sigma_y\chi(0) = \pm\chi(0)$ flip sign between the two blocks. The unitary operator and block boundary projector are
\begin{equation*}
\mathcal{U} \equiv \tau_y \otimes \sigma_x, \qquad
\mathcal{P}_N = \tau_z \otimes \sigma_y.
\end{equation*}
Here $\mathcal{U}$ acts as $\tau_y$ between the $\Sigma_z = \pm 1$ blocks and $\sigma_x$ within each block. It consequently anticommutes with $H_N$ and commutes with $\mathcal{P}_N$:
\begin{equation}
\begin{gathered}
\mathcal{U}\,H_N\,\mathcal{U}^{-1} = -H_N, \\
\mathcal{U}\,\mathcal{P}_N\,\mathcal{U}^{-1} = +\mathcal{P}_N \qquad \forall\; N \ge 1.
\end{gathered}
\label{eq:higher_LL_sym}
\end{equation}
The commutation with $\mathcal P_N$ means that $\mathcal U$ preserves the boundary domain. Every eigenstate of $H_N$ ($N \ge 1$) with energy $+E$ is therefore paired with an eigenstate of energy $-E$ having the same norm in the reduced block at each depth,
\begin{equation*}
|\psi_E(z)|^2 = |\psi_{-E}(z)|^2,
\end{equation*}
at every $z \le 0$. The paired states interchange spin sectors with different oscillator indices, whose individual in-plane densities need not agree. Summing the complete guiding-center degeneracy gives the same uniform density $eB/(2\pi)$ for either oscillator level. All higher Landau levels consequently cancel from the planar charge density $\rho(z;B,T)$ at $\mu=0$, where the thermal charge weight is odd in energy. Nonzero chemical potential, an electrostatic potential, or a laterally inhomogeneous geometry requires a separate calculation.

The lowest Landau level $N = 0$ is annihilated by $a|0\rangle = 0$ and must simultaneously lie in the nullspace of $(\alpha_x + \ii\alpha_y)/2$, selecting strictly the two-dimensional $\Sigma_z = +1$ spinor subspace, where the spectral symmetry $\mathcal{U}$ is absent. Introducing the depth coordinate $r \equiv -z \in [0, \infty)$ and projecting onto the $\Sigma_z = +1$ subspace (Appendix~\ref{app:clifford}), we obtain the two-component $(1+1)$-dimensional Hamiltonian
\begin{equation}
H_{\LLL} = \ii\sigma_x\frac{\dd}{\dd r} + |m|\left(\cos\theta\,\sigma_z - \sin\theta\,\sigma_y\right), \qquad r \in [0, \infty),
\label{eq:H_LLL_orig}
\end{equation}
subject to the boundary condition at $r = 0$ ($z = 0$):
\begin{equation}
\sigma_y\,\chi(0) = +\chi(0).
\label{eq:bc_LLL_orig}
\end{equation}
For $eB<0$, the unpaired oscillator instead has $\Sigma_z=-1$, and the normal Hamiltonian has kinetic term $-\ii\sigma_x\partial_r$ with boundary condition $\sigma_y\chi(0)=-\chi(0)$. Conjugation by $\sigma_z$ maps this operator and its domain to Eqs.~\eqref{eq:H_LLL_orig}--\eqref{eq:bc_LLL_orig} with $\theta\to-\theta$. The oddness of the thermal angular function then makes the induced charge density odd in $B$. The following derivation uses $eB>0$.

The constant $\mathrm{U}(1)_5$ chiral rotation
\begin{equation*}
\chi(r) = \exp\!\left(-\ii\frac{\theta}{2}\sigma_x\right)\tilde{\chi}(r)
\end{equation*}
transforms Eqs.~\eqref{eq:H_LLL_orig}--\eqref{eq:bc_LLL_orig} into
\begin{equation}
\begin{gathered}
\tilde{H}_{\LLL} = \ii\sigma_x\frac{\dd}{\dd r} + |m|\,\sigma_z, \\
\left(\cos\theta\,\sigma_y - \sin\theta\,\sigma_z\right)\tilde{\chi}(0) = +\tilde{\chi}(0).
\end{gathered}
\label{eq:H_LLL_rotated}
\end{equation}
For comparison, the Dirac monopole lowest partial wave \eqref{eq:H_rad_dyon}--\eqref{eq:dyon_bc} at angle $\theta_{\mathrm{mon}}$ has Hamiltonian and boundary matrix
\begin{equation*}
H_{\mathrm{rad}} = -\ii\sigma_y\partial_r + M\sigma_z, \qquad
\cos\theta_{\mathrm{mon}}\sigma_x + \sin\theta_{\mathrm{mon}}\sigma_z.
\end{equation*}
The constant unitary transformation
\begin{equation*}
W = \ee^{-\ii\frac{\pi}{4}\sigma_z}
\end{equation*}
puts these into the form of Eq.~\eqref{eq:H_LLL_rotated}:
\begin{equation}
\begin{gathered}
W H_{\mathrm{rad}} W^\dagger = \ii\sigma_x\frac{\dd}{\dd r} + M\sigma_z, \\
\begin{aligned}
&W\left(\cos\theta_{\mathrm{mon}}\,\sigma_x + \sin\theta_{\mathrm{mon}}\,\sigma_z\right)W^\dagger \\
&\qquad = \cos\theta_{\mathrm{mon}}\,\sigma_y + \sin\theta_{\mathrm{mon}}\,\sigma_z,
\end{aligned}
\end{gathered}
\label{eq:monopole_channel_map}
\end{equation}
which coincides with Eq.~\eqref{eq:H_LLL_rotated} upon identifying $M = |m|$ and $\theta_{\mathrm{mon}} = -\theta$.
The product of the chiral rotation with $W$ maps the monopole radial spinor to the original lowest-level spinor. It is a constant unitary operator on $L^2([0,\infty),\mathbb C^2)$ and maps the $H^1$ monopole domain at angle $-\theta$ onto the lowest-level domain in Eq.~\eqref{eq:bc_LLL_orig}. Thus the correspondence includes the boundary condition as well as the differential operator.

The correspondence therefore applies to the spectrally asymmetric $N=0$ lowest Landau level of the topological-insulator half-space in a perpendicular static field $\mathbf{B}=B\hat{\mathbf z}$, with $eB>0$. The bulk mass and vacuum boundary condition are
\begin{equation*}
m = |m|\ee^{\ii\theta}, \qquad \ii\alpha_z\beta\psi(0)=\psi(0).
\end{equation*}
The resulting half-line operator is unitarily equivalent to the $j = |q|-\frac{1}{2}$ lowest partial wave \eqref{eq:H_rad_dyon}--\eqref{eq:dyon_bc} of a $(3+1)$-dimensional Dirac fermion of real mass $M = |m|$ in a Dirac magnetic monopole background at opposite boundary angle $\theta_{\mathrm{mon}} = -\theta$, with the Landau-level area degeneracy $\frac{|eB|}{2\pi}$ replacing the monopole degeneracy
\begin{equation*}
2|q| = \frac{|e\Phi_B|}{2\pi}.
\end{equation*}

The relative sign $\theta_{\mathrm{mon}} = -\theta$ can be checked by solving
\begin{equation*}
\tilde{H}_{\LLL}\tilde{\chi} = E_b\tilde{\chi}, \qquad
\tilde{\chi}(r) = \ee^{-\kappa r}\tilde{\chi}_0, \qquad \kappa > 0,
\end{equation*}
for a normalizable bound state. This yields
\begin{equation}
\kappa = -|m|\cos\theta > 0 \quad (\text{iff } \cos\theta < 0), \qquad E_b = -|m|\sin\theta = -m_5,
\label{eq:LLL_bound_state}
\end{equation}
matching Eq.~\eqref{eq:dyon_bound_state} at $\theta_{\mathrm{mon}} = -\theta$ (where $E_b^{\mathrm{mon}}(-\theta) = -M\sin\theta$) and reproducing the unpaired $N=0$ Landau level of the $(2+1)$-dimensional surface Dirac Hamiltonian \eqref{eq:H_surf_exact}.

\subsection{Exact Boundary Green's Function, Spatial Profile, and \texorpdfstring{$\theta_{\eff}^{\stat}(\theta, T)$}{Effective Axion Angle}}
\label{sec:exact_greens_fn}

The total induced charge density $\rho(z, T)$ can be evaluated directly and non-perturbatively from the exact Matsubara resolvent Green's function on $r, r' \in [0,\infty)$,
\begin{equation*}
\begin{gathered}
G(r, r'; \ii\omega_n) \equiv \langle r | (\tilde{H}_{\LLL} - \ii\omega_n)^{-1} | r' \rangle,
\\
\omega_n = (2n+1)\pi T, \qquad n \in \mathbb{Z}.
\end{gathered}
\end{equation*}
This avoids computing bound-state and continuum phase shifts separately, which requires careful handling of threshold states at $k=0$. The thermal factor can be written as
\begin{equation}
\frac{1}{2}\tanh\!\left(\frac{E}{2T}\right) = T\sum_{n=-\infty}^{\infty}\frac{1}{E - \ii\omega_n} = 2 T \sum_{n=0}^{\infty} \re\!\left(\frac{1}{E - \ii\omega_n}\right),
\label{eq:matsubara_tanh_id}
\end{equation}
where the sum over all integers is defined by symmetric pairing of positive and negative Matsubara frequencies; the folded real-part sum is convergent. The thermally averaged charge density at depth $r = -z > 0$ (for fermions of charge $q_e = +e$ in $eB > 0$; reversing $q_e \to -e$ at fixed $B > 0$ flips both the charge prefactor and the LLL spin projection $\Sigma_z = +1 \to -1$, leaving $\rho \propto q_e^2 B = e^2 B$ unchanged) is
\begin{equation}
\rho(r, T) = -2 e T \left(\frac{e B}{2\pi}\right) \sum_{n=0}^{\infty} \re\,\tr\!\left[G(r, r; \ii\omega_n) - G_{\mathrm{free}}(r, r; \ii\omega_n)\right],
\label{eq:rho_from_G}
\end{equation}
where the homogeneous bulk free Green's function $G_{\mathrm{free}}$ vanishes in the even-in-$\omega_n$ trace anyway (the infinite uniform bulk has zero net charge at $\mu = 0$).

The matrix derivation of $G(r, r'; \ii\omega_n)$ on the half-line is carried out in Appendix~\ref{app:greens_fn}, paralleling the $s$-wave monopole diagonal resolvent calculation of Ref.~\cite{DunneFeinberg2000} evaluated directly on the imaginary Matsubara axis $z = \ii\omega_n$. Exponential decay as $r \to \infty$ has decay constant
\begin{equation*}
\kappa(\omega) = \sqrt{|m|^2 + \omega^2}.
\end{equation*}
Imposing this decay, the rotated boundary condition \eqref{eq:H_LLL_rotated} at $r = 0$, and the unit jump discontinuity across $r = r'$ uniquely fixes the boundary-reflected Green's function $G_{\mathrm{bnd}} \equiv G - G_{\mathrm{free}}$ to have the compact even-in-$\omega$ trace (cf.\ the diagonal resolvent in Ref.~\cite{DunneFeinberg2000}):
\begin{equation}
\re\,\tr\,G_{\mathrm{bnd}}(r, r; \ii\omega) = -\frac{|m|\sin\theta}{\sqrt{|m|^2 + \omega^2} + |m|\cos\theta}\;\ee^{-2 r \sqrt{|m|^2 + \omega^2}}.
\label{eq:G_bnd_exact}
\end{equation}
For $\cos\theta < 0$, the denominator $\sqrt{|m|^2 + \omega^2} + |m|\cos\theta$ has simple zeros on the real-energy axis at
\begin{equation*}
\ii\omega = \pm E_b = \mp|m|\sin\theta.
\end{equation*}
These zeros symmetrize the single bound-state pole of $G_{\mathrm{bnd}}(z)$ at $z = E_b$ under $\omega \to -\omega$, automatically encoding the localized bound state \eqref{eq:LLL_bound_state}, while the branch cut along
\begin{equation*}
\omega = \pm\ii\sqrt{k^2+|m|^2}
\end{equation*}
encodes the bulk scattering continuum.

Substituting Eq.~\eqref{eq:G_bnd_exact} into Eq.~\eqref{eq:rho_from_G} yields the spatial charge density profile at positive depth inside the TI ($z<0$):
\begin{equation}
\rho(z, T) = 2 e T \left(\frac{e B}{2\pi}\right) \sum_{n=0}^{\infty} \frac{|m|\sin\theta}{\sqrt{|m|^2 + \omega_n^2} + |m|\cos\theta}\;\ee^{-2|z|\sqrt{|m|^2 + \omega_n^2}},
\label{eq:rho_z_exact}
\end{equation}
Here $\omega_n = (2n+1)\pi T$, and the local sum converges for every $r=|z|>0$. At the ideal sharp boundary its large-frequency terms instead give the integrable logarithmic behavior
\begin{equation*}
\rho(r,T)=\frac{e^2 B|m|\sin\theta}{2\pi^2}
\ln\!\left(\frac{1}{|m|r}\right)+\mathcal{O}(1),\qquad r\to0^+.
\end{equation*}
A resolved interface or microscopic completion is needed to assign a pointwise charge density at the boundary. The depth-integrated charge remains ultraviolet finite. Integrating Eq.~\eqref{eq:rho_z_exact} over the interior $z \in (-\infty, 0]$ gives the induced surface charge density per unit area,
\begin{equation}
\begin{aligned}
\rho_{\surf}(B, T) &= \int_{-\infty}^{0}\dd z\,\rho(z, T) \\
&= e T \left(\frac{e B}{2\pi}\right) \sum_{n=0}^{\infty} \frac{|m|\sin\theta}{|m|^2 + \omega_n^2 + |m|\cos\theta\sqrt{|m|^2 + \omega_n^2}}.
\end{aligned}
\label{eq:rho_surf_exact}
\end{equation}
When the bound state exists and $\sin\theta > 0$, Eq.~\eqref{eq:LLL_bound_state} places it at negative energy $E_b = -|m|\sin\theta < 0$, so a fermion of charge $q_e = +e$ produces a positive charge density $\rho_{\surf} > 0$, consistent with the opposite sign $\theta_{\mathrm{mon}} = -\theta$ in the unitary map of Eq.~\eqref{eq:monopole_channel_map}. Comparing with Eq.~\eqref{eq:cp_exact_sec3} in its $q>0$ convention, the charge per unit flux quantum matches
\begin{equation*}
Q_{\mathrm{mon}}(-\theta, T)/(2q) = +e\,\theta_{\eff}^{\stat}(\theta, T)/(2\pi).
\end{equation*}
Applying the St\v{r}eda formula \eqref{eq:streda_def} and setting $x \equiv |m|/(\pi T)$ gives the static surface Hall conductivity and effective axion angle:
\begin{equation}
\begin{aligned}
\sigma_{xy}^{\stat}(\theta, T) &= \frac{e^2}{2\pi h}\,\theta_{\eff}^{\stat}(\theta, T), \\
\theta_{\eff}^{\stat}(\theta, T) &= 2 x \sin\theta \sum_{n=0}^{\infty} \frac{1}{(2n+1)^2 + x^2 + x\cos\theta\sqrt{(2n+1)^2 + x^2}}.
\end{aligned}
\label{eq:theta_eff_exact}
\end{equation}
Equation~\eqref{eq:theta_eff_exact} is the monopole charge series first obtained in Ref.~\cite{CorianoParwaniMonopole}, with the normalization and boundary-angle map fixed by the unitary map in Eq.~\eqref{eq:monopole_channel_map}. The series was subsequently confirmed by a different method in Ref.~\cite{DunneFeinberg2000}. By Sommerfeld--Watson contour deformation, it equals the real-energy spectral integral, Eq.~(18) of that reference, up to overall normalization $-\pi Q/(qe)$:
\begin{equation}
\begin{aligned}
\theta_{\eff}^{\stat}(\theta, T) &= \pi\tanh\!\left(\frac{|m|\sin\theta}{2T}\right)\Theta(-\cos\theta) \\
&\quad + \sin\theta\cos\theta\int_{1}^{\infty}\frac{\dd u}{\sqrt{u^2 - 1}}\,\frac{\tanh\bigl(|m|u/(2T)\bigr)}{u^2 - \sin^2\theta}.
\end{aligned}
\label{eq:theta_eff_df_int}
\end{equation}

The effective angle $\theta_{\eff}^{\stat}(\theta, T)$ defined by Eq.~\eqref{eq:theta_eff_exact} is dimensionless, depending only on $\theta$ and $x = |m|/(\pi T)$. Its Matsubara series converges absolutely as $\sum_{n} (2n+1)^{-2} < \infty$, with no ultraviolet cutoff or ad-hoc subtraction. Because Eq.~\eqref{eq:theta_eff_exact} depends on $\theta$ purely through $\sin\theta$ and $\cos\theta$, it also establishes strict $2\pi$-periodicity and $\mathcal{T}$/$\mathcal{P}$ oddness:
\begin{equation*}
\begin{aligned}
\theta_{\eff}^{\stat}(\theta + 2\pi, T) &= \theta_{\eff}^{\stat}(\theta, T), \\
\theta_{\eff}^{\stat}(-\theta, T) &= -\theta_{\eff}^{\stat}(\theta, T).
\end{aligned}
\end{equation*}
These relations hold for all $T > 0$, with the response vanishing at both time-reversal-invariant points $\theta = 0$ and $\theta = \pi$.

Under this unitary correspondence, the surface charge per flux quantum matches the monopole charge $Q_{\mathrm{mon}}(\theta_{\mathrm{mon}}, T)/(2q)$ evaluated at $\theta_{\mathrm{mon}} = -\theta$, namely $+e\,\theta_{\eff}^{\stat}(\theta, T)/(2\pi)$. Consequently, this correspondence alone does not supply an opposing sign for charge neutrality of an interior monopole: neutrality instead follows from the opposite normal orientation of an interior cavity boundary, which maps a trivial-vacuum monopole core to
\begin{equation*}
\theta_{\mathrm{mon}}^{\mathrm{core}} = +\theta, \qquad
Q_{\mathrm{core}} = -e(2q)\,\theta_{\eff}^{\stat}(\theta, T)/(2\pi),
\end{equation*}
as derived explicitly from the core boundary condition in Section~\ref{sec:holonomy_sum_rule}.

\subsection{The Three Physical Regimes and Thermal Layer Compression}
\label{sec:three_regimes}

\begin{figure}[t]
\centering
\includegraphics[width=0.98\textwidth]{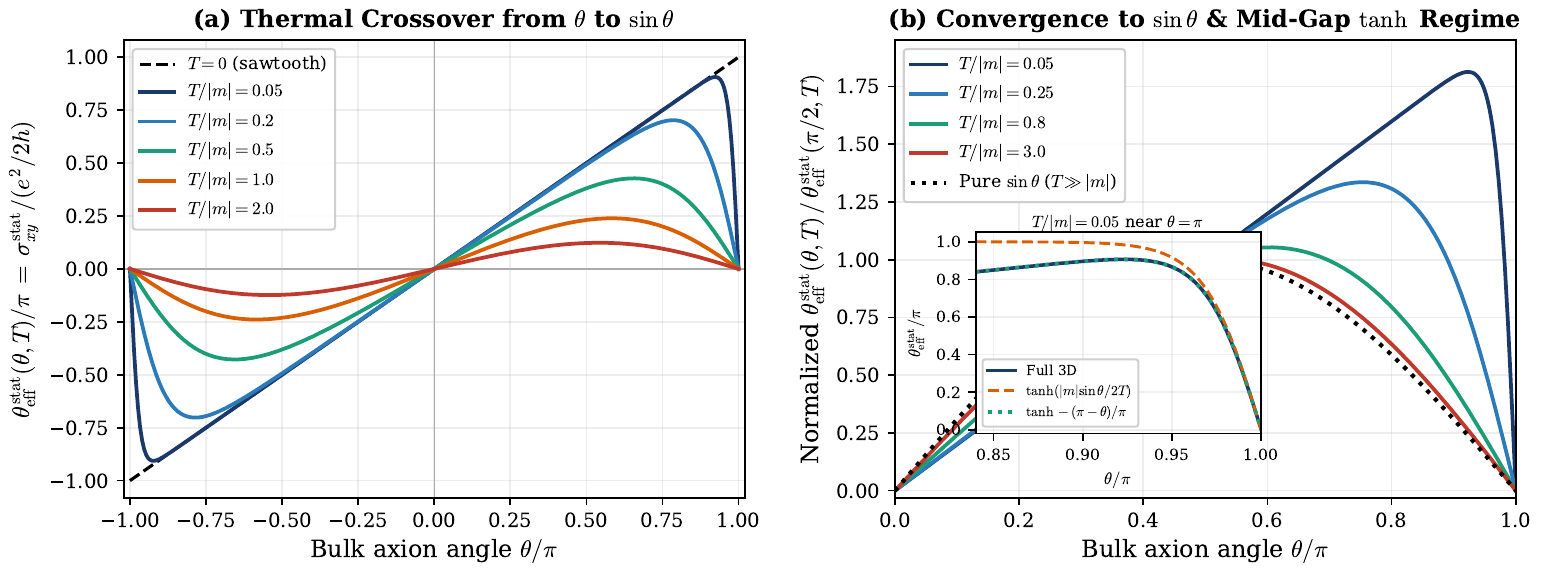}
\caption{\textbf{Finite-temperature crossover from the zero-temperature sawtooth ($\theta$) to the harmonic $\sin\theta$ law first obtained in Ref.~\cite{CorianoParwaniMonopole} and confirmed in Ref.~\cite{DunneFeinberg2000}.} (a) Effective static axion angle $\theta_{\eff}^{\stat}(\theta, T)/\pi = \sigma_{xy}^{\stat}/(e^2/2h)$ from Eq.~\eqref{eq:theta_eff_exact} vs.\ $\theta/\pi \in [-1,1]$ across temperatures $T/|m|$. For any $T > 0$, the discontinuity at $\theta = \pm\pi$ is smoothed into a strictly $2\pi$-periodic curve vanishing at $\theta = 0, \pm\pi$. (b) Normalized angular profile $\theta_{\eff}^{\stat}(\theta, T)/\theta_{\eff}^{\stat}(\pi/2, T)$ on $[0,\pi]$, showing convergence to pure $\sin\theta$ for $T \gg |m|$. \emph{Inset:} Zoom near $\theta = \pi$ at $T/|m| = 0.05$, comparing the full 3D half-space curve (solid navy), the pure surface bound-state $\tanh(|m|\sin\theta / 2T)$ term (dashed orange), and the asymptotic expansion $\tanh(|m|\sin\theta/2T) - (\pi-\theta)/\pi$ of Eq.~\eqref{eq:midgap_ti_law} (dotted teal), illustrating the visible $-\epsilon/\pi$ bulk continuum offset.}
\label{fig:theta_crossover}
\end{figure}

Figure~\ref{fig:theta_crossover} displays the numerical evaluation of $\theta_{\eff}^{\stat}(\theta, T)$ from Eq.~\eqref{eq:theta_eff_exact} across angles and temperatures. The behavior separates into a zero-temperature topological regime, a mid-gap surface regime near $\theta = \pi$, and a high-temperature regime below the crystal bandwidth.

In the zero-temperature topological regime $T \ll |m_5| \le |m|$, Eq.~\eqref{eq:theta_eff_exact} converges to the linear sawtooth for $\theta \in (-\pi, \pi)$ and $x \to \infty$ (Appendix~\ref{app:asymptotics}):
\begin{equation*}
\theta_{\eff}^{\stat}(\theta, 0^+) = \theta, \qquad
\sigma_{xy}^{\stat}(\theta, 0^+) = \frac{e^2}{h}\frac{\theta}{2\pi}.
\end{equation*}
This agrees with zero-temperature heat-kernel and $\eta$-function evaluations of chiral-bag boundary Hall conductivities \cite{KurkovVassilevich2017,MateosGuilarteVassilevich2019}. The full zero-temperature angular law is also already contained in the physical nonlocal polarization kernel of Ref.~\cite{FialkovskyKurkovVassilevich2019}. Its form factor $Q$ includes both normal-coordinate integrations, while $Q_3$ is the physical $(2+1)$-dimensional kernel with mass $m_5$. The zero-boundary-momentum limit requires integrating these kernels over the remaining boundary coordinates. For the principal branch $0<|\theta|<\pi$, Eqs.~(71), (B9) and (A7) of that reference give
\begin{equation*}
\begin{aligned}
\int_0^\infty \dd z\;\ee^{-2m_4z}K_0(2|m|z)
&= \frac{\arccos(m_4/|m|)}{2\sqrt{|m|^2-m_4^2}}
 = \frac{|\theta|}{2|m_5|}, \\
\frac{\int \dd^3x_E^\parallel\;Q(x_E^\parallel,m_4,m_5)}
{\int \dd^3x_E^\parallel\;Q_3(x_E^\parallel,m_5)}
&= \frac{|\theta|}{\pi}.
\end{aligned}
\end{equation*}
The factor $\sgn(m_5)$ in the massive $(2+1)$-dimensional response then restores the signed angle. The coordinate-space asymptotes in that work, Eqs.~(77)--(78), are distinct from this integrated limit.

The electromagnetic reference must be matched as well. The axial-mass Pauli--Villars prescription in Ref.~\cite{FialkovskyKurkovVassilevich2019} adds a local quarter-level boundary Chern--Simons term; Eq.~(74) of that reference reads
\begin{equation*}
Q_{\mathrm{ren}}(x^\parallel)
=Q(x^\parallel)+\frac{e^2\sgn(m_5)}{8\pi\ii}\,\delta^{(3)}(x^\parallel).
\end{equation*}
This contact term contributes at zero momentum and cancels the physical contribution in the large-axial-mass subtraction limit of that reference. The kernel ratio above compares the physical terms, not the full renormalized kernels. Comparing with the positive-real-mass exterior of Eq.~\eqref{eq:H_halfspace} requires subtracting this reference contribution and using the same surface orientation. With that common normalization, the known zero-temperature, zero-field kernel gives the linear angular response above. Our LLL construction extends it to finite-temperature static response, including the bulk continuum, with $\sigma_{xy}^{\stat}(0,T)=0$. The value at $\theta=0$ follows continuously. The limits $\theta\to\pm\pi^\mp$ are taken after the zero-temperature and zero-momentum limits, because the exactly gapless surface at $m_5=0$, $m_4<0$ makes these limits noncommuting. They give the half-quantized surface Hall conductivity
\begin{equation*}
\sigma_{xy} = \pm \frac{e^2}{2h}.
\end{equation*}
At $\theta = \pi/2$, the result is exact for all $T$ \cite{CorianoParwaniMonopole,DunneFeinberg2000}:
\begin{equation*}
\theta_{\eff}^{\stat}(\frac{\pi}{2}, T) = \frac{\pi}{2}\tanh(|m|/2T).
\end{equation*}

The mid-gap surface regime $|m_5| \ll T \ll |m|$ occurs near $\theta = \pi$. When the bulk mass $|m|$ is much larger than the $\mathcal{T}$-breaking mass
\begin{equation*}
|m_5| = |m||\sin\theta|,
\end{equation*}
with $\theta = \pi - \epsilon$ and $|\epsilon| \ll 1$, bulk continuum states remain thermally suppressed for $T \ll |m|$, and Eq.~\eqref{eq:theta_eff_exact} (equivalently Eq.~\eqref{eq:theta_eff_df_int} \cite{DunneFeinberg2000}) reduces to (Appendix~\ref{app:asymptotics}):
\begin{equation}
\begin{aligned}
\theta_{\eff}^{\stat}(\pi - \epsilon, T) &= \pi\tanh\!\left(\frac{|m|\sin\theta}{2T}\right) - \epsilon + \mathcal{O}\!\left(\epsilon\,\ee^{-|m|/T}\right) \\
&\;\xrightarrow{|m_5| \ll T \ll |m|}\; \frac{\pi|m|}{2T}\sin\theta.
\end{aligned}
\label{eq:midgap_ti_law}
\end{equation}
The leading $\pi\tanh(m_5/2T)$ term is the standard $(2+1)$-dimensional massive surface Dirac response \cite{CorianoParwaniMonopole,Dunne1999,DunneFeinberg2000}, while the $-\epsilon$ offset represents the residual zero-temperature bulk continuum contribution (clearly visible in the inset of Fig.~\ref{fig:theta_crossover}(b)). Because $|m||\sin\theta| \ll T \ll |m|$ requires $|\epsilon| = |\pi - \theta| \ll 1$, the expansion
\begin{equation*}
\sin\theta = \epsilon + \mathcal{O}(\epsilon^3)
\end{equation*}
is indistinguishable from linear $\pi - \theta$ in this regime. The response observed below the bulk gap is therefore the linear thermal smoothing of the $\theta = \pi$ discontinuity,
\begin{equation*}
\sigma_{xy}^{\stat} \simeq \frac{e^2}{4h}\frac{m_5}{T},
\end{equation*}
rather than the full harmonic $\sin\theta$ angular dependence.

The high-temperature regime satisfies $|m| \ll T \ll W_{\mathrm{band}}$. Testing the global $\sin\theta$ angular form across the full circle $\theta \in [-\pi, \pi]$ requires reaching temperatures comparable to or exceeding the bulk mass ($T \gtrsim |m|$, while remaining well below the crystal bandwidth $W_{\mathrm{band}}$). Here $x = |m|/(\pi T) \ll 1$, and Eq.~\eqref{eq:theta_eff_exact} expands uniformly across $\theta \in [-\pi,\pi]$ as (Appendix~\ref{app:asymptotics}):
\begin{equation}
\begin{aligned}
\theta_{\eff}^{\stat}(\theta, T) &= \frac{\pi|m|}{4T}\sin\theta \\
&\quad - \frac{7\zeta(3)}{4\pi^2}\left(\frac{|m|}{T}\right)^2\sin\theta\cos\theta + \mathcal{O}\!\left(\frac{|m|^3}{T^3}\right),
\end{aligned}
\label{eq:highT_ti_expansion}
\end{equation}
yielding
\begin{equation*}
\sigma_{xy}^{\stat}(\theta, T) \simeq \frac{e^2}{8h}\frac{|m|}{T}\sin\theta,
\end{equation*}
with a factor-of-$2$ reduction relative to Eq.~\eqref{eq:midgap_ti_law} due to the opposing spectral asymmetry of bulk continuum states.

Finally, Eq.~\eqref{eq:rho_z_exact} governs the spatial extent of the surface Hall polarization layer into the bulk. Because every term in the Matsubara sum \eqref{eq:rho_z_exact} carries the exponential factor $\ee^{-2|z|\sqrt{|m|^2 + \omega_n^2}}$ with $\omega_n = (2n+1)\pi T \ge \pi T$, the bulk scattering continuum cancels the slower bound-state tail $(2|m||\cos\theta|)^{-1}$ identically even at low temperature $T \ll |m|$. For $\sin\theta\ne0$, the nonvanishing charge profile illustrated in Fig.~\ref{fig:profile_and_laws}(a) therefore has asymptotic thermal Compton depth $\xi_T$ for \emph{every} $T > 0$ (approaching $(2|m|)^{-1}$ as $T \to 0^+$, and $(2\pi T)^{-1}$ for $T \gg |m|$):
\begin{equation}
\begin{gathered}
\rho(z, T) \;\sim\; \ee^{-|z|/\xi_T}, \\
\xi_T = \frac{1}{2\sqrt{|m|^2 + \pi^2 T^2}} \;\xrightarrow{T \gg |m|}\; \frac{1}{2\pi T}.
\end{gathered}
\label{eq:thermal_compton_depth}
\end{equation}
This is the exact planar-boundary counterpart of the radial thermal compression \eqref{eq:cp_localization} around a point Dirac monopole.

\section{Non-Commuting Kinematic Limits, Smooth Bulk Domain Walls, and \texorpdfstring{Finite-$T$}{Finite-T} Large Gauge Invariance}
\label{sec:limits_holonomy}

At zero temperature, the low-energy topological response is characterized by the bulk phase $\theta$, together with the interface and the chosen ground-state branch. The phase is quantized only when an appropriate symmetry pins it; a finite uniform bulk pseudoscalar mass generally moves it away from $\pi$. At nonzero temperature, a single replacement $\theta\to\theta_{\eff}(T)$ in a local Chern--Simons action does not describe all response limits or spatial mass profiles. The distinction between a temperature-independent intrinsic contribution and the thermal response of conduction- and valence-band states was analyzed for two-dimensional quantum anomalous Hall models in Ref.~\cite{TutschkuEtAl2020}.

At $T > 0$, we compute the exact 1-loop $(3+1)$-dimensional bulk response for a \emph{smooth} domain wall and resolve its apparent conflict with the $T$-independence of the Fujikawa Jacobian. We also demonstrate the non-commutativity of the static ($\omega=0,\mathbf{q}\to 0$) and homogeneous/optical ($\mathbf{q}=0,\omega\to 0$) kinematic limits. The finite-temperature holonomy twist-averaging identity then establishes the exact charge-neutrality and large-gauge closure for a spherical TI shell enclosing a trivial-vacuum monopole cavity.

\subsection{Smooth Bulk Domain Walls: The 1-Loop Triangle Diagram and the Fujikawa Paradox}
\label{sec:smooth_bulk_wall}

Suppose that instead of a sharp interface to vacuum ($m_4 \to +\infty$), the chiral mass phase $\theta(z)$ varies \emph{smoothly} over a wide domain-wall thickness $W \gg |m|^{-1}$ at fixed mass modulus $|m|$, so that everywhere
\begin{equation*}
m_4(z) = |m|\cos\theta(z), \qquad
m_5(z) = |m|\sin\theta(z).
\end{equation*}
In the gradient expansion ($|\partial\theta| \ll |m|$), the local parity-odd electromagnetic response is extracted by differentiating the Euclidean one-loop effective action
\begin{equation*}
\Gamma_{\eff}[A; \theta, T] = -\Tr\ln(\slashed{D}_E + M)
\end{equation*}
with respect to $\theta$ at fixed $|m|$, using a $\theta$-independent Pauli--Villars regulator.

The mass derivative and the rationalized Euclidean propagator obey
\begin{equation*}
\begin{gathered}
\partial_\theta M = \ii\gamma_5^E M,\\[0.4em]
(\slashed{D}_E + M)(-\slashed{D}_E + M^\dagger) = -\slashed{D}_E^2 + |m|^2.
\end{gathered}
\end{equation*}
The $\theta$-derivative therefore reduces to
\begin{equation}
\begin{aligned}
\frac{\partial\Gamma_{\eff}}{\partial\theta} &= -\Tr\!\left[(\slashed{D}_E + M)^{-1}\,\ii\gamma_5^E M\right]\\[0.4em]
&= -\Tr\!\left[\ii\gamma_5^E\,|m|^2\,(-\slashed{D}_E^2 + |m|^2)^{-1}\right],
\end{aligned}
\label{eq:bulk_dgamma_dtheta}
\end{equation}
in which the angle $\theta$ cancels identically from the local bulk trace.

Evaluating the static three-point triangle diagram $\langle J_4(\mathbf{p}_1) J_j(\mathbf{p}_2) \delta M(\mathbf{q})\rangle_T$ at zero external Matsubara frequencies to order $\mathcal{O}(\mathbf{p}_1 \mathbf{p}_2)$ (Appendix~\ref{app:bulk_triangle}), we obtain the UV-finite result
\begin{equation}
\left.\frac{\partial\mathcal{L}_{\eff, E}^{(F\tilde{F})}}{\partial\theta}\right|_{\text{static 1-loop}}
= -\ii\,\frac{e^2}{32\pi^2}\,\epsilon_{\mu\nu\rho\sigma} F_{\mu\nu} F_{\rho\sigma}\;\frac{I(T)}{I(0)},
\label{eq:bulk_1loop_res}
\end{equation}
where
\begin{equation}
\begin{gathered}
I(T) \equiv |m|^2\,T\sum_{n=-\infty}^{\infty}\int\frac{\dd^3k}{(2\pi)^3}\,\frac{1}{\left(\omega_n^2 + \mathbf{k}^2 + |m|^2\right)^3},\\[0.4em]
I(0) = \frac{1}{32\pi^2}.
\end{gathered}
\label{eq:I_T_def}
\end{equation}
Performing the three-dimensional momentum integral analytically yields the exact bulk susceptibility function $G(|m|/T) \equiv I(T)/I(0)$:
\begin{equation}
\begin{gathered}
\frac{\partial\theta_{\eff}^{\bulk}(T)}{\partial\theta} = G\!\left(\frac{|m|}{T}\right) = 2 y^2 \sum_{n=0}^{\infty} \frac{1}{\left[(2n+1)^2 + y^2\right]^{3/2}},\\[0.4em]
y = \frac{|m|}{\pi T}.
\end{gathered}
\label{eq:G_bulk_exact}
\end{equation}
Its asymptotic limits contrast sharply with the sharp-boundary / monopole function \eqref{eq:theta_eff_exact} of Ref.~\cite{CorianoParwaniMonopole}:
\begin{equation}
G\!\left(\frac{|m|}{T}\right) \;\longrightarrow\; \begin{cases}
1 - \mathcal{O}\!\left(\ee^{-|m|/T}\right), & T \ll |m|, \\[0.4em]
\dfrac{7\zeta(3)}{4\pi^2}\left(\dfrac{|m|}{T}\right)^2, & T \gg |m|.
\end{cases}
\label{eq:G_bulk_limits}
\end{equation}
Integrating Eq.~\eqref{eq:G_bulk_exact} across a smooth domain wall where $\theta(z)$ winds from $0$ to $\theta_0$ gives
\begin{equation*}
\sigma_{xy}^{\mathrm{wall}}(T) = \frac{e^2}{2\pi h}\,\theta_0\,G(|m|/T).
\end{equation*}
The conductivity is linear in the winding $\theta_0$ rather than $\sin\theta_0$, because a smooth $2\pi$ wall traps a physical integer quantum Hall Chern insulator layer rather than returning to the vacuum. It decays quadratically as $|m|^2/T^2$ at high $T$.

The thermal suppression in Eq.~\eqref{eq:G_bulk_exact} concerns a different limit from the ultraviolet Fujikawa Jacobian of a global chiral rotation. The Jacobian is independent of temperature because $\exp(\slashed{D}_E^2/\Lambda^2)$ probes momenta $\sim\Lambda\gg T$. The exact global trace on a compact manifold $S^1_\beta\times T^3$ is likewise independent of $T$, while the perturbative response in Eq.~\eqref{eq:bulk_dgamma_dtheta} has $G(|m|/T)<1$ at $T>0$.

As derived in Appendix~\ref{app:bulk_triangle}, the difference arises because the weak-field limit $E\to0$ does not commute with the finite-temperature quantization
\begin{equation*}
\omega_n = (2n+1)\pi T.
\end{equation*}
For \emph{strictly uniform} Euclidean electric and magnetic fields,
\begin{equation*}
F_{43} = E_3 \neq 0, \qquad F_{12} = B_3 \neq 0,
\end{equation*}
as required for a nonzero global Pontryagin number on $S^1_\beta\times T^3$, the gauge potential shifts every Matsubara frequency into the guiding center of a Euclidean electric Landau level:
\begin{equation*}
A_4 = -E_3 x_3, \qquad x_0^{(n)} = \omega_n/(eE_3).
\end{equation*}
The Landau eigenvalues are completely independent of $\omega_n$, and the spatial spacing
\begin{equation*}
\Delta x_3 = 2\pi T/|eE_3|
\end{equation*}
cancels $\beta = 1/T$ identically in the zero-mode density, leaving the exact $T$-independent anomaly density $\frac{e^2 E_3 B_3}{4\pi^2}$.

In static linear response at fixed $T > 0$, with $\omega=0$ and finite spatial wavevector $\mathbf{q}\neq 0$ followed by $\mathbf{q}\to 0$ with $eE \ll T^2$, no Euclidean electric Landau levels form. The Matsubara frequencies remain discretely gapped at
\begin{equation*}
\omega_n = (2n+1)\pi T,
\end{equation*}
producing the thermally suppressed diagram
\begin{equation*}
G(|m|/T) \propto |m|^2/T^2.
\end{equation*}

\subsection{Static vs.\ Homogeneous/Optical Limits of the Surface Response}
\label{sec:static_vs_dynamic}

A second, closely related non-commutativity governs the $(2+1)$-dimensional gapped surface Dirac cone \eqref{eq:H_surf_exact} in the mid-gap regime $T \ll |m|$ \cite{Dunne1999}:
\begin{equation*}
H_{\surf} = (\mathbf{k}\times\bm{\sigma})_z + m_s\sigma_z, \qquad
m_s = -m_5 = -|m|\sin\theta.
\end{equation*}
As derived in Appendix~\ref{app:pol_2d}, the Euclidean orientation is fixed by $H_{\surf}$, so that a surface mass $m_s = -m_5$ generates Hall conductivity of sign $-\sgn(m_s) = +\sgn(m_5)$. The parity-odd part of the one-loop $(2+1)$D photon polarization tensor is
\begin{equation}
\begin{aligned}
\Pi_{ab}^{\mathrm{odd}}(p; T) ={}& -2 e^2 m_s\,\epsilon_{abc} p_c\;T\sum_{n=-\infty}^{\infty}\int\frac{\dd^2k}{(2\pi)^2}\\[0.4em]
&\frac{1}{(\omega_n^2 + \mathbf{k}^2 + m_s^2)\bigl((\omega_n + p_3)^2 + (\mathbf{k}+\mathbf{p})^2 + m_s^2\bigr)}.
\end{aligned}
\label{eq:Pi_odd_2d}
\end{equation}
Evaluating Eq.~\eqref{eq:Pi_odd_2d} in the two physically relevant low-momentum limits produces two distinct finite-temperature scaling laws. In the static limit, $\omega = 0$ is imposed before $\mathbf{q} \to 0$. Setting $p_3 = 0$ and taking $\mathbf{p} \to 0$, evaluation of the $\mathbf{k}$-integral and Matsubara sum (Appendix~\ref{app:pol_2d}) gives

\begin{equation}
\begin{aligned}
\sigma_{xy}^{\stat}(T)\Big|_{\text{surf}}
&= \frac{e^2}{2h}\,\sgn(m_5)\tanh\!\left(\frac{|m_5|}{2T}\right)\\[0.4em]
&\xrightarrow{|m_5| \ll T}\; \frac{e^2}{4h}\,\frac{m_5}{T} = \frac{e^2}{4h}\,\frac{|m|\sin\theta}{T},
\end{aligned}
\label{eq:sigma_stat_2d}
\end{equation}
matching both the sign and magnitude of the mid-gap limit \eqref{eq:midgap_ti_law} of our exact 3D LLL formula \eqref{eq:theta_eff_exact}, as well as Eq.~\eqref{eq:k_total_face} at $T \to 0$. This limit governs all electrostatic and magnetostatic observables: the St\v{r}eda surface charge, the bulk monopole dyon charge, and the static image magnetic monopole.

The clean-limit homogeneous or optical response instead sets $\mathbf{q} = 0$ before $\omega \to 0$. With $\mathbf{p} = 0$, the Matsubara sum is evaluated at finite bosonic frequency and analytically continued according to
\begin{equation*}
p_3 = \Omega_m = 2\pi m T, \qquad \ii\Omega_m \to \omega + \ii 0^+.
\end{equation*}
Taking $\omega \to 0$ in the clean collisionless limit, with scattering rate
\begin{equation*}
\Gamma_{\mathrm{scatt}} \ll \hbar\omega \ll |m_5|, k_B T,
\end{equation*}
reproduces the standard $(2+1)$-dimensional Berry-curvature Hall conductivity (Appendix~\ref{app:pol_2d}):
\begin{equation}
\sigma_{xy}^{\mathrm{hom}}(T)\Big|_{\text{surf}}
= \frac{e^2}{2h}\int_{|m_5|}^{\infty}\frac{m_5\,\dd E}{E^2}\tanh\!\left(\frac{E}{2T}\right).
\label{eq:sigma_dc_2d}
\end{equation}
Integrating by parts separates the static piece from a kinetic remainder:
\begin{equation}
\begin{aligned}
\sigma_{xy}^{\mathrm{hom}}(T)\Big|_{\text{surf}} &= \frac{e^2}{2h}\,\sgn(m_5)\left[\tanh\!\left(\frac{|m_5|}{2T}\right) + \frac{|m_5|}{2T}\int_{|m_5|/(2T)}^{\infty}\frac{\dd v}{v\cosh^2 v}\right] \\
&\xrightarrow{|m_5| \ll T}\; \frac{e^2}{4h}\,\frac{|m|\sin\theta}{T}\left[\ln\!\left(\frac{2T}{|m|\,|\sin\theta|}\right) + c_0\right],
\end{aligned}
\label{eq:sigma_dc_highT}
\end{equation}
with exact constant
\begin{equation*}
c_0 = 12\ln A - \frac{7}{3}\ln 2 - \gamma_E \approx 0.790,
\end{equation*}
where $A \approx 1.2824$ is the Glaisher--Kinkelin constant and $\gamma_E$ is the Euler--Mascheroni constant. Thus, clean-limit terahertz Faraday/Kerr polarimetry and intrinsic Berry-curvature Hall transport exhibit a logarithmic enhancement relative to the static dyon/image-monopole response. In disordered samples where $\hbar\omega \ll \Gamma_{\mathrm{scatt}}$, impurity vertex corrections (side-jump and skew scattering) must also be included alongside Eq.~\eqref{eq:sigma_dc_2d}.

\begin{figure}[t]
\centering
\includegraphics[width=0.98\textwidth]{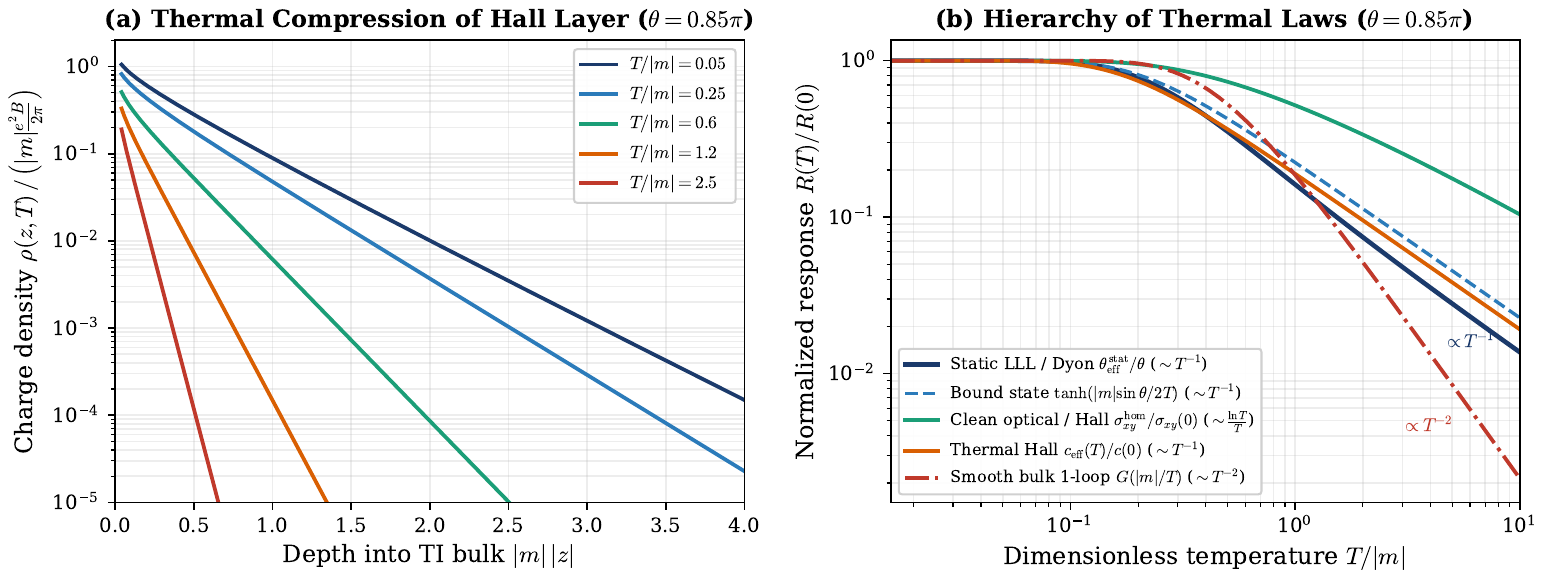}
\caption{\textbf{Spatial compression of the Hall polarization layer and hierarchy of finite-temperature response laws.} (a) Depth profile $\rho(z,T)$ from Eq.~\eqref{eq:rho_z_exact} at $\theta = 0.85\pi$ showing exponential compression of the induced Hall charge into the thermal depth $\xi_T = (2\sqrt{|m|^2+\pi^2 T^2})^{-1}$ as $T/|m|$ increases. The curves are shown only at positive depth; the integrable sharp-boundary cusp is not plotted. (b) Log--log comparison at $\theta = 0.85\pi$ ($\sin\theta \approx 0.454$) of five thermal responses: the static LLL/dyon curve $\theta_{\eff}^{\stat}/\theta$ ($\sim T^{-1}$), the surface bound-state term $\tanh(|m|\sin\theta/2T)$ ($\sim T^{-1}$), the clean-limit homogeneous Hall / optical response $\sigma_{xy}^{\mathrm{hom}}/\sigma_{xy}(0)$ ($\sim T^{-1}\ln T$), the surface thermal Hall effective central charge $c_{\eff}(T)/c(0)$ ($\sim T^{-1}$), and the smooth bulk 1-loop domain-wall susceptibility $G(|m|/T)$ ($\sim T^{-2}$).}
\label{fig:profile_and_laws}
\end{figure}

Figure~\ref{fig:profile_and_laws}(b) and Table~\ref{tab:thermal_hierarchy} summarize the hierarchy of finite-temperature parity-odd responses across all five physical channels (including the thermal Hall channel discussed in Section~\ref{sec:grav_ttj5}).

\begin{table}[t]
\centering
\footnotesize
\setlength{\tabcolsep}{5pt}
\renewcommand{\arraystretch}{1.45}
\begin{tabular}{@{}>{\raggedright\arraybackslash}p{3.4cm}>{\raggedright\arraybackslash}p{2.3cm}p{4.6cm}>{\raggedright\arraybackslash}p{4.1cm}@{}}
\toprule
\textbf{Physical Observable} & \textbf{Kinematic Limit} & \textbf{Mid-Gap ($|m_5|\ll k_B T \ll |m|$)} & \textbf{High-$T$ ($|m|\ll k_B T \ll W_{\mathrm{band}}$)} \\
\midrule
Bulk monopole dyon $Q_{\mathrm{dyon}}(\theta, T)$ & Static ($\omega=0, \mathbf{q}\to 0$) & $-\dfrac{e m_5}{4 k_B T}(2q)$ & $-\dfrac{e|m|}{8 k_B T}(2q)\sin\theta$ \\[0.6em]
Surface St\v{r}eda / Image monopole $\sigma_{xy}^{\stat}(\theta, T)$ & Static ($\omega=0, \mathbf{q}\to 0$) & $\dfrac{e^2}{4h}\dfrac{m_5}{k_B T}$ & $\dfrac{e^2}{8h}\dfrac{|m|}{k_B T}\sin\theta$ \\[0.6em]
Clean optical / intrinsic Hall $\sigma_{xy}^{\mathrm{hom}}(\theta, T)$ & Homogeneous ($\Gamma \ll \hbar\omega \to 0$) & $\dfrac{e^2}{4h}\dfrac{m_5}{k_B T}\!\left[\ln\!\dfrac{2 k_B T}{|m_5|}+c_0\right]$ & Bulk-carrier response; not evaluated here \\[0.6em]
Thermal Hall $\kappa_{xy}(T)$ \& $c_{\eff}(T) = \frac{3h}{\pi^2 k_B^2 T}\kappa_{xy}$ & Luttinger / Ref.~\cite{QinNiuShi2011} & $\kappa_{xy} \to \dfrac{k_B\ln 2}{h}m_5$, \newline $c_{\eff} \simeq \dfrac{3\ln 2}{\pi^2}\dfrac{m_5}{k_B T}$ & Bulk thermal carriers dominate \\[0.6em]
Smooth bulk domain wall $\partial\theta_{\eff}^{\bulk}/\partial\theta$ & Static 1-loop ($W \gg |m|^{-1}$) & $1 - \mathcal{O}(\ee^{-|m|/k_B T})$ & $\dfrac{7\zeta(3)}{4\pi^2}\!\left(\dfrac{|m|}{k_B T}\right)^2$ (no $\sin\theta$) \\
\bottomrule
\end{tabular}
\caption{Hierarchy of finite-temperature parity-odd response laws in a 3D topological/axion insulator with bulk complex mass $m = |m|\ee^{\ii\theta}$ ($m_5 = |m|\sin\theta$). In the mid-gap column, $|m_5| \ll |m|$ implies $|\pi - \theta| \ll 1$, so the response probes linear thermal smoothing in $m_5$ (standard $(2+1)$D surface physics), whereas the high-$T$ static channel probes the global harmonic $\sin\theta$ dependence with a factor-of-$2$ continuum reduction.}
\label{tab:thermal_hierarchy}
\end{table}

\subsection{Holonomy Twist Averaging and \texorpdfstring{Finite-$T$}{Finite-T} Large Gauge Invariance}
\label{sec:holonomy_sum_rule}

In Section~\ref{sec:large_gauge_cube}, we saw that on a closed cubic boundary $\partial V$, invariance under large gauge transformations \eqref{eq:large_gauge_tr} relies on cancellation between bulk inflow and boundary phases. Because finite temperature replaces the static linear-response coefficient at $A_4 = 0$ by the continuous thermally suppressed function $\theta_{\eff}^{\stat}(\theta, T)$, inserting $\theta_{\eff}^{\stat}(\theta, T)$ naively into a local Chern--Simons action would violate large gauge invariance.

In $(2+1)$ dimensions, this issue was resolved in Refs.~\cite{DunneLeeLu1997,DeserGriguoloSeminara1997,FoscoRossiniSchaposnik1997}. The finite-temperature effective action cannot be represented by the local polynomial
\begin{equation*}
S_{\CS}(T) = \frac{k(T)}{4\pi}\int A\wedge\dd A.
\end{equation*}
It is a non-polynomial functional of the temporal Polyakov-loop holonomy,
\begin{equation*}
\alpha \equiv \int_0^\beta e A_4\,\dd\tau.
\end{equation*}
For a $(3+1)$-dimensional Dirac monopole in a constant Euclidean temporal background $A_4$ (denoted $A_0$ in Ref.~\cite{DunneFeinberg2000}), the analogous finite-temperature $\mathcal{CP}$-odd effective action was computed in Ref.~\cite{DunneFeinberg2000} via a Sommerfeld--Watson spectral integral. This yields a non-extensive perturbative series in powers of $\alpha = e\beta A_4$, together with closed forms at $\theta = \pi/2$ and in the high-temperature limit,
\begin{equation*}
S_{\mathcal{CP}\text{-odd}} \sim -\ii\frac{q M}{2T}\sin\theta\tan(\alpha/2).
\end{equation*}
Using the unitary map in Eq.~\eqref{eq:monopole_channel_map}, the half-space resolvent gives the equivalent shifted Matsubara-sum representation of $\partial_\alpha\Gamma_{\mathrm{odd}}$ for the topological insulator surface at arbitrary $(\theta, T, \alpha)$.

Turning on a constant background temporal gauge potential $A_4 = \alpha / (e\beta)$ along $S^1_\beta$ shifts every fermionic Matsubara frequency by $\alpha T$:
\begin{equation}
\omega_n \;\longrightarrow\; \omega_n(\alpha) = \left(2n + 1 + \frac{\alpha}{\pi}\right)\pi T, \qquad n \in \mathbb{Z}.
\label{eq:shifted_matsubara}
\end{equation}
We repeat the boundary Green's function calculation of Section~\ref{sec:exact_greens_fn} without folding $n \leftrightarrow -n-1$, since $\alpha \neq 0$ breaks $\omega_n \to -\omega_n$ symmetry term-by-term. Taking $\re\,\tr\,G$ projects out the $\mathcal{CP}$-odd response $\partial_\alpha\Gamma_{\mathrm{odd}}/\ii$, whereas the $\mathcal{CP}$-even Weiss-potential piece $\Gamma_{\mathrm{even}}(\alpha)$ is already strictly $2\pi$-periodic in $\alpha$, with $\Delta_{\mathrm{LGT}}\Gamma_{\mathrm{even}} = 0$. The holonomy-dependent static effective axion angle, with $x = |m|/(\pi T)$, is
\begin{equation}
\begin{aligned}
\theta_{\eff}^{\stat}(\theta, x; \alpha) ={}& x\sin\theta \sum_{n=-\infty}^{\infty}\\[0.4em]
&\frac{1}{\bigl(2n + 1 + \alpha/\pi\bigr)^2 + x^2 + x\cos\theta\sqrt{\bigl(2n + 1 + \alpha/\pi\bigr)^2 + x^2}}.
\end{aligned}
\label{eq:theta_eff_holonomy}
\end{equation}
At $\alpha = 0$, symmetry under $n \to -n-1$ doubles the $n \ge 0$ sum, recovering Eq.~\eqref{eq:theta_eff_exact}. In the mid-gap regime near $\theta = \pi$ ($x \gg 1$, $|m_5| \ll |m|$), summing the leading low-frequency Matsubara modes reduces Eq.~\eqref{eq:theta_eff_holonomy} to
\begin{equation}
\theta_{\eff}^{\stat}(\theta \approx \pi, x; \alpha) \;\simeq\; \pi\,\frac{\sinh(m_5 / T)}{\cosh(m_5 / T) + \cos\alpha},
\label{eq:holonomy_midgap}
\end{equation}
whose integral with respect to $\alpha$ reproduces the non-polynomial $(2+1)$-dimensional effective action of Refs.~\cite{DunneLeeLu1997,FoscoRossiniSchaposnik1997},
\[
\Gamma_{\mathrm{odd}}[\alpha, B] = \ii\,\frac{e\Phi_B}{2\pi}\arctan\!\left[\tanh\!\left(\frac{m_5}{2T}\right)\tan\!\left(\frac{\alpha}{2}\right)\right]
\]
(up to branch winding).

Averaging a periodic Matsubara sum over a continuous boundary twist $\alpha \in [-\pi, \pi]$ tiles the real frequency axis and converts the discrete sum into the corresponding zero-temperature frequency integral. Equivalently, one can start directly from the spectral effective action in Eq.~(22) of Ref.~\cite{DunneFeinberg2000},
\begin{equation*}
\Gamma_{\mathrm{odd}} \propto \int_{-\infty}^\infty \dd\omega\,\rho(\omega)\ln[\cosh(\frac{\beta\omega - \ii\alpha}{2})/\cosh(\frac{\beta\omega + \ii\alpha}{2})].
\end{equation*}
Differentiation with respect to $\alpha$ inserts the kernel
\begin{equation*}
\frac{\sinh(\beta\omega)}{\cosh(\beta\omega) + \cos\alpha},
\end{equation*}
whose uniform average over $\alpha \in [-\pi, \pi]$ evaluates immediately to $\sgn(\omega)$, recovering the zero-temperature spectral asymmetry. Applying this twist average to Eq.~\eqref{eq:theta_eff_holonomy} removes its temperature dependence.

For a nonzero mass and positive temperature, averaging over a full period of the temporal holonomy returns the zero-temperature angle, provided $\theta\in(-\pi,\pi)$. With $x=|m|/(\pi T)>0$, this gives
\begin{equation}
\begin{gathered}
\frac{1}{2\pi}\int_{-\pi}^{\pi}\dd\alpha\;\theta_{\eff}^{\stat}(\theta, x; \alpha) = \theta.
\end{gathered}
\label{eq:holonomy_average}
\end{equation}

For fixed $\theta \in (-\pi, \pi)$, $1 + \cos\theta > 0$ bounds every denominator in Eq.~\eqref{eq:theta_eff_holonomy} strictly away from zero across $\alpha \in [-\pi, \pi]$, so the series converges uniformly and summation commutes with integration. The change of variables, corresponding intervals, and integration measure are
\begin{equation*}
\begin{gathered}
y_n(\alpha) \equiv 2n + 1 + \alpha/\pi,\\[0.4em]
y_n([-\pi,\pi]) = [2n, 2n+2],\\[0.4em]
\frac{\dd\alpha}{2\pi} = \frac{1}{2}\dd y.
\end{gathered}
\end{equation*}
The intervals tile $\mathbb{R}$ once, so substitution gives
\begin{align}
\frac{1}{2\pi}\int_{-\pi}^{\pi}\dd\alpha\;\theta_{\eff}^{\stat}(\theta, x; \alpha)
&= \frac{x\sin\theta}{2}\int_{-\infty}^{\infty} \frac{\dd y}{y^2 + x^2 + x\cos\theta\sqrt{y^2+x^2}} \nonumber\\
&= \sin\theta \int_{0}^{\infty}\frac{\dd u}{u^2 + 1 + \cos\theta\sqrt{u^2 + 1}} = \theta,
\label{eq:sum_rule_proof1}
\end{align}
where $y = x u$ eliminates $x$ completely and $u = \sinh t$ evaluates the integral to $\theta$ on $(-\pi, \pi)$.

The identity in Eq.~\eqref{eq:holonomy_average} fixes the winding of the reference-subtracted induced boundary functional defined by the charge trace. We denote this contribution by $\Gamma_{\mathrm{bnd}}$; its phase must be combined with the bulk or compensating boundary contribution. The complete gauge-invariant boundary determinant of Section~\ref{sec:large_gauge_cube} includes its regulator phase and is a distinct functional. For a single half-space interface threaded by quantized flux $\Phi_B = 2\pi n/e$, winding the holonomy $\alpha$ from $0$ to $2\pi$ changes the induced contribution by
\begin{equation}
\Delta_{\mathrm{LGT}}\Gamma_{\mathrm{bnd}}[A; \theta, T]
= \ii\,n \int_{-\pi}^{\pi}\frac{\dd\alpha}{2\pi}\,\theta_{\eff}^{\stat}(\theta, x; \alpha) = \ii\,n\,\theta,
\label{eq:exact_LGT_shift_T}
\end{equation}
changing its phase $\ee^{-\Gamma_{\mathrm{bnd}}}$ by $\ee^{-\ii n\theta}$, in agreement with $\ee^{+\ii\Delta_{\mathrm{LGT}}S_{\CS}}$ from Eq.~\eqref{eq:large_gauge_shift}. The one-sided limit $\theta\to\pi^-$ gives $(-1)^n$. This winding of an isolated induced contribution does not imply a gauge anomaly of the complete regulated bulk-plus-boundary partition function.

For a finite cube $V = [0,L]^3$ without an interior monopole, $\nabla\cdot\mathbf{B} = 0$ ensures that the total magnetic flux through the closed boundary vanishes,
\begin{equation*}
\oint_{\partial V} \mathbf{B}\cdot\dd\mathbf{S} = 0,
\end{equation*}
so the vector potential $\mathbf{A}$ is globally defined on $\partial V$ with no Dirac string. However, the flux piercing an \emph{individual} face $F_\alpha$ is not quantized, so a face-by-face integer winding phase of the form \eqref{eq:exact_LGT_shift_T} is not defined without treating the twelve edges and eight corners explicitly; large gauge invariance applies only to the full closed boundary $\partial V$ as a whole.

The distinction between a regulator-selected core and a prescribed vacuum cavity is important here \cite{MonopoleCore2023}, as discussed in Section~\ref{sec:rosenberg_franz_T}. To verify charge neutrality and large-gauge closure microscopically without edge ambiguities, consider instead a spherical TI shell occupying $r \in [r_0, R]$ with bulk Hamiltonian \eqref{eq:H_bulk_mink} and trivial vacuum ($m_4 \to +\infty, m_5 = 0$) in both the interior cavity $r < r_0$ and exterior $r > R$. A Dirac monopole of charge $2q = n > 0$ at the origin produces the field
\begin{equation*}
\mathbf{B} = +\frac{g}{4\pi r^2}\hat{\mathbf{r}}.
\end{equation*}
All higher partial waves $j \ge |q| + \frac{1}{2}$ cancel identically in the $\mathcal{CP}$-odd charge density at every $r \in [r_0, R]$, $T > 0$, and $\alpha$ under the basis-independent unitary symmetry
\begin{equation*}
\mathcal{U}_j = \gamma^5 K / \mu,
\end{equation*}
where
\begin{equation*}
\begin{gathered}
K \equiv \bm{\sigma}\cdot\mathbf{L} + 1 + q(\bm{\sigma}\cdot\hat{\mathbf{r}}),\\[0.4em]
\mathbf{L} = \mathbf{r}\times\bm{\pi} - q\hat{\mathbf{r}}, \qquad
K^2 = \mu^2 = (j + \frac{1}{2})^2 - q^2 > 0.
\end{gathered}
\end{equation*}
The operator $K$ anticommutes with $\bm{\sigma}\cdot\bm{\pi}$ and $\bm{\sigma}\cdot\hat{\mathbf{r}}$, so that $\mathcal{U}_j$ anticommutes with $H_{\bulk}$ and commutes with the vacuum boundary projector
\begin{equation*}
\mathcal{P}_{\mathrm{bc}} = \ii(\bm{\alpha}\cdot\hat{\mathbf{r}})\beta
\end{equation*}
at both boundaries. In the lowest partial wave $j = |q| - \frac{1}{2}$, $\mu = 0$ and $\bm{\sigma}\cdot\hat{\mathbf{r}} = +1$ for $q > 0$, with
\begin{equation*}
\bm{\pi} = -\ii\nabla - e\mathbf{A}.
\end{equation*}
The radial Hamiltonian on $r \in [r_0, R]$ is
\begin{equation}
\begin{gathered}
H_{j_0} = -\ii\sigma_x\frac{\dd}{\dd r} + |m|\left(\cos\theta\,\sigma_z - \sin\theta\,\sigma_y\right),\\[0.4em]
\sigma_y\chi(r_0) = -\chi(r_0), \qquad
\sigma_y\chi(R) = +\chi(R),
\end{gathered}
\label{eq:shell_j0}
\end{equation}
where the minus sign at $r = r_0$ arises because the normal pointing from the bulk ($r > r_0$) into the inner vacuum cavity ($r < r_0$) is $-\hat{\mathbf{r}}$, opposite to $\mathbf{B}$. Applying the chiral rotation followed by $W$,
\begin{equation*}
\chi(r) = \ee^{-\ii(\theta/2)\sigma_x}\tilde{\chi}(r), \qquad
W = \ee^{-\ii(\pi/4)\sigma_z},
\end{equation*}
transforms the inner-cavity half-line problem ($r \ge r_0$) into
\begin{equation}
\begin{gathered}
W\,\tilde{H}_{j_0}\,W^\dagger = -\ii\sigma_y\frac{\dd}{\dd r} + |m|\,\sigma_z,\\[0.4em]
\left(\cos\theta\,\sigma_x + \sin\theta\,\sigma_z\right)\hat{\chi}(r_0) = +\hat{\chi}(r_0),
\end{gathered}
\label{eq:core_unitary_map}
\end{equation}
which coincides with the Dirac monopole channel \eqref{eq:H_rad_dyon}--\eqref{eq:dyon_bc} at $\theta_{\mathrm{mon}}^{\mathrm{core}} = +\theta$ rather than $-\theta$. The resulting bound-state energy, half-line induced charge, and large-gauge shift are
\begin{equation*}
\begin{gathered}
E_b^{\mathrm{core}} = +|m|\sin\theta,\\[0.4em]
Q_{\mathrm{core}}(\theta, T; \alpha) = -n e\,\theta_{\eff}^{\stat}(\theta, T; \alpha)/(2\pi),\\[0.4em]
\Delta_{\mathrm{LGT}}\Gamma_{\mathrm{core}}^{\mathrm{odd}} = -\ii n\theta.
\end{gathered}
\end{equation*}
Meanwhile, the outer surface ($u = R - r \ge 0$) is related to the monopole channel by Eq.~\eqref{eq:monopole_channel_map}, with $\theta_{\mathrm{mon}}^{\mathrm{out}} = -\theta$, giving
\begin{equation*}
\begin{gathered}
Q_{\surf}(\theta, T; \alpha) = +n e\,\theta_{\eff}^{\stat}(\theta, T; \alpha)/(2\pi),\\[0.4em]
\Delta_{\mathrm{LGT}}\Gamma_{\surf}^{\mathrm{odd}} = +\ii n\theta.
\end{gathered}
\end{equation*}
In fact, for \emph{any} finite shell thickness $R - r_0 > 0$, the reflection-unitary operator
\begin{equation*}
(\mathcal{S}\chi)(r) \equiv \sigma_x\chi(r_0 + R - r)
\end{equation*}
anticommutes with $H_{j_0}$ and exchanges the two boundary conditions in Eq.~\eqref{eq:shell_j0}, making the radial $\mathcal{CP}$-odd charge density strictly reflection-antisymmetric:
\begin{equation*}
\rho_{j_0}(r_0 + R - r, T; \alpha) = -\rho_{j_0}(r, T; \alpha).
\end{equation*}
Here $\rho_{j_0}(r)\,\dd r$ is the charge after angular integration and the radial spinor rescaling; the corresponding volume density satisfies $\rho_{j_0}(r)=4\pi r^2\rho_{\mathrm{3D},j_0}(r)$. Integrating over the inner and outer halves therefore gives exact cancellation of the total $\mathcal{CP}$-odd shell charge. The separately integrated charges approach the half-line values $\mp n e\,\theta_{\eff}^{\stat}/(2\pi)$ when their overlap is negligible. At general holonomy the slowest half-line decay length is
\begin{equation}
\xi(T,\alpha)=\frac{1}{2\sqrt{|m|^2+(\pi-|\alpha|)^2T^2}},
\qquad -\pi\leq\alpha\leq\pi,
\label{eq:holonomy_depth}
\end{equation}
so a necessary spatial condition for decoupling is $R-r_0\gg\xi(T,\alpha)$. At $\alpha=0$ this length is $\xi_T$, while the largest length over the holonomy circle is $1/(2|m|)$. Where localized interface states exist, their hybridization splitting $\Delta_{\mathrm{hyb}}$ must also satisfy
\begin{equation*}
\Delta_{\mathrm{hyb}}\ll\sqrt{m_5^2+(\pi-|\alpha|)^2T^2}.
\end{equation*}
The half-line approximation is therefore not uniform near the joint zero-mode limit, even for a thick shell. The exact reflection cancellation of the finite shell does not require this approximation. For the complete odd functional it gives
\begin{equation}
\begin{aligned}
Q_{\mathrm{core}}(\theta, T; \alpha) + Q_{\surf}(\theta, T; \alpha) &= 0, \\
\Delta_{\mathrm{LGT}}\Gamma_{\mathrm{total}}^{\mathrm{odd}} &= 0.
\end{aligned}
\label{eq:lgt_closure}
\end{equation}
In the decoupled-boundary limit, the two induced half-line phases resolve this cancellation into $-\ii n\theta$ and $+\ii n\theta$. The isolated half-line formulas exclude their zero-mode singularity at $(\theta,\alpha)=(\pi,\pm\pi)$ unless a limiting prescription is specified. The finite-shell reflection identity concerns the ideal Hamiltonian and its domain; it is not inferred from the zero-temperature mode-weight calculation in Ref.~\cite{MonopoleCore2023}. It relies on the matched trivial-vacuum cavity and exterior boundary conditions. As discussed in Section~\ref{sec:rosenberg_franz_T}, a generic point-monopole self-adjoint extension or non-Abelian or lattice core can carry different boundary data and additional degrees of freedom, which must be included in the complete gauge-invariant system.

Finally, the limit $\theta \to \pi^-$ requires careful attention to the order of limits with $\alpha \to \pm\pi$. At $\alpha = \pm\pi$, one Matsubara mode has $2n + 1 + \alpha/\pi = 0$, so its denominator in Eq.~\eqref{eq:theta_eff_holonomy} reduces to
\begin{equation*}
x^2(1 + \cos\theta) \simeq x^2\epsilon^2/2,
\end{equation*}
whose reciprocal diverges as $2/(x^2\epsilon^2)$ when $\epsilon = \pi - \theta \to 0^+$. Correspondingly, Eq.~\eqref{eq:holonomy_midgap} is singular at $(m_5, \alpha) = (0, \pm\pi)$. If one takes $\theta \to \pi^-$ \emph{first} at fixed $\alpha \neq \pm\pi$, then
\begin{equation*}
\theta_{\eff}^{\stat}(\pi, x; \alpha) = 0
\end{equation*}
pointwise everywhere away from $\alpha = \pm\pi$, while the entire integrated weight $\pi$ concentrates into a delta-function spike $2\pi^2\delta(\alpha - \pi)$ as the surface zero mode crosses zero energy at $\alpha = \pi$. Integrating over $\alpha$ \emph{before} taking $\theta \to \pi^-$ captures this level-crossing spike and recovers the temperature-independent phase $\ee^{\ii n\pi} = (-1)^n$ on the outer boundary, canceled identically by the $(-1)^n$ factor from the trivial-vacuum cavity core in Eq.~\eqref{eq:lgt_closure}.

\section{Geometric Compactification and Wilson--Dirac Lattice Realizations}
\label{sec:geometric_lattice}

The connection between our continuum half-space formula \eqref{eq:theta_eff_exact} and realistic crystals involves both geometry and finite bandwidth. Organizing the sample geometry or underlying crystal lattice may realize the $\theta \to \sin\theta$ transition of Ref.~\cite{CorianoParwaniMonopole} \emph{without} heating the crystal, thereby avoiding bulk thermal screening and melting of magnetic order. The finite-temperature crossover \eqref{eq:theta_eff_exact} must also be tested on a finite-bandwidth three-dimensional lattice with fermion doublers. We develop an exact zero-temperature Euclidean $\mathrm{SO}(3)$ duality mapping finite temperature $\beta = 1/T$ onto spatial compactification $L/(\hbar v_F)$ on a flat boundary, including the finite-radius, curvature, and measurement constraints on cylindrical TI nanowires. We then analyze the 3D cubic Wilson--Dirac lattice model both at zero temperature, via Brillouin-zone Chern--Simons integration, and at finite temperature on an open slab.

\subsection{Exact Euclidean \texorpdfstring{$\mathrm{SO}(3)$}{SO(3)} Thermal-to-Spatial Duality}
\label{sec:eucl_so3_duality}

Consider the four-dimensional Euclidean action \eqref{eq:eucl_action} of a bulk Dirac fermion occupying the half-space $z \le 0$, with complex mass
\begin{equation*}
m_4 + \ii m_5 = |m|\ee^{\ii\theta}.
\end{equation*}
Its Dirac operator is
\begin{equation}
D_E = \gamma_1^E D_x + \gamma_2^E D_y + \gamma_3^E D_z + \gamma_4^E D_\tau + m_4 + \ii m_5 \gamma_5^E,
\label{eq:D_E_halfspace}
\end{equation}
interfaced with trivial vacuum ($m_4 \to +\infty, m_5 = 0$) at $z > 0$. Repeating the vacuum-interface derivation of Section~\ref{sec:half_space_surface} in Euclidean signature yields the boundary condition at $z = 0$ in the compact form
\begin{equation}
\gamma_3^E\,\psi(x, y, 0^-, \tau) = +\psi(x, y, 0^-, \tau).
\label{eq:eucl_bc}
\end{equation}
The independent barred field obeys the complementary condition $\bar\psi\gamma_3^E=-\bar\psi$, so the variational boundary term vanishes. These conditions follow from the decaying exterior solution in the infinite positive vacuum-mass limit. A finite vacuum mass instead requires retaining the exterior response; it does not give the same local projector at all energies and tangential momenta.

Observe the symmetry of Eqs.~\eqref{eq:D_E_halfspace}--\eqref{eq:eucl_bc} in the three-dimensional boundary hyperplane spanned by $(x, y, \tau) \equiv (x^1, x^2, x^4)$. The three generators of $\mathrm{SO}(3)$ Euclidean rotations within the boundary hyperplane are
\begin{equation}
J_{12} = \frac{\ii}{4}[\gamma_1^E, \gamma_2^E], \qquad J_{24} = \frac{\ii}{4}[\gamma_2^E, \gamma_4^E], \qquad J_{41} = \frac{\ii}{4}[\gamma_4^E, \gamma_1^E].
\label{eq:so3_gens}
\end{equation}
Because $\gamma_3^E$ anticommutes individually with $\gamma_1^E, \gamma_2^E, \gamma_4^E$, it commutes with every product of two boundary gamma matrices, as does $\gamma_5^E$:
\begin{equation}
[\gamma_3^E, J_{ab}] = 0, \qquad [\gamma_5^E, J_{ab}] = 0 \qquad \forall\; a, b \in \{1, 2, 4\}.
\label{eq:exact_so3_inv}
\end{equation}
Therefore, the Euclidean action and its boundary domain are covariant under simultaneous rotations of coordinates, spinors and sources in $(x,y,\tau)$. The regulator and boundary counterterms must preserve these proper rotations and the same electromagnetic reference used in Section~\ref{sec:exact_duality}. The statement concerns the regulated Euclidean functional, rather than a real-time unitary equivalence between a thermal state and a ground state.

Now apply the cyclic $\mathrm{SO}(3)$ rotation
\begin{equation*}
(\tau, x, y) \longrightarrow (y, \tau, x)
\end{equation*}
to the thermal configuration of Sections~\ref{sec:exact_duality} and \ref{sec:holonomy_sum_rule}. The thermal setup at $T > 0$ has an infinite plane and manifold
\begin{equation*}
S^1_\beta \times \mathbb{R}_x \times \mathbb{R}_y \times (-\infty, 0]_z,
\end{equation*}
with twisted antiperiodic fermion boundary condition and holonomy
\begin{equation*}
\psi(\tau + \beta) = -\ee^{\ii\alpha}\psi(\tau), \qquad
\alpha = e\int_0^\beta A_4\,\dd\tau.
\end{equation*}
The twist and the constant temporal gauge connection are gauge-equivalent descriptions. Real $\alpha$ corresponds to an imaginary chemical potential, since $A_4^E=-\ii A_0$; it is not produced by applying a real electrostatic voltage. After the rotation the same real phase is a physical spatial Aharonov--Bohm twist.
The static St\v{r}eda response measures the linear coefficient of $A_\tau F_{xy}$, namely
\begin{equation*}
\rho_{\surf} = \sigma_{xy}^{\stat} B_z.
\end{equation*}
After the rotation, the zero-temperature spatially compactified setup has manifold
\begin{equation*}
\mathbb{R}_\tau \times \mathbb{R}_x \times S^1_L \times (-\infty, 0]_z
\end{equation*}
at strictly $T = 0$. The flat boundary coordinate $y$ is compactified on a circle of circumference $L$ with twisted antiperiodic fermion boundary condition
\begin{equation}
\begin{gathered}
\psi(y + L) = -\ee^{\ii\alpha}\psi(y), \qquad
k_y = \frac{1}{L}\left[(2n+1)\pi + \alpha\right],\\[0.4em]
\alpha \equiv 2\pi\,\frac{\Phi}{\Phi_0}, \qquad \Phi_0 = \frac{h}{e}.
\end{gathered}
\label{eq:spatial_twisted_bc}
\end{equation}
Under the cyclic rotation, $A_\tau F_{xy}$ becomes $A_y F_{\tau x}$. A spatial wavevector in the original static response becomes a Euclidean frequency. Continuing that correlator to real frequency and then taking its low-frequency limit gives a physical current response when the compactified ground state is gapped. The frequency must be below its excitation gap, and any persistent current present at fixed flux is subtracted before taking the response linear in $E_x$. With the outward normal $+\hat{\mathbf z}$, the convention in Eq.~\eqref{eq:cs_current_cube} fixes
\begin{equation}
J_y=-\mathcal K_L E_x,\qquad
\sigma_{yx}=-\mathcal K_L.
\label{eq:spatial_current_convention}
\end{equation}
Thus the scalar coefficient $\mathcal K_L$, rather than the oppositely indexed tensor element, equals the thermal static coefficient.

For a $(3+1)$-dimensional topological/axion insulator with bulk complex mass $m=|m|\ee^{\ii\theta}$ on the flat half-space quotient, restoring $\hbar$ and the isotropic velocity $v_F$ gives the dictionary
\begin{equation*}
\beta = (k_B T)^{-1} \longleftrightarrow L/(\hbar v_F).
\end{equation*}
Explicitly,
\begin{equation}
\mathcal K_L(\theta;\Phi) = \frac{e^2}{2\pi h}\,\theta_{\eff}^{\stat}\!\left(\theta,\; x_L = \frac{|m| L}{\pi\hbar v_F};\; \alpha = 2\pi\frac{\Phi}{\Phi_0}\right).
\label{eq:sigma_cylinder_exact}
\end{equation}
The surface contribution supplies an independent check on the continuation and orientation. For the Hamiltonian in Section~\ref{sec:static_vs_dynamic}, integrating the occupied-band Berry curvature over the noncompact momentum gives
\begin{equation}
\mathcal K_L^{\mathrm{surf}}
=\frac{e^2}{h}\frac{\hbar v_F}{L}
 \sum_{n\in\mathbb Z}\frac{m_5}{m_5^2+(\hbar v_F k_{y,n})^2},
\qquad \sigma_{yx}^{\mathrm{surf}}=-\mathcal K_L^{\mathrm{surf}}.
\label{eq:spatial_surface_check}
\end{equation}
Its mode sum gives the signed hyperbolic function used below. The full coefficient in Eq.~\eqref{eq:sigma_cylinder_exact} additionally includes the bulk continuum.
At zero magnetic flux ($\Phi=0$, antiperiodic boundary condition), the leading narrow-circle asymptote is the harmonic law of Ref.~\cite{CorianoParwaniMonopole}:
\begin{equation}
\mathcal K_L(\theta;0) \;\xrightarrow{|m|L \ll \hbar v_F}\; \frac{e^2}{8h}\left(\frac{|m|L}{\hbar v_F}\right)\sin\theta.
\label{eq:sigma_cylinder_sin}
\end{equation}
At finite $L$ the complete angular function contains higher harmonics. In a crystal the continuum narrow-circle regime also requires a separation from the ultraviolet energy scale $W$, namely
\begin{equation*}
\hbar v_F/W\ll L\ll\hbar v_F/|m|.
\end{equation*}
Averaging $\mathcal K_L$ over one Aharonov--Bohm flux quantum restores the uncompactified angle for every $L>0$ in the continuum model, provided $\theta\in(-\pi,\pi)$:
\begin{equation}
\begin{gathered}
\frac{1}{\Phi_0}\int_0^{\Phi_0}\dd\Phi\;\mathcal K_L(\theta;\Phi) = \frac{e^2}{2\pi h}\,\theta.
\end{gathered}
\label{eq:flux_sum_rule}
\end{equation}
The gap closes at $\theta=\pi$ and $\alpha=\pi$ modulo $2\pi$, where the boundary mass and the lowest compact momentum both vanish. The response is undefined at this joint zero mode. At $\theta=\pi$ away from that flux it vanishes pointwise, whereas the one-sided limit of the flux average is nonzero. Equation~\eqref{eq:flux_sum_rule} therefore cannot be extended to the endpoint by interchanging the angular limit and the integral. The average is a statement about one interface with its three-dimensional reference, not an integer quantization rule for an isolated two-dimensional system.

\subsection{Cylindrical TI Nanowires: A Conjectured Approximate Realization}
\label{sec:nanowire_realization}

Antiperiodic boundary conditions,
\begin{equation*}
\psi(y+L) = -\psi(y),
\end{equation*}
at $\Phi = 0$ arise naturally on the cylindrical surface of a 3D topological insulator nanowire, such as $\mathrm{Bi}_2\mathrm{Se}_3$ nanowires \cite{BardarsonBrouwerMoore2010,ZhangVishwanath2010}. Spin-momentum locking ties the electron spin tangentially to the curved surface, so completing one revolution around the perimeter $L = 2\pi R$ rotates the spin by $2\pi$ and imparts a $\pi$ Berry phase ($\ee^{\ii\pi} = -1$). At zero axial flux ($\Phi = 0$), the azimuthal subbands are therefore quantized at half-integer values,
\begin{equation*}
k_y = (2n+1)\pi/L,
\end{equation*}
matching fermionic Matsubara frequencies.

\begin{figure}[t]
\centering
\includegraphics[width=0.98\textwidth]{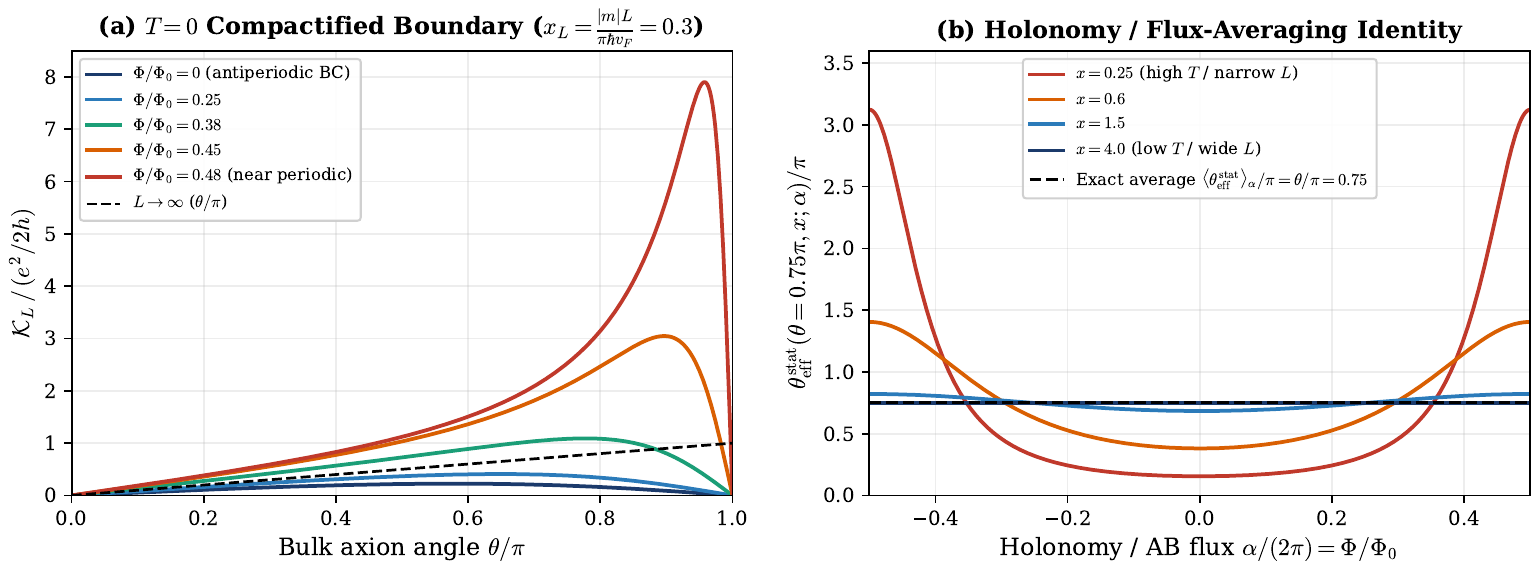}
\caption{\textbf{Flat-boundary compactification and holonomy/flux averaging.} (a) Scalar response $\mathcal K_L/(e^2/2h)$ of the compactified flat-boundary model at $x_L=|m|L/(\pi\hbar v_F)=0.3$. The physical tensor element for outward normal $+\hat{\mathbf z}$ is $\sigma_{yx}=-\mathcal K_L$. At zero flux the curve is approximately sinusoidal, with finite-$L$ corrections; the sine law is its leading narrow-circle asymptote. Flux approaching $\Phi_0/2$ shifts the lowest compact momentum toward zero and produces a peak near $\theta=\pi$. (b) Holonomy dependence of $\theta_{\eff}^{\stat}/\pi$ at $\theta=0.75\pi$ for four values of $x=|m|/(\pi T)$, or equivalently $x_L$. Its period average (dashed line) is $0.75$. The curves describe a flat quotient, not a calculated solid nanowire.}
\label{fig:holonomy_cylinder}
\end{figure}

Because we have not solved the curved cylindrical Dirac problem explicitly here, a solid cylindrical TI nanowire of finite radius $R=L/(2\pi)$ is a \emph{conjectured approximate realization} of Eq.~\eqref{eq:sigma_cylinder_exact}. In the flat quotient the compact cycle is noncontractible throughout the bulk and can carry a flat gauge connection; in a solid wire it contracts through the core. Physical axial flux can introduce bulk orbital and Zeeman effects as well as a surface twist. These must be evaluated separately. Its surface gap also requires a suitable magnetization or bulk mass pattern. By the surface-gapping rule established in Section~\ref{sec:cubic_hinges},
\begin{equation*}
m_{5,\alpha} \propto \mathbf{M}\cdot\hat{\mathbf{n}},
\end{equation*}
a uniform axial magnetization ($\mathbf{M} \parallel \hat{\mathbf{x}}$) is tangent to the cylindrical wall ($\mathbf{M}\cdot\hat{\bm{\rho}} = 0$) and opens no surface gap, while a uniform transverse magnetization ($\mathbf{M} \perp \hat{\mathbf{x}}$) reverses sign between opposite sides of the wire ($\mathbf{M}\cdot\hat{\bm{\rho}} \propto \cos\phi$), creating two gapless chiral domain-wall lines along the wire. Opening a uniform azimuthal surface gap $|m_5|$ around the entire circumference therefore requires either a uniform bulk pseudoscalar mass $m_5$, breaking both $\mathcal{P}$ and $\mathcal{T}$ in the bulk, or a radial (hedgehog) surface magnetization texture $\mathbf{M} \parallel \pm\hat{\bm{\rho}}$.

A solid cylinder also has finite radial depth $R$ and nonzero extrinsic curvature $1/R$, unlike the flat semi-infinite geometry. For a localized surface band with $m_4<0$, its penetration length suggests corrections of order $\hbar v_F/(|m_4|R)$ and overlap of order $\exp[-2|m_4|R/(\hbar v_F)]$. These are surface-band estimates, not a computed bound on the full continuum response at every angle. In the near-$\pi$ regime, $|m_4|\simeq|m|$, so suppressing this overlap requires $|m|R\gg\hbar v_F$ and implies
\begin{equation*}
x_L = |m|L/(\pi\hbar v_F) = 2|m|R/(\hbar v_F) \gg 1.
\end{equation*}
Consequently, even as an approximate realization, a thick solid cylinder could access at most the mid-gap surface regime,
\begin{equation*}
|m_5|L/(\hbar v_F) \lesssim 1 \ll x_L,
\end{equation*}
rather than the deep bulk-continuum regime ($x_L \ll 1$, Fig.~\ref{fig:holonomy_cylinder}(a)).

In the thick-bulk regime $|m|R \gg \hbar v_F$, the flat-boundary mid-gap limit \eqref{eq:holonomy_midgap} suggests a conjectured approximate flux tuning. For example, $\mathrm{Bi}_2\mathrm{Se}_3$ has full band gap and representative parameters
\begin{equation*}
\begin{gathered}
E_g = 2|m| \approx 300\,\mathrm{meV}, \qquad |m| \approx 150\,\mathrm{meV},\\[0.4em]
v_F \approx 5.0\times 10^5\,\mathrm{m/s}, \qquad R = 30\,\mathrm{nm},
\end{gathered}
\end{equation*}
for which
\begin{equation*}
|m|R/(\hbar v_F) \approx 14 \gg 1, \qquad
x_L = 2|m|R/(\hbar v_F) \approx 27 \gg 1,
\end{equation*}
while $|m_5|L/(\hbar v_F) \lesssim 1$. The approximate flux dependence is
\begin{equation}
\mathcal K_L(\theta\approx\pi;\Phi) \;\simeq\; \frac{e^2}{2h}\,\frac{\sinh(m_5 L / \hbar v_F)}{\cosh(m_5 L / \hbar v_F) + \cos(2\pi\Phi/\Phi_0)}.
\label{eq:nanowire_closed_form}
\end{equation}
This expression interpolates between the endpoint responses
\begin{equation*}
\begin{gathered}
\frac{e^2}{2h}\tanh(m_5 L/2\hbar v_F) \qquad \text{at } \Phi = 0,\\[0.4em]
\frac{e^2}{2h}\coth(m_5 L/2\hbar v_F) \qquad \text{at } \Phi = \Phi_0/2.
\end{gathered}
\end{equation*}
The signed mass makes reversal of the gapping configuration explicit. At half a flux quantum, the Aharonov--Bohm phase cancels the $\pi$ Berry phase; the zero-mass endpoint is singular and is excluded. For $R=30\,\mathrm{nm}$, half a flux quantum corresponds to an axial field of approximately $0.73\,\mathrm T$ if it is uniform through the core. A full radial-mode calculation must account for the field, curvature, and finite-radius effects before Eq.~\eqref{eq:nanowire_closed_form} can be used quantitatively.

The geometry also determines the measurement. Choose the local tangent $\hat{\mathbf e}_y$ so that $\hat{\mathbf e}_x\times\hat{\mathbf e}_y=\hat{\bm\rho}$, where $\hat{\mathbf e}_x$ points along the wire and $\hat{\bm\rho}$ is the outward normal. The positively circulating azimuth about $+x$ is then $-\hat{\mathbf e}_y$. Because this direction is closed with no lateral voltage terminals, the induced surface current
\begin{equation*}
J_y=-\mathcal K_L E_x
\end{equation*}
is a circulating current rather than a four-terminal transport Hall conductance. After subtracting any equilibrium persistent current, its positive-azimuth component is $\mathcal K_L E_x$. The corresponding axial magnetization in Gaussian units is therefore
\begin{equation*}
M_x=\mathcal K_L E_x/c,
\end{equation*}
which gives a prospective inductive signal under low-frequency modulation of $E_x$, subject to the gap and geometric conditions above.

Table~\ref{tab:geometric_responses} collects the geometrical response laws and their conditions of validity, including the circulating-current and magnetization prediction for a cylindrical nanowire.

\begin{table}[t]
\centering
\footnotesize
\setlength{\tabcolsep}{4pt}
\renewcommand{\arraystretch}{1.4}
\begin{tabular}{@{}>{\raggedright\arraybackslash}p{3.0cm}>{\raggedright\arraybackslash}p{6.1cm}>{\raggedright\arraybackslash}p{5.7cm}@{}}
\toprule
\textbf{Geometrical setting or limit} & \textbf{Response and observable} & \textbf{Conditions and scope} \\
\midrule
Flat compactified half-space &
Same function as the thermal static response, Eq.~\eqref{eq:sigma_cylinder_exact}: \newline
$\displaystyle \mathcal K_L=\frac{e^2}{2\pi h}\theta_{\eff}^{\stat}(\theta,x_L;\alpha)$. &
Exact regulated continuum result for a noncontractible circle of constant circumference at every depth. Its low-frequency real-time interpretation requires a gapped spectrum. \\[0.5em]
Zero-flux narrow-circle limit &
Leading global harmonic, Eq.~\eqref{eq:sigma_cylinder_sin}: \newline
$\displaystyle \mathcal K_L(\theta;0)\simeq\frac{e^2}{8h}\frac{|m|L}{\hbar v_F}\sin\theta$. &
$\Phi=0$ and $\hbar v_F/W\ll L\ll\hbar v_F/|m|$ in a crystal. Finite-$L$ corrections contain higher harmonics. \\[0.5em]
Average over one flux quantum &
Recovery of the uncompactified principal angle, Eq.~\eqref{eq:flux_sum_rule}: \newline
$\displaystyle \langle\mathcal K_L\rangle_\Phi=\frac{e^2}{2\pi h}\theta$. &
Exact for every $L>0$ and $\theta\in(-\pi,\pi)$. The angular endpoint limit cannot be interchanged with the flux integral. \\[0.5em]
Cylindrical TI nanowire near $\theta=\pi$ &
Candidate flux-dependent surface response, Eq.~\eqref{eq:nanowire_closed_form}, giving a circulating current and axial magnetization: \newline
$\displaystyle J_y=-\mathcal K_LE_x,\qquad M_x=\frac{\mathcal K_L}{c}E_x$. &
Surface-regime approximation with $L=2\pi R$, $|m|R\gg\hbar v_F$ and $|m_5|L\lesssim\hbar v_F$, and a suitable gap. Quantitative application requires the radial spectrum, curvature, orbital field and Zeeman terms. \\
\bottomrule
\end{tabular}
\caption{Zero-temperature geometrical response and its nanowire application. Here $x_L=|m|L/(\pi\hbar v_F)$, $\alpha=2\pi\Phi/\Phi_0$, and $\langle\cdot\rangle_\Phi$ denotes an average over one flux quantum. The scalar coefficient is $\mathcal K_L=-\sigma_{yx}$ in the oriented surface frame. The response is defined after subtracting any equilibrium persistent current; the wire magnetization is written in Gaussian units. The joint zero mode at $\theta=\pi$ and $\alpha=\pi$ modulo $2\pi$ is excluded. The thick-solid-wire hierarchy permits the near-$\pi$ surface regime and excludes the global narrow-circle limit of the complete flat-boundary response.}
\label{tab:geometric_responses}
\end{table}

\subsection{Zero-Temperature Cubic Wilson--Dirac Lattice and Multi-Valley Periodicity}
\label{sec:wilson_dirac_lattice}

To complement our continuum analysis and address whether organizing a 3D crystal lattice itself can generate $\sin\theta$ behavior at $T = 0$, we analyze the canonical 3D cubic Wilson--Dirac tight-binding model of a topological/axion insulator \cite{QiHughesZhang2008,RosenbergFranz2010}:
\begin{equation}
H_{\mathrm{lat}}(\mathbf{k}) = \sum_{a=1}^{5} d_a(\mathbf{k})\,\Gamma_a,
\qquad
\begin{cases}
d_j(\mathbf{k}) = t\sin k_j \quad (j=1,2,3),\\[0.3em]
d_4(\mathbf{k}) = m_4 + r\displaystyle\sum_{j=1}^{3}(1 - \cos k_j),\\[0.6em]
d_5(\mathbf{k}) = m_5,
\end{cases}
\label{eq:wilson_dirac_H}
\end{equation}
where the matrices
\begin{equation*}
\Gamma_1,\dots,\Gamma_5 = \{\alpha_1,\alpha_2,\alpha_3,\beta,\ii\beta\gamma^5\}
\end{equation*}
satisfy Eq.~\eqref{eq:clifford5}. Here $t$ is the nearest-neighbor spin-orbit hopping, $r > 0$ is the Wilson mass parameter that lifts the seven fermion doublers at the nonzero time-reversal-invariant momenta (TRIMs) $\mathbf{k}_\Lambda \in \{0,\pi\}^3 \setminus \{\mathbf{0}\}$, and $(m_4, m_5)$ are bare mass parameters.

For a five-component Dirac Hamiltonian \eqref{eq:wilson_dirac_H} with a bulk gap
\begin{equation*}
|d(\mathbf{k})| = \bigl(\sum_{a=1}^5 d_a^2\bigr)^{1/2} > 0,
\end{equation*}
the zero-temperature bulk axion angle $\theta_{\BZ}$ is given by the three-dimensional Brillouin-zone Chern--Simons integral \cite{QiHughesZhang2008,EssinMooreVanderbilt2009}. Its derivative with respect to any smooth parameter $\lambda$ takes the gauge-invariant four-dimensional winding-density form (Appendix~\ref{app:lattice_cs}):
\begin{equation}
\frac{\partial\theta_{\BZ}}{\partial\lambda} = -\frac{3}{4\pi}\int_{\mathrm{BZ}}\frac{\dd^3k}{|d(\mathbf{k})|^5}\,\epsilon^{abcde}\,d_a(\mathbf{k})\,\frac{\partial d_b}{\partial k_x}\,\frac{\partial d_c}{\partial k_y}\,\frac{\partial d_d}{\partial k_z}\,\frac{\partial d_e}{\partial\lambda}.
\label{eq:dtheta_bz_formula}
\end{equation}
The eight time-reversal-invariant momenta (TRIMs) $\mathbf{k}_\Lambda \in \{0,\pi\}^3$ control all topological band inversions. Each has $n_\Lambda \in \{0,1,2,3\}$ components equal to $\pi$, with chirality and Wilson-shifted scalar mass
\begin{equation*}
\chi_\Lambda = (-1)^{n_\Lambda}, \qquad
m_4(\mathbf{k}_\Lambda) = m_4 + 2r n_\Lambda.
\end{equation*}
At the $\mathcal{T}$-invariant points ($m_5 = 0$), the quantized bulk axion angle modulo $2\pi$ is fixed by the parity of negative-mass TRIMs,
\begin{equation}
\theta_{\BZ}(m_5 = 0) = \pi \sum_{\Lambda=1}^{8} (-1)^{n_\Lambda}\,\Theta\!\bigl(-(m_4 + 2r n_\Lambda)\bigr) \pmod{2\pi}.
\label{eq:eight_trim_sum}
\end{equation}
By contrast, at generic non-quantized angles ($m_5 \neq 0$), a naive signed sum of continuum valley phases,
\begin{equation*}
\sum_\Lambda (-1)^{n_\Lambda}\arg(m_4 + 2r n_\Lambda + \ii m_5),
\end{equation*}
is valid only in the asymptotic limit $|m_4|, |m_5| \ll t, r$. At finite mass ratios, dispersion away from the TRIMs produces substantial deviations and the full integral \eqref{eq:dtheta_bz_formula} is required. For example, at $M/r = 0.45$ and $\theta_0 = \pi/2$, the valley sum gives $0.37\pi$ while the full Brillouin-zone integral \eqref{eq:dtheta_bz_formula} yields $0.17\pi$.

\begin{figure}[t]
\centering
\includegraphics[width=0.98\textwidth]{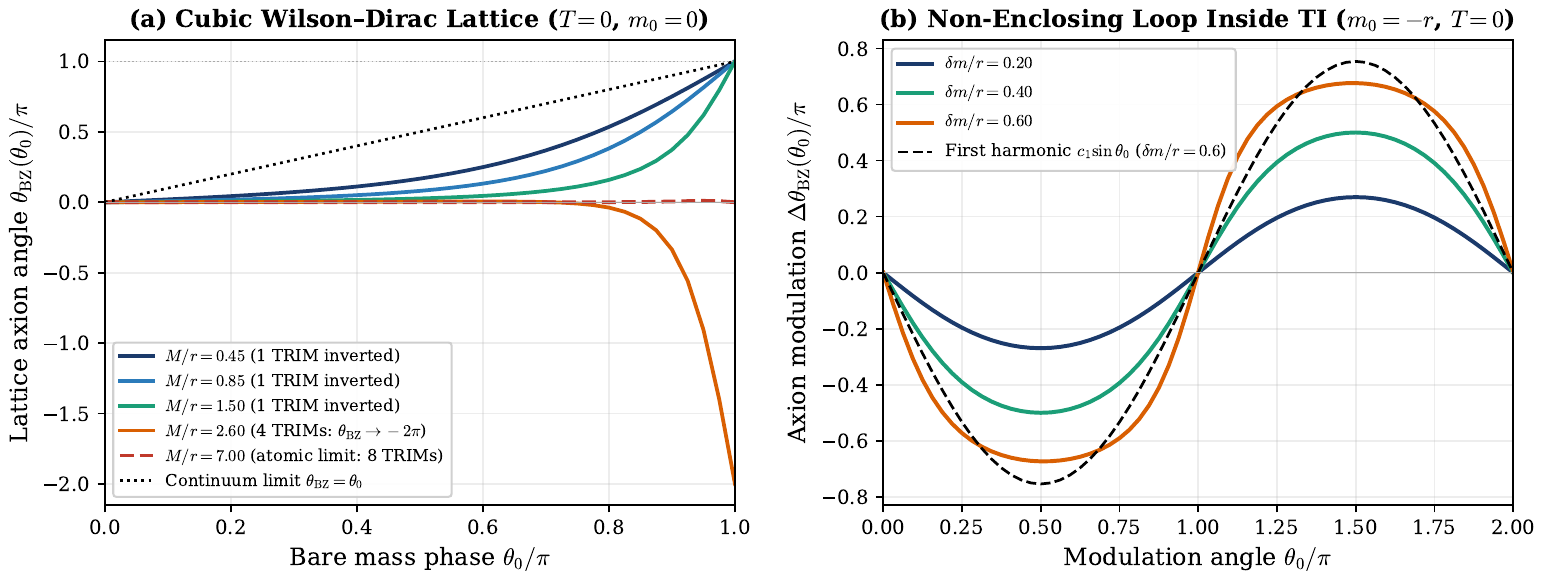}
\caption{\textbf{Exact zero-temperature Brillouin-zone axion angle $\theta_{\BZ}$ of the 3D cubic Wilson--Dirac lattice model ($t = r = 1$).} (a) Enclosing loops $(m_4, m_5) = (M\cos\theta_0, M\sin\theta_0)$ for $\theta_0 \in [0,\pi]$. For $0 < M/r < 2$, only the $\Gamma$ point inverts, enforcing exact quantization $\theta_{\BZ}(\pi) = \pi$ while the seven heavy doublers act as the $\mathcal{CP}$-even UV regulator (producing smooth downward curvature at intermediate $\theta_0$). For $2 < M/r < 4$ (e.g.\ $M/r = 2.6$), the three $X$-point valleys also invert, driving $\theta_{\BZ}(\pi) = \pi - 3\pi = -2\pi \equiv 0 \pmod{2\pi}$. For $M/r > 6$, all eight TRIMs invert with zero net chirality ($\sum_\Lambda (-1)^{n_\Lambda} = 0$); the displayed atomic-regime example $M/r = 7$ gives a small $2\pi$-periodic oscillation. (b) Non-enclosing loops $(m_4, m_5) = (m_0 + \delta m\cos\theta_0, \delta m\sin\theta_0)$ deep inside the TI phase ($m_0 = -r$, $\delta m/r = 0.2, 0.4, 0.6$), showing smooth, gap-protected modulation $\Delta\theta_{\BZ}(\theta_0)$ dominated by the first harmonic $c_1\sin\theta_0$ (with third-harmonic content $|c_3/c_1| = 1.5\%$, $5.8\%$, and $12.8\%$ at $\delta m/r = 0.2$, $0.4$, and $0.6$, respectively) even at $T = 0$.}
\label{fig:wilson_dirac}
\end{figure}

Figure~\ref{fig:wilson_dirac} presents our exact numerical evaluation of Eq.~\eqref{eq:dtheta_bz_formula} on the cubic Brillouin zone. The response distinguishes the topological window, multi-TRIM inversion and atomic regimes, and zero-temperature routes to smooth modulation.

In the topological window $0<M<2r$, the loop enclosing the $\Gamma$-point mass critical point is
\begin{equation*}
(m_4, m_5) = (M\cos\theta_0, M\sin\theta_0).
\end{equation*}
At the time-reversal-invariant point $\theta_0=\pi$, only the $\Gamma$ valley has negative scalar mass; all seven heavy valleys have $d_4(\mathbf{k}_\Lambda)>0$. The bulk remains gapped along the entire loop: at $\Gamma$ its gap is $2M$, including at $\theta_0=\pi$. A continuous lift of $\theta_{\BZ}$ winds around the enclosed mass critical point, while a principal-branch representative has a $2\pi$ branch jump. This jump does not mark a bulk gap closing on the loop. The quantized value $\theta_{\BZ}(\pi)=\pi$ nevertheless prevents that representative from being a smooth sine vanishing at $\pi$ (Fig.~\ref{fig:wilson_dirac}(a)). As $M/r$ increases toward $2$, the opposite-chirality contributions from the three $X$-points ($m_4 + 2r$) pull $\theta_{\BZ}(\theta_0)$ significantly below the continuum line $\theta_0$ at intermediate angles while still locking strictly to $\theta_{\BZ}(\pi) = \pi$.

Multi-TRIM inversions occur for $2r < M < 6r$. When $2r < M < 4r$, the three $X$ valleys ($n_\Lambda=1$, chirality $-1$) also have negative scalar mass at $\theta_0=\pi$, driving
\begin{equation*}
\theta_{\BZ}(\pi) = \pi - 3\pi = -2\pi \equiv 0 \pmod{2\pi}.
\end{equation*}
When $4r<M<6r$, the three valleys with $n_\Lambda=2$ and positive chirality also invert, giving
\begin{equation*}
\theta_{\BZ}(\pi)=\pi-3\pi+3\pi=\pi\pmod{2\pi}.
\end{equation*}
When $M > 6r$, all eight TRIM scalar masses are negative at $\theta_0=\pi$, with net index
\begin{equation*}
1 - 3 + 3 - 1 = 0,
\end{equation*}
so the endpoint angle is $\theta_{\BZ}(\pi)=0\pmod{2\pi}$ and the net winding vanishes. The amplitude at intermediate angles remains determined by the full Brillouin-zone integral; the atomic-regime example $M/r=7$ in Fig.~\ref{fig:wilson_dirac}(a) gives a small, smooth $2\pi$-periodic oscillation vanishing at $\theta_0=0,\pi$. The transition values $M=2r,4r,6r$ are excluded from these gapped intervals because the corresponding valleys become massless at $\theta_0=\pi$.

The winding in the window $0<M<2r$ distinguishes two zero-temperature routes to approximately sinusoidal modulation. Flat-boundary spatial compactification with antiperiodic boundary conditions gives the leading narrow-circle sine law in Eq.~\eqref{eq:sigma_cylinder_sin}. A distinct route uses non-enclosing parameter-space loops, modulating the bulk masses along
\begin{equation*}
m_4(\theta_0) = m_0 + \delta m\cos\theta_0, \qquad
m_5(\theta_0) = \delta m\sin\theta_0
\end{equation*}
around a fixed TI base point ($m_0 = -r$, $\delta m < r$) without enclosing $(0,0)$. This yields a smooth, gap-protected, $2\pi$-periodic modulation $\Delta\theta_{\BZ}(\theta_0)$ dominated by its first harmonic $c_1\sin\theta_0$, driven coherently by the $\Gamma$ and $X$ valleys. The third-harmonic ratio is $|c_3/c_1| = 1.5\%$, $5.8\%$, and $12.8\%$ for $\delta m/r = 0.2, 0.4, 0.6$ (Fig.~\ref{fig:wilson_dirac}(b)).

\subsection{Finite-Temperature Cubic Wilson--Dirac Lattice Slab}
\label{sec:wilson_dirac_slab_finiteT}

The continuum result \eqref{eq:theta_eff_exact} assumes an unbounded linear Dirac dispersion and a single low-energy valley. A lattice calculation can test the persistence of its thermal crossover, while also separating that qualitative behavior from quantitative agreement with the continuum amplitude. We consider the open slab of the cubic Wilson--Dirac Hamiltonian \eqref{eq:wilson_dirac_H}, with
\begin{equation*}
t=r=1,\qquad m_4+\ii m_5=M\ee^{\ii\theta}.
\end{equation*}
The slab is translation invariant in the two surface directions and has open terminations at $z=1$ and $z=N_z$.

We evaluate the zero-field, layer-resolved static St\v{r}eda response \cite{Streda1982}, rather than introducing a finite flux per plaquette. Define
\begin{equation*}
G(\ii\omega_n,\mathbf{k}_\parallel)
=[\ii\omega_n-H_{\mathrm{slab}}(\mathbf{k}_\parallel)]^{-1},
\qquad
v_a=\partial_{k_a}H_{\mathrm{slab}}(\mathbf{k}_\parallel).
\end{equation*}
The upper-half response is
\begin{equation}
\theta_{\eff}^{\mathrm{lat}}(\theta,T)
=-\frac{\ii}{2}\,T\sum_{n=-\infty}^{\infty}
\int_{\mathrm{BZ}_{2\mathrm{D}}}\dd^2k_\parallel\,
\Tr\!\left[P_{\mathrm{top}}
\left(Gv_yGv_xG-Gv_xGv_yG\right)\right],
\label{eq:lattice_streda_slab}
\end{equation}
where $P_{\mathrm{top}}$ selects $z>N_z/2$. The full Matsubara sum is evaluated in the slab energy basis using second divided differences of the Fermi function, including the derivatives at repeated energies. There is therefore no frequency cutoff. The momentum integral uses Gauss--Legendre quadrature after a hyperbolic-sine change of variables that resolves the peak near $\mathbf{k}_\parallel=0$. A direct Matsubara sum at a nonzero momentum provides an independent check of the spectral evaluation.

\begin{figure}[t]
\centering
\includegraphics[width=0.98\textwidth]{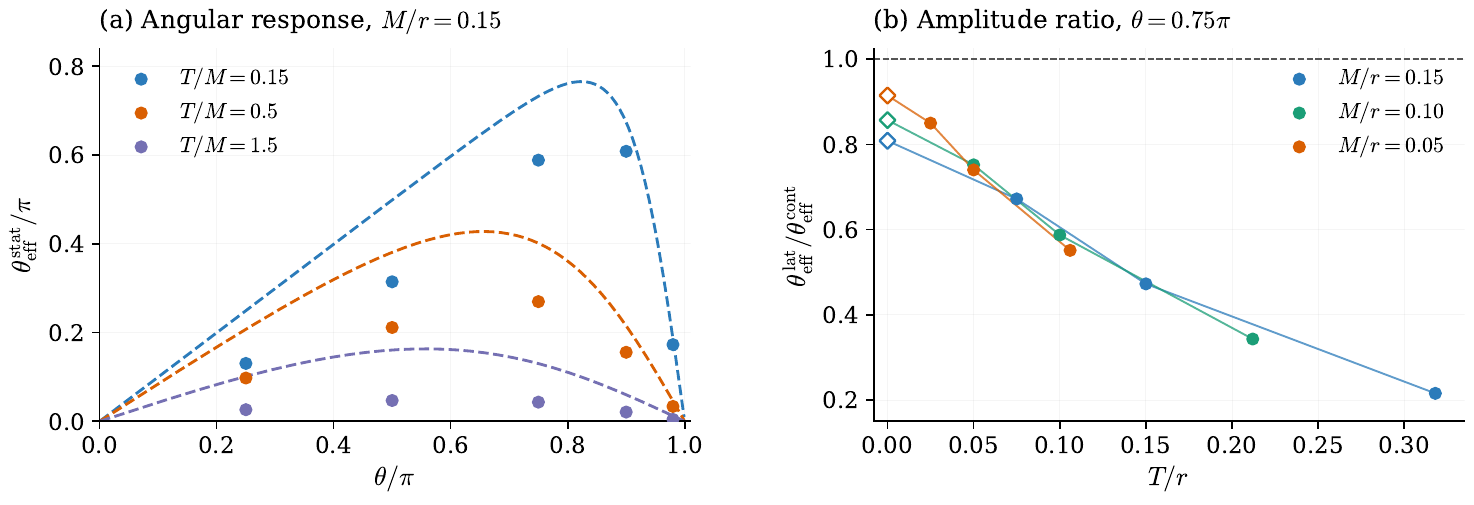}
\caption{\textbf{Thermal crossover and finite-bandwidth corrections in the cubic Wilson--Dirac slab.} (a) Independently calculated angular samples at $M/r=0.15$, $N_z=44$, and $T/M=0.15,0.50,1.50$ (markers), compared with the continuum result \eqref{eq:theta_eff_exact} (dashed curves). No endpoints are imposed on the lattice data. (b) Ratio of the lattice response to the continuum value at $\theta=0.75\pi$, for $M/r=0.15,0.10,0.05$. Filled circles are finite-temperature slab calculations at $T/M=0.50,1.00,2.12$; open diamonds at $T=0$ are the independently converged bulk Brillouin-zone results. Thin connecting lines are guides to the eye. At fixed $T/M$, the ratios improve as $M/r$ decreases, but substantial amplitude differences remain at the displayed parameters.}
\label{fig:wilson_dirac_finiteT}
\end{figure}

Figure~\ref{fig:wilson_dirac_finiteT}(a) confirms the qualitative rounding near $\theta=\pi$ and the evolution toward a broad, approximately sinusoidal angular response. Its amplitude is nevertheless below the continuum prediction. This difference is present already at zero temperature: at $\theta=0.75\pi$, the bulk ratios to the continuum value are approximately $0.809$, $0.857$, and $0.915$ for $M/r=0.15$, $0.10$, and $0.05$, respectively. At $M/r=0.15$ and $\theta=0.99\pi$, the converged bulk result is $0.98333\pi$; an $N_z=80$ slab gives $0.98333\pi$ to the precision quoted. The value at $\theta=\pi$ itself requires specifying the order of the zero-temperature, infinite-thickness, and vanishing-surface-gap limits, and is not assigned by hand to a finite-slab numerical curve.

The thermal amplitude differences grow relative to the decreasing continuum signal. At $\theta=0.75\pi$ and $M/r=0.15$, the lattice retains approximately $67\%$, $47\%$, and $22\%$ of Eq.~\eqref{eq:theta_eff_exact} at $T/M=0.50$, $1.00$, and $2.12$. Reducing $M/r$ to $0.05$ raises those fractions to approximately $85\%$, $74\%$, and $55\%$. The intermediate mass ratio $M/r=0.10$ gives approximately $75\%$, $59\%$, and $34\%$. The fixed-angle finite-temperature ratios in Fig.~\ref{fig:wilson_dirac_finiteT}(b) use $N_z=60,100,160$ and $28,32,32$ quadrature nodes per positive momentum axis for these three mass ratios. Increasing the thickness and quadrature resolution from the smaller comparison runs changes the quoted finite-temperature ratios by less than their displayed precision. Zero-temperature slab convergence is slower, which is why the $T=0$ markers in Fig.~\ref{fig:wilson_dirac_finiteT}(b) use the separate bulk integral.

These calculations establish a finite-bandwidth illustration of thermal smoothing, rather than quantitative agreement across all angles and temperatures. Wilson regularization and dispersion away from the low-energy valley affect the amplitude before heavy valleys become thermally populated. For example, the substantial suppression at $M/r=0.05$ and $T/M=2.12$ occurs at $T/r=0.106$, well below their gaps. At higher temperatures the full band structure, including all heavy valleys with their alternating chiralities, also enters the response. A comparison of the lowest Matsubara frequency with a valley gap does not define a sharp thermal-activation threshold.

The continuum harmonic law can be sought in a parametrically separated window,
\begin{equation*}
M\ll k_BT\ll W_{\mathrm{band}},
\end{equation*}
but the present data do not establish a mass-to-bandwidth threshold for quantitative accuracy in that window. Such a determination requires a stated error tolerance and controlled limits in the mass ratio, slab thickness, and momentum resolution. The lattice results support the qualitative crossover and delimit the present numerical evidence for its amplitude.

\section{Gravitational Axion Response, the \texorpdfstring{$\langle TTJ_5\rangle$}{<TTJ5>} Anomaly Pole, and Thermal Hall Transport}
\label{sec:grav_ttj5}

The gravitational $\theta$-term in Eq.~\eqref{eq:S_theta_grav} is linked to the mixed axial--gravitational anomaly in the parity-odd $\langle TTJ_5\rangle$ correlator \cite{RyuMooreLudwig2012,CorianoLionettiMaglio2024}. Its nonlocal anomaly-pole representation matches the local gravitational response on a cubic boundary. The connection to uniform thermal Hall transport requires the distinction emphasized in Ref.~\cite{Stone2012}; we evaluate that transport response using the energy-magnetization formula of Ref.~\cite{QinNiuShi2011}.

\subsection{The Mixed Axial--Gravitational Anomaly and the Nonlocal Anomaly-Pole Representation}
\label{sec:ttj5_pole}

Consider a four-dimensional Dirac fermion coupled to a curved background metric $g_{\mu\nu}$, with spin connection $\omega_\mu^{ab}$, an electromagnetic field $A_\mu$, and an external axial vector source $B_\mu$ through
\begin{equation*}
+\int\dd^4x\,\sqrt{-g}\,B_\mu J_5^\mu.
\end{equation*}
With the conventions fixed in Section~\ref{sec:fujikawa_norm}, the covariant chiral anomaly is
\begin{equation}
\begin{gathered}
\nabla_\mu J_5^\mu = a_{\mathrm{EM}}\,F_{\mu\nu}\tilde{F}^{\mu\nu} + a_{\mathrm{grav}}\,R_{\alpha\beta\mu\nu}\tilde{R}^{\alpha\beta\mu\nu},\\[0.5em]
a_{\mathrm{EM}} = \frac{e^2}{8\pi^2}, \qquad
a_{\mathrm{grav}} = -\frac{1}{192\pi^2},
\end{gathered}
\label{eq:mixed_grav_anom}
\end{equation}
The normalization agrees with the index density \eqref{eq:spinc_index_density}. The mass-phase rotation \eqref{eq:chiral_rot} corresponds to the axial source
\begin{equation*}
B_\mu = +\frac{1}{2}\partial_\mu\theta.
\end{equation*}

In the massless limit (or for high momentum transfers $q^2 \gg |m|^2$), the longitudinal structure of the parity-odd graviton--graviton--axial-current correlator is fixed by the anomalous Ward identity \cite{CorianoLionettiMaglio2024}. For $q = -p_1 - p_2$, its longitudinal channel is saturated by a massless \emph{anomaly pole} $1/q^2$:
\begin{equation}
\langle T_{\mu\nu}(p_1)\,T_{\rho\sigma}(p_2)\,J_5^\lambda(q)\rangle_{\mathrm{odd}}
= a_{\mathrm{grav}}\,\frac{q^\lambda}{q^2}\,\mathcal{K}_{\mu\nu,\rho\sigma}(p_1, p_2) + \text{transverse terms},
\label{eq:TTJ5_pole}
\end{equation}
where $\mathcal{K}_{\mu\nu,\rho\sigma}(p_1, p_2)$ is the local tensor polynomial obtained from the second metric variation of the Pontryagin density,
\begin{equation*}
\sqrt{-g}\,R_{\alpha\beta\gamma\delta}\tilde{R}^{\alpha\beta\gamma\delta}.
\end{equation*}
Anomaly-pole descriptions of induced effective actions were established for the parity-even $TJJ$ trace anomaly in Refs.~\cite{GiannottiMottola2009,ArmillisCorianoDelleRose2009,ArmillisCorianoDelleRose2010,ArmillisCorianoDelleRoseQCD2010}. For the electromagnetic axial anomaly, the relation between the pole and a local bosonic description of collective chiral excitations was analyzed in Ref.~\cite{MottolaSadofyev2021}, with an application to dynamical axions in Weyl semimetals in Ref.~\cite{MottolaSadofyevStergiou2024}. Following the nonlocal anomaly-pole effective-action construction of Ref.~\cite{GiannottiMottola2009}, the mixed axial--gravitational Ward identity is represented by the following functional, with its coefficient fixed independently by Eq.~\eqref{eq:mixed_grav_anom} \cite{CorianoLionettiMaglio2024}:
\begin{equation}
\begin{aligned}
W_{\mathrm{anom}}[B, g] = {}&-a_{\mathrm{grav}} \int \dd^4x\,\sqrt{-g(x)}\int \dd^4y\,\sqrt{-g(y)}\\
&\qquad\; (\nabla_\mu B^\mu)(x)\;\Box^{-1}(x, y)\;\bigl(R\tilde{R}\bigr)(y),
\end{aligned}
\label{eq:W_anom_nonlocal}
\end{equation}
Here $\Box^{-1}$ is the Green operator of the covariant scalar Laplacian.
In a massive topological insulator, the bulk Dirac mass $|m| > 0$ regulates the physical one-loop fermion correlator at $q^2 \ll |m|^2$, replacing the massless $1/q^2$ pole by a local derivative expansion; however, in the chirally rotated St\"uckelberg representation (where the chiral anomaly resides in the UV regulator measure), Eq.~\eqref{eq:W_anom_nonlocal} directly encodes the massless anomalous Ward identity.

\subsection{Mass-Phase Matching and Gravitational Inflow on the Cube}
\label{sec:grav_cubic_descent}

On the cubic crystal $V = [0, L]^3$, identify the external axial source with the St\"uckelberg gradient from Section~\ref{sec:fujikawa_norm},
\begin{equation*}
B_\mu = +\frac{1}{2}\partial_\mu\theta(x), \qquad
\theta(\mathbf{x}) = \theta_0\,\chi_V(\mathbf{x}).
\end{equation*}
Its divergence is proportional to the scalar Laplacian, and hence to $\delta'(z)$ on a flat face $z = 0$, rather than $\delta(z)$:

\begin{equation}
\nabla_\mu B^\mu(x) = \frac{1}{2}\,\Box\theta(x).
\label{eq:divB_is_boxtheta}
\end{equation}
Substituting Eq.~\eqref{eq:divB_is_boxtheta} into Eq.~\eqref{eq:W_anom_nonlocal} and integrating the self-adjoint operator $\Box_x$ by parts onto $\Box^{-1}(x, y)$ cancels the nonlocal propagator identically (for $R\tilde{R}$ vanishing at infinity):
\begin{equation}
\begin{aligned}
W_{\mathrm{anom}}\!\left[\tfrac{1}{2}\partial\theta, g\right]
&= -\frac{a_{\mathrm{grav}}}{2} \int_{\mathcal{M}_4} \dd^4x\,\sqrt{-g}\;\theta(x)\,R_{\alpha\beta\mu\nu}\tilde{R}^{\alpha\beta\mu\nu} \\
&= +\frac{1}{384\pi^2} \int_{\mathcal{M}_4} \dd^4x\,\sqrt{-g}\;\theta(x)\,R_{\alpha\beta\mu\nu}\tilde{R}^{\alpha\beta\mu\nu}
= -S_\theta^{\mathrm{grav}}.
\end{aligned}
\label{eq:W_anom_local}
\end{equation}
Equation~\eqref{eq:W_anom_local} cancels the Fujikawa term in the massless theory, where the mass phase $\theta$ is unphysical. In the massive insulator ($q^2 \ll |m|^2$), the bulk mass decouples the fermion loop and leaves the local Fujikawa action \eqref{eq:S_theta_grav} uncanceled. This matching expresses the same anomalous Ward identity as Eq.~\eqref{eq:mixed_grav_anom}.

The gravitational Chern--Simons descent uses the Pontryagin current,
\begin{equation}
\begin{gathered}
\sqrt{-g}\,R_{\alpha\beta\mu\nu}\tilde{R}^{\alpha\beta\mu\nu} = -2\,\partial_\mu K_{\mathrm{grav}}^\mu,\\[0.5em]
K_{\mathrm{grav}}^\mu = \varepsilon^{\mu\nu\rho\sigma}\,\tr\!\left(\omega_\nu\partial_\rho\omega_\sigma + \frac{2}{3}\omega_\nu\omega_\rho\omega_\sigma\right),
\end{gathered}
\label{eq:pontryagin_Kgrav}
\end{equation}
where $\omega_\mu \equiv (\omega_\mu^a{}_b)$ is the matrix-valued spin connection. Substituting Eq.~\eqref{eq:pontryagin_Kgrav} into Eq.~\eqref{eq:S_theta_grav} and integrating by parts across the six faces of the cube $V = [0, L]^3$ via Eq.~\eqref{eq:grad_theta_cube} yields the boundary gravitational Chern--Simons action
\begin{equation}
S_{\gCS}^{\bulk\to\surf} = \frac{\theta_0}{192\pi^2} \sum_{\alpha=1}^{6}\int_{\mathbb{R}_t \times F_\alpha} \dd^3\xi\;\epsilon^{ijk}\,\tr\!\left(\omega_i\partial_j\omega_k + \frac{2}{3}\omega_i\omega_j\omega_k\right).
\label{eq:cubic_gCS}
\end{equation}
At $\theta_0 = \pi$, Eq.~\eqref{eq:cubic_gCS} becomes the half-level $(2+1)$-dimensional gravitational Chern--Simons action
\begin{equation}
S_{\gCS}^{\bulk\to\surf}(\theta_0 = \pi) = \frac{1}{192\pi}\oint_{\partial\mathcal{M}_4} \dd^3\xi\;\epsilon^{ijk}\,\tr\!\left(\omega_i\partial_j\omega_k + \frac{2}{3}\omega_i\omega_j\omega_k\right),
\label{eq:half_gCS}
\end{equation}
corresponding to chiral central charge $c = \frac{1}{2}$ and canceling the gravitational parity anomaly of the single $(2+1)$-dimensional massless surface Dirac cone on $\partial V$ \cite{RyuMooreLudwig2012,Witten2016,KurkovVassilevich2018}. Just as in the electromagnetic case (Section~\ref{sec:cubic_hinges}), uniform outward gapping of all six faces produces no chiral hinge heat transport, whereas reversing the sign of the surface gap across a cubic edge (e.g., under a tilted body-diagonal magnetization) forces a chiral 1D hinge mode carrying quantized thermal conductance
\begin{equation*}
\Delta\kappa = \frac{\pi^2 k_B^2 T}{3h}, \qquad \Delta c = 1.
\end{equation*}

\subsection{Finite-Temperature Surface Thermal Hall Crossover}
\label{sec:thermal_hall_finiteT}

As demonstrated in Ref.~\cite{Stone2012}, care is required in connecting the $(2+1)$-dimensional gravitational Chern--Simons action \eqref{eq:half_gCS} to the uniform thermal Hall conductivity $\kappa_{xy}$: direct metric variation of $S_{\gCS}$ yields a stress-energy flux proportional to gradients of the gravitational field (tidal forces, i.e., third derivatives of temperature $\sim \nabla^3 T$), rather than a uniform thermal Hall current linear in $\nabla T$. Instead, the chiral central charge $c = \frac{1}{2}$ fixed by gravitational anomaly inflow determines the low-temperature quantized surface thermal Hall conductivity via domain-wall energy transport and energy-magnetization corrections \cite{Stone2012,QinNiuShi2011}:
\begin{equation}
\begin{gathered}
\kappa_{xy}(T) = c(0)\,\frac{\pi^2 k_B^2 T}{3 h}, \qquad c(0) = \frac{1}{2}\,\sgn(m_5)\\[0.4em]
(k_B T \ll |m_5| \ll |m|).
\end{gathered}
\label{eq:kappa_lowT}
\end{equation}

To evaluate $\kappa_{xy}(T)$ across the mid-gap crossover $k_B T \sim |m_5|$ (while keeping $k_B T \ll |m|$ so bulk carriers remain frozen out), we apply the standard finite-temperature thermal Hall formula of Ref.~\cite{QinNiuShi2011} (which incorporates the gravitomagnetic energy-magnetization correction required to satisfy the Wiedemann--Franz law):
\begin{equation}
\begin{gathered}
\kappa_{xy}(T) = \frac{1}{e^2 T}\int_{-\infty}^{\infty}\dd\varepsilon\;\varepsilon^2\left(-\frac{\partial f(\varepsilon)}{\partial\varepsilon}\right)\sigma_{xy}^{(0)}(\varepsilon),\\[0.5em]
f(\varepsilon) = \frac{1}{\ee^{\varepsilon/(k_B T)} + 1},
\end{gathered}
\label{eq:qin_niu_shi}
\end{equation}
where $\sigma_{xy}^{(0)}(\varepsilon)$ is the zero-temperature Hall conductivity of the surface Dirac cone \eqref{eq:H_surf_exact} as a function of chemical potential $\varepsilon$:
\begin{equation}
\sigma_{xy}^{(0)}(\varepsilon) = \begin{cases}
\dfrac{e^2}{2h}\,\sgn(m_5), & |\varepsilon| \le |m_5|, \\[0.7em]
\dfrac{e^2}{2h}\,\dfrac{m_5}{|\varepsilon|}, & |\varepsilon| > |m_5|.
\end{cases}
\label{eq:sigma0_eps}
\end{equation}
(Appendix~\ref{app:pol_2d} verifies that inserting Eq.~\eqref{eq:sigma0_eps} into the Mott relation reproduces Eq.~\eqref{eq:sigma_dc_2d}.)

Substituting Eq.~\eqref{eq:sigma0_eps} into Eq.~\eqref{eq:qin_niu_shi} and changing variables according to
\begin{equation*}
u = \varepsilon / (k_B T), \qquad
x_s \equiv |m_5|/(k_B T) = |m||\sin\theta|/(k_B T)
\end{equation*}
yields the integral representation (for $k_B T \ll |m|$):
\begin{equation}
\kappa_{xy}(\theta, T) = \frac{k_B^2 T}{h}\,\sgn(m_5)\left[\int_{0}^{x_s}\frac{u^2\,\dd u}{4\cosh^2(u/2)} + x_s\int_{x_s}^{\infty}\frac{u\,\dd u}{4\cosh^2(u/2)}\right].
\label{eq:kappa_exact_surface}
\end{equation}
The two asymptotic limits of Eq.~\eqref{eq:kappa_exact_surface} are evaluated in Appendix~\ref{app:pol_2d}. In the quantized low-$T$ regime, $k_B T \ll |m_5|$ and $x_s \gg 1$, the first integral saturates to $\pi^2/6$ while the second is exponentially suppressed ($\sim x_s^2\ee^{-x_s}$), recovering Eq.~\eqref{eq:kappa_lowT}:
\begin{equation}
\kappa_{xy}(\theta, T) \;\simeq\; \frac{\pi^2 k_B^2 T}{6 h}\,\sgn(m_5) \qquad (k_B T \ll |m_5| \ll |m|).
\label{eq:kappa_asymp_low}
\end{equation}
In the mid-gap regime, $|m_5| \ll k_B T \ll |m|$ and $x_s \ll 1$, the first integral vanishes as $\mathcal{O}(x_s^3)$ while the second approaches $\ln 2$. The factor $k_B T$ in
\begin{equation*}
x_s = |m_5|/(k_B T)
\end{equation*}
cancels the prefactor $k_B^2 T$, leaving a temperature-independent surface thermal Hall plateau linear in $m_5$:
\begin{equation}
\kappa_{xy}(\theta, T) \;\xrightarrow{|m_5| \ll k_B T \ll |m|}\; \frac{k_B \ln 2}{h}\,m_5 = \frac{k_B \ln 2}{h}\,|m|\sin\theta,
\label{eq:kappa_plateau}
\end{equation}
Equivalently, the effective thermal central charge is defined by
\begin{equation*}
c_{\eff}(T) \equiv \frac{3h}{\pi^2 k_B^2 T}\kappa_{xy}(T),
\end{equation*}
and obeys
\begin{equation}
c_{\eff}(\theta, T) \;\xrightarrow{|m_5| \ll k_B T \ll |m|}\; \frac{3\ln 2}{\pi^2}\,\frac{m_5}{k_B T} = \frac{3\ln 2}{\pi^2}\,\frac{|m|}{k_B T}\,\sin\theta.
\label{eq:c_eff_highT}
\end{equation}
Notice that Eq.~\eqref{eq:kappa_plateau} has units of thermal conductance ($k_B |m_5| / h$, in $\mathrm{W/K}$) and directly measures the surface Dirac mass $m_5 = |m|\sin\theta$ in the insulating bulk window $|m_5| \ll k_B T \ll |m|$. As in Eq.~\eqref{eq:midgap_ti_law}, since $|m_5| \ll |m|$ requires $|\pi - \theta| \ll 1$, this mid-gap plateau tests linear dependence on $m_5 \simeq |m|(\pi - \theta)$ rather than distinguishing $\sin\theta$ from a linear angle.

\section{Experimental Perspective}
\label{sec:experiments}
\label{sec:measurability}

The half-space result suggests an experimental program centered on the charge associated with magnetic flux at a topological-insulator interface. The quantity to test is the equilibrium response in Eqs.~\eqref{eq:streda_def} and \eqref{eq:theta_eff_exact}, including its temperature dependence and periodicity in the bulk mass phase. For a weak field variation approximately uniform over an addressed interface area, the intrinsic induced charge at fixed $\mu=0$ is
\begin{equation}
\frac{\delta Q_{\surf}}{e} = \frac{\theta_{\eff}^{\stat}(\theta,T)}{2\pi}\,\frac{\delta\Phi}{\Phi_0},
\qquad \Phi_0=\frac{h}{e},
\label{eq:perspective_flux_charge}
\end{equation}
where $\delta\Phi$ is the oriented flux change through that area. This is the intrinsic fixed-chemical-potential contribution; the charge collected in a finite device requires a self-consistent treatment of its electrostatics. A measurement of this response would provide a condensed-matter realization of the flux--charge relation underlying the dyon analogy. It would probe a material axion response, rather than create an isolated magnetic charge or prepare a relativistic vacuum as a superposition of gauge-winding sectors. The distinction matters experimentally because an applied magnetic flux must have a return path and the measured interface charge belongs to a globally charge-conserving device.

A natural starting point is capacitive detection of the charge induced by a slowly varying perpendicular magnetic field. With the chemical potential held at the center of the gap, the intrinsic interface response is the static St\v{r}eda coefficient derived above; the charge collected by an electrode also depends on the electrostatic boundary conditions and on screening. A proposed capacitive axion-insulator measurement \cite{LeiMahonCanaliMacDonald2024} and the demonstration of active charge compensation in a quantum anomalous Hall device \cite{LiEtAl2026} provide relevant precedents. The axion-insulator extension of the latter work remains a proposed application. Applying either approach to the present thermal response would require a calibrated relation between the induced interface charge and the measured gate signal, together with control of chemical potential, longitudinal conduction, and charge relaxation.

The thermal regimes identified in Section~\ref{sec:three_regimes} give distinct experimental objectives. Near the topological point, surface excitations can be thermally populated while the bulk remains insulating. The resulting crossover is described by the surface contribution and continuum correction in Eq.~\eqref{eq:midgap_ti_law}. This regime offers a test of thermal smoothing near $\theta=\pi$, but a narrow scan around that point cannot establish periodicity around the full mass-phase circle. A complete angular cycle could in principle be examined at any nonzero temperature, where the model response is smooth and periodic. The discriminating measurement would establish the predicted angular profile and its thermal evolution, beyond the return of a signal after a closed control cycle. The simpler global $\sin\theta$ asymptote in Eq.~\eqref{eq:highT_ti_expansion} additionally requires temperature above the bulk mass scale and below the lattice bandwidth. Thermally excited bulk carriers then make the electrostatic measurement more demanding.

Testing a full cycle therefore requires more than changing the magnitude or sign of a surface exchange gap. Within the continuum model, an appropriate control path would be
\begin{equation*}
\begin{gathered}
m_4(\lambda)=m_\star\cos\lambda,\qquad
m_5(\lambda)=m_\star\sin\lambda,\\[0.4em]
0\leq\lambda\leq2\pi,\qquad m_\star>0.
\end{gathered}
\end{equation*}
This path keeps the bulk mass modulus nonzero while the phase winds once; it does not require the surface spectrum to remain gapped at every point. A material realization would need independent control of the scalar and pseudoscalar bulk masses, with the appropriate breaking of inversion and time reversal, and a determination of how those controls map onto the low-energy Hamiltonian \cite{LiWangQiZhang2010,SekineNomura2021}. No particular material or heterostructure is established here as providing that complete path. Coherent axion oscillations observed in $\mathrm{MnBi}_2\mathrm{Te}_4$ \cite{QiuEtAl2025} demonstrate a form of dynamical control, but do not by themselves implement a static $2\pi$ mass-phase cycle.

An intermediate experiment could compare static charging with optical Hall response on the same film as temperature is varied. Equations~\eqref{eq:sigma_stat_2d} and \eqref{eq:sigma_dc_2d} predict different static and homogeneous limits even when the chemical potential lies at the center of the surface gap. In a surface-gap experiment this comparison tests those two-dimensional surface-Dirac response laws; by itself it does not isolate the bulk-continuum contribution in Eq.~\eqref{eq:theta_eff_exact}. Capacitive charging and Faraday or Kerr measurements would therefore access complementary information; quantized optical magnetoelectric measurements already provide an established experimental reference \cite{WuArmitage2016}. The optical comparison must be made in the clean frequency window assumed by the homogeneous response, while the charging measurement must allow equilibration. Disorder, the temperature dependence of magnetic order, and parallel conducting channels would have to be characterized before a difference between the two measurements could be assigned to the predicted kinematic separation.

The spatial origin of the magnetic gap is equally important. A proximity-induced exchange gap confined to the surface can test the effective two-dimensional laws when bulk excitations are frozen out. It does not automatically realize the uniform bulk pseudoscalar mass assumed in Eq.~\eqref{eq:theta_eff_exact}. Resolving the bulk-continuum contribution requires either a material with the corresponding bulk order or a calculation for the actual mass profile. A quantitative comparison consequently requires matching the actual mass profile and boundary condition to the response being measured.

A zero-temperature solenoid-insertion calculation illustrates transfer of mode weight from the outer surface toward an interior flux end \cite{MonopoleCore2023}. Connecting that protocol to equilibrium charge requires the occupation, screening, and boundary-condition matching described above. Finite geometry and electrostatics must enter that matching explicitly. Flux entering one face leaves through another region, and compensating charge can reside on other surfaces, gates, or reservoirs. The separate contributions of the two faces of a film must be determined rather than inferred from a single-interface coefficient; they may reinforce or cancel in a transmission or net transport measurement. Screening changes the charge transferred to a gate and the range of an electric-field probe, especially once the bulk is thermally populated. Raising the measurement frequency to evade relaxation also changes the response being measured, so it cannot be assumed to recover the static coefficient. The image-monopole geometry \cite{QiLiZangZhang2009} remains an alternative signature of surface magnetoelectric response, but its dielectric suppression and the electrostatic perturbation caused by the source charge require separate assessment.

A material-specific experimental study would combine a selected device geometry and independently characterized bulk or surface mass parameters with a calculation of the screened charging and optical observables, including the contacts and frequency dependence. Signal estimates and background rejection would then follow from measured material parameters and the chosen circuit or optical arrangement. The theoretical results presented here provide the intrinsic response functions and the distinctions among the thermal regimes. They motivate a progression from local thermal smoothing and comparison of static with optical response toward a controlled test of periodic mass-phase response. Realizing a full cycle remains contingent on the material controls and electrostatic constraints described above.

\section{Conclusions and Outlook}
\label{sec:conclusions}

The principal result of this work is a finite-temperature prediction for the static surface Hall response and charge penetration profile of a three-dimensional topological or axion insulator with a uniform complex bulk Dirac mass and a trivial-vacuum boundary. The result is exact within the sharp-interface continuum model, with an infinite positive real exterior mass, a uniform perpendicular magnetic field, $\mu=0$ and no electrostatic potential. It specifies the intrinsic unscreened interface response. At every nonzero temperature, the induced surface charge and static Hall conductivity are governed by a smooth $2\pi$-periodic function of the bulk mass phase. Equations~\eqref{eq:theta_eff_exact} and \eqref{eq:rho_z_exact} determine the strength of this response and its spatial distribution, including the bulk scattering continuum and the surface bound state when present. The monopole charge function established in Refs.~\cite{CorianoParwaniMonopole,DunneFeinberg2000} thus governs an intrinsic condensed-matter interface response. The contribution of the present work is the identification of that interface realization and its depth dependence.

A complementary result is the geometrical counterpart of this thermal response. Section~\ref{sec:geometric_lattice} establishes that a compact boundary circumference and an Aharonov--Bohm flux control the same response function at zero temperature. For the flat compactified half-space, Eq.~\eqref{eq:sigma_cylinder_exact} gives the complete circumference- and flux-dependent coefficient: its leading zero-flux narrow-circle limit is sinusoidal in the mass phase, while its average over one flux quantum restores the uncompactified response on the open principal branch. This result identifies geometry as an independent control of periodic axion response. For cylindrical TI nanowires, Eq.~\eqref{eq:nanowire_closed_form} provides a candidate surface-regime prediction for the flux-dependent circulating current and axial magnetization. Table~\ref{tab:geometric_responses} summarizes these geometrical results and the conditions for their nanowire application.

The response laws and their temperature windows are summarized in Table~\ref{tab:thermal_hierarchy}. Their comparison makes a central physical consequence explicit: finite-temperature axion response depends on the observable and on the order of the low-frequency and long-wavelength limits. In the mid-gap regime, static charging and clean optical Hall response differ by the logarithmic enhancement of the latter, while the surface thermal Hall conductivity approaches a signed plateau. Above the bulk mass scale, the complete static response approaches a global $\sin\theta$ law, whereas the static susceptibility of a smooth bulk domain wall falls quadratically with temperature. Table~\ref{tab:thermal_hierarchy} places our complete sharp-interface result alongside these surface and smooth-wall laws and specifies the regime appropriate to each measurement. In particular, static capacitive and clean optical probes of the same sample can infer different effective angles.

For the sharp interface, the bulk continuum has two observable consequences. Near $\theta=\pi$, thermal smoothing of the surface contribution is accompanied by the continuum offset in Eq.~\eqref{eq:midgap_ti_law}. Across the full mass-phase circle, the leading high-temperature response is
\begin{equation*}
\theta_{\eff}^{\stat}(\theta,T)\simeq
\frac{\pi|m|}{4k_BT}\sin\theta,
\qquad |m|\ll k_BT\ll W_{\mathrm{band}}.
\end{equation*}
In the angular sector supporting a surface bound state, the continuum halves its leading high-temperature coefficient. The complete finite-temperature function retains higher harmonics outside this asymptotic regime. The spatial result is equally specific: the nonvanishing charge profile has the thermal penetration length in Eq.~\eqref{eq:thermal_compton_depth}; where a bound state is present, the continuum cancels its slower tail. The ideal sharp-boundary density has an integrable short-distance singularity, but its depth integral is ultraviolet finite. These features require the full bulk-plus-boundary spectrum.

The static result follows from the spectral correspondence established in Section~\ref{sec:exact_duality}. In this uniform-field half-space, an anticommuting unitary symmetry preserves the vacuum boundary condition and cancels all higher Landau levels after summing their guiding-center degeneracy. The remaining lowest Landau level maps, including its operator domain, to the lowest monopole channel at boundary angle $-\theta$. Its boundary Green's function then supplies both the complete induced charge and the penetration profile. This domain-preserving correspondence extends the zero-temperature half-space results of Refs.~\cite{KurkovVassilevich2017,FialkovskyKurkovVassilevich2019,MateosGuilarteVassilevich2019} to the finite-temperature static problem. The temporal-holonomy average in Eq.~\eqref{eq:holonomy_average} recovers the zero-temperature principal angle at every $T>0$ for $|m|>0$ and $\theta\in(-\pi,\pi)$; the joint zero-mode endpoint requires a prescribed limiting procedure.

The geometrical result follows from a separate Euclidean rotation that transforms the coordinates, sources, boundary domain and spin structure together. Its low-frequency real-time interpretation requires a gapped compactified spectrum, with the joint zero-mode point excluded. In the nanowire application, the coefficient controls an electrically induced circulating current and axial magnetization; it is not a four-terminal Hall conductance. The distinction between the exact flat quotient and a solid cylindrical wire also determines the accessible regime. A thick solid wire can approximate the near-$\pi$ surface regime, while its radial-localization hierarchy excludes the global narrow-circle limit of the full continuum response. A quantitative wire prediction therefore requires the radial spectrum, curvature, orbital field and Zeeman terms; a hollow wire additionally requires both surfaces and their overlap. The geometrical analysis provides the response function, the candidate magnetic signal and the conditions that a device calculation must satisfy.

The anomaly and charge-accounting results establish how these interface responses fit into a finite sample. Section~\ref{sec:cubic_hinges} distinguishes the half-quantized zero-temperature response of a bulk fixed at $\theta=\pi$ with a surface-localized gap from the generally nonquantized response of a finite uniform bulk pseudoscalar mass. The cubic inflow construction fixes the face and hinge contributions without double counting. For matched trivial-vacuum inner and outer boundaries, the shell reflection symmetry gives exact cancellation of the induced core and exterior charges and closes their combined large-gauge winding wherever the determinant is defined. The smooth bulk-extension index problem and its spectral boundary condition remain distinct from the physical local vacuum domain. In the gravitational channel, the massless anomaly functional cancels the local gravitational $\theta$ term as required by the anomalous Ward identity.

The Wilson--Dirac slab calculations illustrate thermal smoothing and angular periodicity at finite bandwidth, while also revealing appreciable corrections to the continuum amplitude. Quantitative validation of the continuum amplitude still requires controlled limits in the mass-to-bandwidth ratio, slab thickness and momentum resolution. Together with the geometrical result, they provide complementary routes for examining how the continuum prediction survives the scales introduced by a crystal and a finite device.

These results define experimental targets for periodic axion response: equilibrium charge associated with magnetic flux, its temperature-dependent spatial distribution, and a candidate geometry- and flux-dependent magnetic signal in a suitably gapped nanowire. Table~\ref{tab:thermal_hierarchy} organizes the thermal and optical comparison, while Table~\ref{tab:geometric_responses} identifies the geometrical controls and their validity regimes. A complete mass-phase cycle requires control of both bulk mass components, while measured charging and magnetization require the actual electrostatics and field geometry. The experimental perspective in Section~\ref{sec:experiments} identifies these material and device requirements. Including dynamical axion fluctuations would extend these static results to finite-temperature axion-polariton propagation \cite{LiWangQiZhang2010}. At finite chemical potential, the full induced charge must be recomputed because the thermally weighted higher-level contributions need not cancel. Calculations for measured mass profiles and full radial spectra would connect these intrinsic response functions to material-specific charging and magnetic signals.

\section*{Acknowledgements}

C.C. acknowledges partial support from the INFN Iniziativa Specifica QGSKY.

\appendix
\addtocontents{toc}{\protect\setcounter{tocdepth}{1}}
\section{Clifford Conventions and Exact Derivation of the Half-Space Boundary Green's Function}
\label{app:greens_fn}

In this appendix we document our Dirac matrix conventions and derive Eq.~\eqref{eq:G_bnd_exact} for the boundary-reflected Matsubara Green's function $G_{\mathrm{bnd}}(r, r; \ii\omega)$ of the $N=0$ lowest Landau level Hamiltonian \eqref{eq:H_LLL_rotated} on the half-line $r \in [0,\infty)$. Our construction parallels the $s$-wave monopole diagonal resolvent derived in Ref.~\cite{DunneFeinberg2000}, formulated here directly on the imaginary Matsubara axis $z = \ii\omega$ for the rotated half-space boundary condition.

\subsection{Dirac Matrix Conventions in Minkowski and Euclidean Signatures}
\label{app:clifford}

In Minkowski signature $(+,-,-,-)$, we use the standard Dirac representation
\begin{equation}
\begin{aligned}
\gamma^0 &= \beta = \begin{pmatrix} \mathbb{I}_2 & 0 \\ 0 & -\mathbb{I}_2 \end{pmatrix}, &
\gamma^j &= \begin{pmatrix} 0 & \sigma_j \\ -\sigma_j & 0 \end{pmatrix}, \\
\alpha_j &= \gamma^0\gamma^j = \begin{pmatrix} 0 & \sigma_j \\ \sigma_j & 0 \end{pmatrix}, &
\gamma^5 &= \ii\gamma^0\gamma^1\gamma^2\gamma^3 = \begin{pmatrix} 0 & \mathbb{I}_2 \\ \mathbb{I}_2 & 0 \end{pmatrix},
\end{aligned}
\end{equation}
where $\sigma_1, \sigma_2, \sigma_3$ are the standard Pauli matrices. The pseudoscalar mass matrix in the Hamiltonian \eqref{eq:H_bulk_mink} is
\begin{equation}
\ii\beta\gamma^5 = \begin{pmatrix} 0 & \ii\mathbb{I}_2 \\ -\ii\mathbb{I}_2 & 0 \end{pmatrix},
\end{equation}
which is Hermitian and anticommutes with $\alpha_1, \alpha_2, \alpha_3, \beta$. The boundary projector at $z = 0$ (Eq.~\eqref{eq:mit_bag_bc}) is
\begin{equation}
\mathcal{P}_{\mathrm{bc}} = \ii\alpha_z\beta = \begin{pmatrix} 0 & -\ii\sigma_3 \\ \ii\sigma_3 & 0 \end{pmatrix}.
\end{equation}
In the magnetic field $\mathbf{B} = B\hat{\mathbf{z}}$ ($eB > 0$), the spin operator along $\hat{\mathbf{z}}$ is 
\begin{equation*}
\Sigma_z = -\ii\alpha_x\alpha_y = \mathrm{diag}(\sigma_3, \sigma_3).
\end{equation*} The nullspace of the in-plane raising coefficient $(\alpha_x + \ii\alpha_y)/2$ is spanned by the two orthonormal four-component spinors with $\Sigma_z = +1$:
\begin{equation}
V_{\LLL} = \begin{pmatrix} 1 & 0 \\ 0 & 0 \\ 0 & 1 \\ 0 & 0 \end{pmatrix}.
\end{equation}
Projecting the remaining matrices onto $V_{\LLL}$ gives directly
\begin{equation}
V_{\LLL}^\dagger \alpha_z V_{\LLL} = \sigma_1, \qquad
V_{\LLL}^\dagger \beta V_{\LLL} = \sigma_3, \qquad
V_{\LLL}^\dagger (\ii\beta\gamma^5) V_{\LLL} = -\sigma_2, \qquad
V_{\LLL}^\dagger \mathcal{P}_{\mathrm{bc}} V_{\LLL} = +\sigma_2,
\end{equation}
establishing Eqs.~\eqref{eq:H_LLL_orig}--\eqref{eq:bc_LLL_orig} with no sign ambiguity.

In Euclidean signature (Sections~\ref{sec:smooth_bulk_wall} and \ref{sec:eucl_so3_duality}), we employ the Hermitian chiral-block matrices
\begin{equation}
\gamma_j^E = \begin{pmatrix} 0 & -\ii\sigma_j \\ \ii\sigma_j & 0 \end{pmatrix} \quad (j=1,2,3), \qquad
\gamma_4^E = \begin{pmatrix} 0 & \mathbb{I}_2 \\ \mathbb{I}_2 & 0 \end{pmatrix}, \qquad
\gamma_5^E = -\gamma_1^E\gamma_2^E\gamma_3^E\gamma_4^E = \begin{pmatrix} -\mathbb{I}_2 & 0 \\ 0 & \mathbb{I}_2 \end{pmatrix},
\end{equation}
with the Euclidean orientation and trace convention fixed in Eq.~\eqref{eq:eucl_clifford}.

\subsection{Exact Construction of \texorpdfstring{$G(r, r'; \ii\omega)$}{G(r, r'; i omega)} on the Half-Line}
\label{app:greens_construction}

Consider the rotated $(1+1)$-dimensional LLL Hamiltonian \eqref{eq:H_LLL_rotated} on $r \in [0,\infty)$ with real mass $M \equiv |m| > 0$:
\begin{equation}
\tilde{H}_{\LLL} = \ii\sigma_1\frac{\dd}{\dd r} + M\sigma_3, \qquad P_\theta\,\tilde{\chi}(0) = +\tilde{\chi}(0), \qquad P_\theta \equiv \cos\theta\,\sigma_2 - \sin\theta\,\sigma_3.
\label{eq:app_H_rot}
\end{equation}
The resolvent Green's function $G(r, r'; \ii\omega)$ ($\omega \in \mathbb{R}$) satisfies
\begin{equation}
\left(\ii\sigma_1\frac{\dd}{\dd r} + M\sigma_3 - \ii\omega\,\mathbb{I}_2\right) G(r, r'; \ii\omega) = \delta(r - r')\,\mathbb{I}_2, \qquad r, r' \in (0, \infty),
\label{eq:app_G_ode}
\end{equation}
subject to exponential decay as $r \to +\infty$ and 
\begin{equation*}
(P_\theta - \mathbb{I}_2)G(0, r'; \ii\omega) = 0.
\end{equation*}

For $r \neq r'$, multiplying Eq.~\eqref{eq:app_G_ode} from the left by $-\ii\sigma_1$ and using $\sigma_1\sigma_3 = -\ii\sigma_2$ yields the first-order homogeneous system 
\begin{equation*}
\frac{\dd}{\dd r}\psi = K(\omega)\psi,
\end{equation*} where
\begin{equation}
K(\omega) = -\ii\sigma_1\left(\ii\omega\,\mathbb{I}_2 - M\sigma_3\right) = \omega\sigma_1 + M\sigma_2 = \begin{pmatrix} 0 & \omega - \ii M \\ \omega + \ii M & 0 \end{pmatrix}.
\label{eq:app_Kmat}
\end{equation}
Since 
\begin{equation*}
K(\omega)^2 = (\omega^2 + M^2)\mathbb{I}_2,
\end{equation*} its eigenvalues are $\pm\kappa$ with 
\begin{equation*}
\kappa \equiv \sqrt{M^2 + \omega^2} > 0,
\end{equation*} and its corresponding eigenvectors $v_\pm$ ($K v_\pm = \pm\kappa v_\pm$) are
\begin{equation}
v_- = \begin{pmatrix} -\dfrac{\omega - \ii M}{\kappa} \\[0.6em] 1 \end{pmatrix}, \qquad
v_+ = \begin{pmatrix} +\dfrac{\omega - \ii M}{\kappa} \\[0.6em] 1 \end{pmatrix}.
\label{eq:app_eigvecs}
\end{equation}

We construct $G(r, r'; \ii\omega)$ piecewise from the normalizable right solution and the left solution,
\begin{equation*}
\begin{aligned}
\psi_R(r) &= v_-\,\ee^{-\kappa r}, \\
\psi_L(r) &= v_+\,\ee^{+\kappa r} + R(\ii\omega)\,v_-\,\ee^{-\kappa r}.
\end{aligned}
\end{equation*}
The right solution decays as $r \to +\infty$, while the left solution satisfies the boundary condition at $r = 0$. Thus
\begin{equation}
G(r, r'; \ii\omega) = \begin{cases}
v_-\,\ee^{-\kappa r}\,\mathbf{a}(r')^{\mathsf{T}}, & r > r', \\[0.4em]
\left(v_+\,\ee^{+\kappa r} + R(\ii\omega)\,v_-\,\ee^{-\kappa r}\right)\mathbf{b}(r')^{\mathsf{T}}, & r < r',
\end{cases}
\label{eq:app_G_piecewise}
\end{equation}
where $\mathbf{a}(r')^{\mathsf{T}}$ and $\mathbf{b}(r')^{\mathsf{T}}$ are two-component row vectors.

The boundary reflection amplitude $R(\ii\omega)$ is fixed by the boundary projector.
Imposing 
\begin{equation*}
(P_\theta - \mathbb{I}_2)(v_+ + R v_-) = 0
\end{equation*}
at $r = 0$ with
\begin{equation}
P_\theta - \mathbb{I}_2 = \begin{pmatrix} -(1 + \sin\theta) & -\ii\cos\theta \\ +\ii\cos\theta & -(1 - \sin\theta) \end{pmatrix}
\end{equation}
yields a rank-one linear condition ($\det(P_\theta - \mathbb{I}_2) = 0$). Taking the first row gives
\begin{equation}
-(1+\sin\theta)\,\frac{\omega - \ii M}{\kappa}(1 - R) - \ii\cos\theta\,(1 + R) = 0,
\end{equation}
which solves cleanly for the reflection amplitude (defining $p \equiv 1 + \sin\theta$):
\begin{equation}
R(\ii\omega) = \frac{p\,\omega - \ii(p M - \kappa\cos\theta)}{p\,\omega - \ii(p M + \kappa\cos\theta)}.
\label{eq:app_R_clean}
\end{equation}
At $\theta=-\pi/2$, the first row used above vanishes and Eq.~\eqref{eq:app_R_clean} is read by continuity. The second row of the boundary condition gives $R(\ii\omega)=-1$ directly. Substituting that value yields the same limiting reflected trace below.

The normalization follows from the jump condition at $r = r'$.
Integrating Eq.~\eqref{eq:app_G_ode} across $r = r'$ imposes the jump discontinuity
\begin{equation}
\ii\sigma_1\left[G(r'+0^+, r'; \ii\omega) - G(r'-0^+, r'; \ii\omega)\right] = \mathbb{I}_2,
\label{eq:app_jump}
\end{equation}
which in matrix form reads
\begin{equation}
W \begin{pmatrix} \ee^{-\kappa r'}\bigl(\mathbf{a}^{\mathsf{T}} - R\,\mathbf{b}^{\mathsf{T}}\bigr) \\[0.3em] \ee^{+\kappa r'}\,\mathbf{b}^{\mathsf{T}} \end{pmatrix} = \mathbb{I}_2,
\qquad
W \equiv \ii\sigma_1 \begin{pmatrix} v_- & -v_+ \end{pmatrix}
= \ii\begin{pmatrix} 1 & -1 \\ -\dfrac{\omega - \ii M}{\kappa} & -\dfrac{\omega - \ii M}{\kappa} \end{pmatrix}.
\label{eq:app_jump_mat}
\end{equation}
Its exact inverse $X = W^{-1}$ is
\begin{equation}
X = \frac{1}{2}\begin{pmatrix} -\ii & +\dfrac{\ii\kappa}{\omega - \ii M} \\[0.7em] +\ii & +\dfrac{\ii\kappa}{\omega - \ii M} \end{pmatrix}
\equiv \begin{pmatrix} \mathbf{x}_0^{\mathsf{T}} \\ \mathbf{x}_1^{\mathsf{T}} \end{pmatrix}.
\label{eq:app_X_inv}
\end{equation}
From Eq.~\eqref{eq:app_jump_mat}, the row vectors are
\begin{equation}
\mathbf{b}^{\mathsf{T}} = \ee^{-\kappa r'}\mathbf{x}_1^{\mathsf{T}}, \qquad
\mathbf{a}^{\mathsf{T}} = \ee^{+\kappa r'}\mathbf{x}_0^{\mathsf{T}} + R\,\ee^{-\kappa r'}\mathbf{x}_1^{\mathsf{T}}.
\end{equation}
Evaluating Eq.~\eqref{eq:app_G_piecewise} in the coincident limit $r \to r' + 0^+$ cleanly separates the translationally invariant bulk Green's function from the exact boundary-reflected contribution:
\begin{equation}
G(r, r; \ii\omega) = \underbrace{v_-\,\mathbf{x}_0^{\mathsf{T}}}_{G_{\mathrm{free}}(r,r;\ii\omega)} + \underbrace{R(\ii\omega)\,\ee^{-2\kappa r}\,v_-\,\mathbf{x}_1^{\mathsf{T}}}_{G_{\mathrm{bnd}}(r,r;\ii\omega)}.
\label{eq:app_G_decomp}
\end{equation}

The coincident trace can now be projected onto its even-in-$\omega$ part.
Taking the $2\times 2$ Dirac trace of $v_-\,\mathbf{x}_1^{\mathsf{T}}$ using Eqs.~\eqref{eq:app_eigvecs} and \eqref{eq:app_X_inv} yields
\begin{equation}
\tr(v_-\,\mathbf{x}_1^{\mathsf{T}}) = \mathbf{x}_1^{\mathsf{T}} v_-
= \frac{\ii\left[\kappa^2 - (\omega - \ii M)^2\right]}{2\kappa(\omega - \ii M)} = -\frac{M}{\kappa},
\label{eq:app_tr_v_x1}
\end{equation}
which is purely real and even in $\omega$. Substituting Eqs.~\eqref{eq:app_R_clean} and \eqref{eq:app_tr_v_x1} into Eq.~\eqref{eq:app_G_decomp} and taking the real part gives
\begin{align}
\re\,\tr\,G_{\mathrm{bnd}}(r, r; \ii\omega)
&= -\frac{M}{\kappa}\,\ee^{-2\kappa r}\,\frac{\kappa^2\left(p^2 - \cos^2\theta\right)}{p^2\kappa^2 + 2 p M\kappa\cos\theta + \kappa^2\cos^2\theta}.
\label{eq:app_final_step}
\end{align}
Since $p = 1 + \sin\theta$, the numerator and denominator simplify through
\begin{equation*}
p^2 - \cos^2\theta = 2 p\sin\theta, \qquad p^2 + \cos^2\theta = 2 p.
\end{equation*}
Canceling the common factor $2 p\kappa$ yields Eq.~\eqref{eq:G_bnd_exact} directly:
\begin{equation}
\re\,\tr\,G_{\mathrm{bnd}}(r, r; \ii\omega) = -\frac{M\sin\theta}{\sqrt{M^2 + \omega^2} + M\cos\theta}\;\ee^{-2 r \sqrt{M^2 + \omega^2}}.
\label{eq:app_G_bnd_final}
\end{equation}
Integrating over $r \in [0,\infty)$ gives
\begin{equation}
\int_0^\infty \dd r\,\re\,\tr\,G_{\mathrm{bnd}}(r, r; \ii\omega) = -\frac{M\sin\theta}{2\left(M^2 + \omega^2 + M\cos\theta\sqrt{M^2+\omega^2}\right)},
\end{equation}
reproducing Eq.~\eqref{eq:theta_eff_exact} identically.

\section{Asymptotic Expansions of the Finite-Temperature Effective Angle}
\label{app:asymptotics}

Here we derive the exact analytic limits of the dimensionless static effective axion angle
\begin{equation}
\theta_{\eff}^{\stat}(\theta, x) = 2 x \sin\theta \sum_{n=0}^{\infty} \frac{1}{(2n+1)^2 + x^2 + x\cos\theta\sqrt{(2n+1)^2 + x^2}}, \qquad x = \frac{|m|}{\pi T},
\label{eq:app_theta_def}
\end{equation}
across all four asymptotic regimes used in the main text.

\subsection{Zero-Temperature Limit (\texorpdfstring{$x \to \infty$}{x -> infinity})}
For any fixed $\theta \in (-\pi, \pi)$ (so $1 + \cos\theta > 0$), define the smooth function 
\begin{equation*}
f_\theta(u) \equiv \bigl(u^2 + 1 + \cos\theta\sqrt{u^2 + 1}\bigr)^{-1}
\end{equation*}
on $u \in [0, \infty)$. Setting $u_n = (2n+1)/x$ with uniform mesh spacing $h = 2/x$, Eq.~\eqref{eq:app_theta_def} is precisely the midpoint Riemann sum
\begin{equation}
\theta_{\eff}^{\stat}(\theta, x) = \sin\theta \sum_{n=0}^{\infty} h\,f_\theta\!\left(\left(n + \tfrac{1}{2}\right)h\right).
\end{equation}
By the Euler--Maclaurin midpoint summation formula (since all odd derivatives $f_\theta^{(2k+1)}(0) = 0$ vanish because $f_\theta(u)$ is an even smooth function of $u$), all power-law corrections $h^{2k}$ vanish identically. Thus the approach to the zero-temperature limit is \emph{exponentially fast} for any fixed $\theta \in (-\pi,\pi)$:
\begin{equation}
\theta_{\eff}^{\stat}(\theta, x) = \sin\theta \int_0^\infty \dd u\,f_\theta(u) + \mathcal{O}\!\left(\ee^{-\Delta(\theta)/T}\right) = \theta + \mathcal{O}\!\left(\ee^{-\Delta(\theta)/T}\right),
\label{eq:app_zeroT_exp}
\end{equation}
The corresponding gap scales are
\begin{equation*}
\begin{aligned}
\Delta(\theta) &= |m| &&\text{for } \cos\theta \ge 0, \\
\Delta(\theta) &= |m||\sin\theta| &&\text{for } \cos\theta < 0.
\end{aligned}
\end{equation*}
The former case has no bound state; the latter is governed by the pole of $f_\theta(u)$ closest to the real axis, located at $u = \pm\ii|\sin\theta|$.

\subsection{Exact Closed Form at \texorpdfstring{$\theta = \pi/2$}{theta = pi/2}}
At $\theta = \pi/2$, Eq.~\eqref{eq:app_theta_def} reduces to the Mittag--Leffler expansion of $\tanh$:
\begin{equation}
\theta_{\eff}^{\stat}\!\left(\frac{\pi}{2}, x\right) = 2x \sum_{n=0}^{\infty} \frac{1}{(2n+1)^2 + x^2} = \frac{\pi}{2}\tanh\!\left(\frac{|m|}{2T}\right).
\label{eq:app_pi_2}
\end{equation}

\subsection{Mid-Gap Bound-State Regime Near \texorpdfstring{$\theta = \pi$}{theta = pi}}
Write $\theta = \pi - \epsilon$ with $0 < |\epsilon| \ll 1$ and $x \gg 1$ while keeping the mid-gap ratio 
\begin{equation*}
\eta \equiv x\epsilon \simeq |m|\sin\theta/(\pi T)
\end{equation*}
arbitrary. We split the sum in Eq.~\eqref{eq:app_theta_def} at an intermediate cutoff $1 \ll N \ll x$.
For the low Matsubara modes, $2n+1 \ll x$, expanding the denominator for $2n+1 \ll x$ and $\epsilon \ll 1$ gives
\begin{equation}
(2n+1)^2 + x^2 + x\cos\theta\sqrt{(2n+1)^2 + x^2} = \frac{(2n+1)^2 + (x\epsilon)^2}{2}\left[1 + \mathcal{O}\!\left(\frac{n^2}{x^2}, \epsilon^2\right)\right].
\end{equation}
Extending this leading sum to $n = \infty$ (up to a tail of order $\epsilon x / N$) gives
\begin{equation}
4 x\epsilon \sum_{n=0}^{\infty}\frac{1}{(2n+1)^2 + (x\epsilon)^2} = \pi\tanh\!\left(\frac{|m|\sin\theta}{2T}\right).
\end{equation}
For the high Matsubara modes, $2n+1 \gtrsim x$, subtracting the tail of the bound-state term from the exact sum and converting to the continuum integral $u = (2n+1)/x$ yields the continuum remainder
\begin{equation}
\epsilon\int_0^\infty \dd u\left[\frac{1}{u^2 + 1 - \sqrt{u^2+1}} - \frac{2}{u^2}\right]
= \epsilon\int_0^\infty \frac{\dd u}{u^2}\left(\frac{1}{\sqrt{u^2+1}} - 1\right) = -\epsilon.
\end{equation}

Combining both contributions gives the exact asymptotic expansion \eqref{eq:midgap_ti_law}:
\begin{equation}
\theta_{\eff}^{\stat}(\pi - \epsilon, x) = \pi\tanh\!\left(\frac{\pi x\epsilon}{2}\right) - \epsilon + \mathcal{O}\!\left(\epsilon\,\ee^{-\pi x}, \epsilon^3\right),
\end{equation}
which matches both the exact $T\to 0$ limit ($\pi - \epsilon = \theta$) for $x\epsilon \gg 1$ and the mid-gap $\sin\theta$ law $\frac{\pi|m|}{2T}\sin\theta$ for $x\epsilon \ll 1 \ll x$.

\subsection{High-Temperature Expansion (\texorpdfstring{$x \ll 1$}{x << 1})}
For $x = |m|/(\pi T) \ll 1$, expanding each summand of Eq.~\eqref{eq:app_theta_def} in powers of $x$ gives
\begin{equation}
\frac{1}{(2n+1)^2 + x^2 + x\cos\theta\sqrt{(2n+1)^2 + x^2}}
= \frac{1}{(2n+1)^2}\left[1 - \frac{x\cos\theta}{2n+1} - \frac{x^2\sin^2\theta}{(2n+1)^2} + \mathcal{O}(x^3)\right].
\end{equation}
Summing term-by-term via the odd-integer zeta sums 
\begin{equation*}
\sum_{n=0}^{\infty}(2n+1)^{-s} = (1 - 2^{-s})\zeta(s)
\end{equation*}
produces the exact high-temperature expansion
\begin{equation}
\theta_{\eff}^{\stat}(\theta, T) = \frac{\pi|m|}{4 T}\sin\theta - \frac{7\zeta(3)}{4\pi^2}\left(\frac{|m|}{T}\right)^2\sin\theta\cos\theta - \frac{\pi}{48}\left(\frac{|m|}{T}\right)^3\sin^3\theta + \mathcal{O}\!\left(\frac{|m|^4}{T^4}\right).
\label{eq:app_highT_series}
\end{equation}

\section{The 4D Bulk One-Loop Triangle Diagram and the Euclidean Electric Landau-Level Resolution}
\label{app:bulk_triangle}

In this appendix we evaluate explicitly the static one-loop bulk response 
\begin{equation*}
\partial\mathcal{L}_{\eff, E}^{(F\tilde{F})}/\partial\theta
\end{equation*}
of Section~\ref{sec:smooth_bulk_wall} and verify the Euclidean electric Landau-level resolution of the Fujikawa $T$-independence paradox.

\subsection{Exact Evaluation of the Static 3-Point Diagram}
Expand the Euclidean effective action 
\begin{equation*}
\Gamma_{\eff}[A; M] = -\Tr\ln(\slashed{D}_E + M)
\end{equation*}
in powers of the background perturbations 
\begin{equation*}
V = \ii e\gamma_\mu^E A_\mu + \delta M,
\end{equation*} where 
\begin{equation*}
\delta M = (\partial_\theta M)\delta\theta = (-m_5 + \ii m_4\gamma_5^E)\delta\theta:
\end{equation*}
\begin{equation}
\Gamma_{\eff}^{(3)} = -\frac{1}{3}\Tr\left[(S_0 V)^3\right], \qquad S_0(k) = (\ii\slashed{k} + M)^{-1} = \frac{-\ii\slashed{k} + M^\dagger}{k^2 + |m|^2},
\end{equation}
where the Euclidean four-momentum and conjugate mass obey
\begin{equation*}
\begin{gathered}
k = (\mathbf{k}, \omega_n), \qquad k^2 = \mathbf{k}^2 + \omega_n^2, \\
M^\dagger = m_4 - \ii m_5\gamma_5^E.
\end{gathered}
\end{equation*}
To isolate the static coefficient of $\epsilon_{4123} F_{14} F_{23} \delta\theta$ (i.e.\ $E_1 B_1 \delta\theta$), set the external momenta of $A_4(\mathbf{p}_1)$ and $A_3(\mathbf{p}_2)$ to
\begin{equation*}
p_1 = (p_{1x}, 0, 0, 0), \qquad p_2 = (0, p_{2y}, 0, 0),
\end{equation*}
with zero external Matsubara frequencies and momentum conservation at the $\delta M$ vertex,
\begin{equation*}
p_{1,4} = p_{2,4} = 0, \qquad q = -p_1 - p_2.
\end{equation*}
The two triangle orderings contribute the integrand
\begin{equation}
\mathcal{I}(k; p_1, p_2) = \tr\!\left[S_0(k)\,\partial_\theta M\,S_0(k - p_1 - p_2)\,\gamma_4^E\,S_0(k - p_2)\,\gamma_3^E\right] + \left\{(p_1,\gamma_4^E) \leftrightarrow (p_2,\gamma_3^E)\right\}.
\label{eq:app_tri_integrand}
\end{equation}
Differentiating $\mathcal{I}(k; p_1, p_2)$ with respect to $p_{1x}$ and $p_{2y}$ at $p_{1x} = p_{2y} = 0$ and symmetrizing over the signs of $(k_1, k_2, k_3)$ (odd powers of $k_i$ vanish upon spatial integration) yields the compact result (verified symbolically):
\begin{equation}
\left.\frac{\partial^2 \mathcal{I}_{\mathrm{even}}(k; p_1, p_2)}{\partial p_{1x}\,\partial p_{2y}}\right|_{p_1=p_2=0}
= \frac{+8\ii\,(m_4^2 + m_5^2)}{\left(\omega_n^2 + \mathbf{k}^2 + m_4^2 + m_5^2\right)^3}.
\label{eq:app_tri_exact}
\end{equation}
All individual dependence on $m_4$ and $m_5$ collapses strictly into $|m|^2 = m_4^2 + m_5^2$, independent of $\theta$. Accounting for the vertex factors $(\ii e)^2 = -e^2$ and matching to 
\begin{equation*}
\epsilon_{\mu\nu\rho\sigma}F_{\mu\nu}F_{\rho\sigma} = 8 E_1 B_1 + \dots
\end{equation*}
yields Eqs.~\eqref{eq:bulk_1loop_res}--\eqref{eq:G_bulk_exact}:
\begin{equation}
\begin{aligned}
\frac{\partial\theta_{\eff}^{\bulk}(T)}{\partial\theta}
&= 32\pi^2 |m|^2\,T\sum_{n=-\infty}^{\infty}\int\frac{\dd^3k}{(2\pi)^3}\frac{1}{(\omega_n^2 + \mathbf{k}^2 + |m|^2)^3} \\
&= 2 y^2 \sum_{n=0}^{\infty}\frac{1}{\left[(2n+1)^2 + y^2\right]^{3/2}}, \qquad y = \frac{|m|}{\pi T}.
\end{aligned}
\end{equation}

\subsection{Euclidean Electric Landau Levels and Exact \texorpdfstring{$T$}{T}-Independence of the Global Index}
For comparison with the perturbative expansion above, consider a strictly uniform Euclidean field background on $S^1_\beta \times \mathbb{R}^3$,
\begin{equation*}
F_{12} = B_3 > 0, \qquad F_{34} = -E_3, \qquad F_{43} = E_3 > 0,
\end{equation*}
in the gauge
\begin{equation*}
A_2 = B_3 x_1, \qquad A_4 = -E_3 x_3.
\end{equation*}
The squared Euclidean Dirac operator is
\begin{equation}
-\slashed{D}_E^2 = \left(-D_1^2 - D_2^2 + e B_3\,\Sigma_{12}\right) + \left(-D_3^2 - D_4^2 - e E_3\,\Sigma_{34}\right),
\end{equation}
where the two matrices
\begin{equation*}
\begin{aligned}
\Sigma_{12} &= -\ii\gamma_1^E\gamma_2^E,\\[0.4em]
\Sigma_{34} &= -\ii\gamma_3^E\gamma_4^E
\end{aligned}
\end{equation*}
commute, square to $\mathbb{I}_4$, and satisfy 
\begin{equation*}
\Sigma_{12}\Sigma_{34} = -\gamma_1^E\gamma_2^E\gamma_3^E\gamma_4^E = +\gamma_5^E.
\end{equation*}
Fourier expansion in Euclidean time $\tau \in [0,\beta]$ with antiperiodic boundary conditions gives
\begin{equation*}
\psi(\tau+\beta) = -\psi(\tau), \qquad D_4 \to \ii(\omega_n - e E_3 x_3).
\end{equation*}
The $(3,4)$ orbital operator therefore becomes a shifted harmonic oscillator for every Matsubara index $n \in \mathbb{Z}$:
\begin{equation}
-D_3^2 - D_4^2 = -\frac{\partial^2}{\partial x_3^2} + (e E_3)^2\left(x_3 - x_0^{(n)}\right)^2, \qquad x_0^{(n)} = \frac{(2n+1)\pi T}{e E_3}.
\label{eq:app_eucl_ho}
\end{equation}
Its eigenvalues are $(2k_E + 1)e E_3$ ($k_E = 0,1,2,\dots$), strictly independent of $n$ and $T$. Meanwhile, in the $(1,2)$ plane, $-D_1^2 - D_2^2$ has Landau levels $(2k_B + 1)e B_3$ with area degeneracy $\frac{e B_3}{2\pi}$. Every excited state with $(k_B, k_E) \neq (0,0)$ or non-aligned spin cancels in 
\begin{equation*}
\Tr[\ii\gamma_5^E |m|^2(-\slashed{D}_E^2 + |m|^2)^{-1}]
\end{equation*}
between opposite chiralities $\gamma_5^E = \pm 1$. Only the zero modes ($k_B = k_E = 0$, $\Sigma_{12} = -1$, $\Sigma_{34} = +1$, hence $\gamma_5^E = -1$) survive, with $-\slashed{D}_E^2 = 0$. On the noncompact $x_3$ axis the guiding-center density is
\begin{equation*}
\lim_{L_3\to\infty}\frac{N_3}{L_3}=\frac{eE_3}{2\pi T}.
\end{equation*}
The count in a finite window has endpoint corrections. Alternatively, a compact $(\tau,x_3)$ torus with the appropriate gauge transition functions and quantized flux $eE_3\beta L_3=2\pi N_E$ has exactly $N_E$ states per electric Landau level. Thus the trace per unit Euclidean four-volume in the thermodynamic limit, or on the flux-quantized torus, is
\begin{equation}
\frac{1}{\beta L_1 L_2 L_3}\Tr\!\left[\ii\gamma_5^E |m|^2 (-\slashed{D}_E^2 + |m|^2)^{-1}\right]
= -\ii\,\frac{1}{\beta L_3}\left(\frac{e B_3}{2\pi}\right)\left(L_3\frac{e E_3}{2\pi T}\right)
= -\ii\,\frac{e^2 E_3 B_3}{4\pi^2},
\end{equation}
giving 
\begin{equation*}
\partial_\theta\mathcal{L}_{\eff, E} = +\ii\frac{e^2 E_3 B_3}{4\pi^2} = -\ii\frac{e^2}{32\pi^2}\epsilon_{\mu\nu\rho\sigma}F_{\mu\nu}F_{\rho\sigma}
\end{equation*}
since
\begin{equation*}
\epsilon_{\mu\nu\rho\sigma}F_{\mu\nu}F_{\rho\sigma} = 8 F_{12}F_{34} = -8 E_3 B_3
\end{equation*}
matching Eq.~\eqref{eq:bulk_1loop_res} at $T = 0$ because $\beta T=1$ cancels temperature identically. The electric-Landau-level density is obtained with the spatial thermodynamic limit taken before the weak-field limit; a large counting window requires $eE_3L_3\gg T$. Static linear response instead expands in a weak field at fixed nonzero spatial wavevector before taking the long-wavelength limit. These different limits account for the temperature-independent index density and the thermally suppressed factor $G(|m|/T)$.

\section{Non-Commuting Limits of the \texorpdfstring{$(2+1)$D}{(2+1)D} Polarization Tensor and the Thermal Hall Integral}
\label{app:pol_2d}

Consider the single $(2+1)$-dimensional surface Dirac cone of Eq.~\eqref{eq:H_surf_exact},
\begin{equation*}
H_{\surf}=k_x\sigma_2-k_y\sigma_1+m_s\sigma_3,
\qquad m_s=-m_5=-|m|\sin\theta.
\end{equation*}
Multiplying $\ii\partial_t-H_{\surf}$ from the left by $\sigma_3$ and rotating to Euclidean time $\tau=\ii t$ yields
\begin{equation*}
D_{3\mathrm D}=\gamma_a^E(\partial_a+\ii eA_a)+m_s,
\qquad a\in\{1,2,3\},\quad x_3=\tau.
\end{equation*}
The Euclidean matrices and their trace identity are
\begin{equation*}
\begin{aligned}
(\gamma_1^E,\gamma_2^E,\gamma_3^E)&=(-\sigma_1,-\sigma_2,+\sigma_3),\\
\tr(\gamma_a^E\gamma_b^E\gamma_c^E)&=2\ii\epsilon_{abc}.
\end{aligned}
\end{equation*}
The one-loop photon polarization tensor is
\begin{equation}
\Pi_{ab}(p; T) = -e^2 T\sum_{n=-\infty}^{\infty}\int\frac{\dd^2k}{(2\pi)^2}\,\tr\!\left[\gamma_a^E S(k)\gamma_b^E S(k + p)\right], \qquad
S(k) = \frac{-\ii k_c\gamma_c^E + m_s}{k^2 + m_s^2}.
\end{equation}
Isolating the parity-odd trace (one factor of $m_s$ and one factor of $-\ii k_c\gamma_c^E$) yields
\begin{align}
\tr_{\mathrm{odd}} &= -\ii m_s\left[k_c\,\tr(\gamma_a^E\gamma_c^E\gamma_b^E) + (k_c + p_c)\,\tr(\gamma_a^E\gamma_b^E\gamma_c^E)\right] \nonumber\\
&= -\ii m_s\left[-2\ii\epsilon_{abc} k_c + 2\ii\epsilon_{abc}(k_c + p_c)\right] = 2 m_s\,\epsilon_{abc}\,p_c,
\end{align}
which gives Eq.~\eqref{eq:Pi_odd_2d}. The Euclidean source convention follows from
\begin{equation*}
A_3^E = -\ii A_0, \qquad L_M \supset -A_0\rho, \qquad S_E \supset +\ii\int A_3^E\rho.
\end{equation*}
With this convention, the quadratic parity-odd effective action yields
\begin{equation*}
\langle\rho\rangle = \frac{1}{\ii}\frac{\delta\Gamma_E^{(2)}}{\delta A_3^E} = -2 e^2 m_s B_z \int\frac{\dd^2k}{(2\pi)^2} S_{\mathrm{Mats}}(\mathbf{k}; p)
\end{equation*}
in the static limit, carrying the sign $-\sgn(m_s) = +\sgn(m_5)$ consistent with Section~\ref{sec:exact_duality}. Let 
\begin{equation*}
E_k \equiv \sqrt{\mathbf{k}^2 + m_5^2}
\end{equation*}
and evaluate the Matsubara sum $S_{\mathrm{Mats}}(\mathbf{k}; p)$ in the two non-commuting low-momentum limits:

In the static limit, $p_3=0$ is imposed before $\mathbf p\to0$. The Matsubara sum is
\begin{equation}
\begin{aligned}
S_{\mathrm{stat}}(E_k) &= T\sum_{n=-\infty}^{\infty}\frac{1}{(\omega_n^2 + E_k^2)^2}
= -\frac{\partial}{\partial(E_k^2)}\!\left[\frac{1}{2 E_k}\tanh\!\left(\frac{\beta E_k}{2}\right)\right] \\
&= \frac{\tanh(\beta E_k/2)}{4 E_k^3} - \frac{\beta\,\operatorname{sech}^2(\beta E_k/2)}{8 E_k^2}.
\end{aligned}
\label{eq:app_S_stat}
\end{equation}
With the radial measure
\begin{equation*}
\frac{\dd^2k}{(2\pi)^2} = \frac{\dd(E_k^2)}{4\pi}
\end{equation*}
the integral of Eq.~\eqref{eq:app_S_stat} reduces to an exact total derivative:
\begin{equation}
\int_{|m_5|}^{\infty}\frac{\dd(E^2)}{4\pi}\left(-\frac{\dd}{\dd(E^2)}\left[\frac{\tanh(\beta E/2)}{2 E}\right]\right)
= \frac{\tanh(\beta|m_5|/2)}{8\pi|m_5|}.
\end{equation}
Multiplying by $-2 e^2 m_s = +2 e^2 m_5$ directly reproduces Eq.~\eqref{eq:sigma_stat_2d}.

For the homogeneous or DC limit, the spatial momentum is first set to $\mathbf p=0$. The frequency continuation is 
\begin{equation*}
p_3 = \Omega_m = 2\pi m T \to -\ii\omega,
\end{equation*} followed by $\omega \to 0$.
Evaluating the Matsubara sum at finite bosonic frequency $\Omega_m$ by contour integration with weight $-\frac{1}{2}\tanh(\beta z / 2)$ picks up the four simple poles
\begin{equation*}
z = \pm E_k, \pm E_k - \ii\Omega_m.
\end{equation*}
Summing these contributions and continuing analytically through $\ii\Omega_m \to \omega + \ii 0^+$ gives
\begin{equation}
S_{\mathrm{hom}}(E_k; \omega) = \frac{\tanh(\beta E_k / 2)}{E_k(4 E_k^2 - \omega^2)}
\;\xrightarrow{\;\omega \to 0\;}\; \frac{\tanh(\beta E_k / 2)}{4 E_k^3}.
\label{eq:app_S_hom}
\end{equation}
Notice that Eq.~\eqref{eq:app_S_hom} lacks the intraband-like derivative term present in Eq.~\eqref{eq:app_S_stat}. Multiplying by $+2 e^2 m_5$ and integrating over 
\begin{equation*}
\frac{\dd^2k}{(2\pi)^2} = \frac{E\,\dd E}{2\pi}
\end{equation*}
yields Eq.~\eqref{eq:sigma_dc_2d}:
\begin{equation}
\sigma_{xy}^{\mathrm{hom}}(T) = \frac{e^2}{2h}\int_{|m_5|}^{\infty}\frac{m_5\,\dd E}{E^2}\tanh\!\left(\frac{E}{2T}\right).
\end{equation}

Finally, to verify equivalence with the Mott-energy representation used in Section~\ref{sec:thermal_hall_finiteT}, substitute Eq.~\eqref{eq:sigma0_eps} into 
\begin{equation*}
\sigma_{xy}^{\mathrm{hom}}(T) = \int_{-\infty}^{\infty}\dd\varepsilon\,(-\partial_\varepsilon f)\sigma_{xy}^{(0)}(\varepsilon)
\end{equation*}
and integrate by parts on $[|m_5|,\infty)$:
\begin{align}
&\int_0^{|m_5|}\dd\varepsilon\,\frac{\dd}{\dd\varepsilon}\!\left[\tanh\frac{\varepsilon}{2T}\right]\sgn(m_5)
+ \int_{|m_5|}^{\infty}\dd\varepsilon\,\frac{\dd}{\dd\varepsilon}\!\left[\tanh\frac{\varepsilon}{2T}\right]\frac{m_5}{\varepsilon} \nonumber\\
&\qquad = \sgn(m_5)\tanh\frac{|m_5|}{2T} + \left[\frac{m_5}{\varepsilon}\tanh\frac{\varepsilon}{2T}\right]_{|m_5|}^{\infty} + \int_{|m_5|}^{\infty}\frac{m_5\,\dd\varepsilon}{\varepsilon^2}\tanh\frac{\varepsilon}{2T} \nonumber\\
&\qquad = \int_{|m_5|}^{\infty}\frac{m_5\,\dd\varepsilon}{\varepsilon^2}\tanh\frac{\varepsilon}{2T},
\end{align}
confirming exact agreement. For the thermal Hall conductivity \eqref{eq:kappa_exact_surface}, the elementary integrals
\begin{equation}
\int_0^\infty \frac{u^2\,\dd u}{4\cosh^2(u/2)} = \frac{\pi^2}{6}, \qquad
\int_0^\infty \frac{u\,\dd u}{4\cosh^2(u/2)} = \ln 2,
\end{equation}
directly yield the quantized low-temperature limit \eqref{eq:kappa_asymp_low} and the temperature-independent mid-gap plateau \eqref{eq:kappa_plateau}.

\section{Exact Derivative Formula for the Cubic Wilson--Dirac Lattice Axion Angle}
\label{app:lattice_cs}

For a four-band insulator with five-component Dirac Hamiltonian 
\begin{equation*}
H_{\mathrm{lat}}(\mathbf{k}) = \sum_{a=1}^{5} d_a(\mathbf{k})\Gamma_a
\end{equation*}
(Eq.~\eqref{eq:wilson_dirac_H}), the two occupied valence bands ($E_-(\mathbf{k}) = -|d(\mathbf{k})|$) are doubly degenerate at every $\mathbf{k}$ and carry an $\mathrm{SU}(2)$ non-Abelian Berry connection 
\begin{equation*}
\mathcal{A}_i^{\alpha\beta}(\mathbf{k}) = +\ii\langle u_\alpha(\mathbf{k})|\partial_{k_i}u_\beta(\mathbf{k})\rangle
\end{equation*}
($\alpha,\beta\in\{1,2\}$). With the Brillouin-zone orientation $\epsilon^{k_xk_yk_z}=+1$, the bulk axion angle is defined modulo $2\pi$ by the Chern--Simons integral \cite{QiHughesZhang2008,EssinMooreVanderbilt2009,EssinTurnerMooreVanderbilt2010}:
\begin{equation}
\theta_{\BZ} = -\frac{1}{4\pi}\int_{\mathrm{BZ}}\dd^3k\;\epsilon^{ijk}\,\tr\!\left(\mathcal{A}_i\partial_{k_j}\mathcal{A}_k - \frac{2\ii}{3}\mathcal{A}_i\mathcal{A}_j\mathcal{A}_k\right).
\label{eq:app_CS_BZ}
\end{equation}
For a smooth gapped path $H_{\mathrm{lat}}(\mathbf{k};\lambda)$, orient the extended parameter space by $\dd\lambda\wedge\dd k_x\wedge\dd k_y\wedge\dd k_z$, so that $\epsilon^{\lambda k_xk_yk_z}=+1$. The derivative of the Chern--Simons integral is then
\begin{equation}
\frac{\partial\theta_{\BZ}}{\partial\lambda} = -\frac{1}{16\pi}\int_{\mathrm{BZ}}\dd^3k\;\epsilon^{\mu\nu\rho\sigma}\,\tr\!\left(\mathcal{F}_{\mu\nu}\mathcal{F}_{\rho\sigma}\right),
\qquad \mu,\nu,\rho,\sigma \in \{\lambda,k_x,k_y,k_z\},
\end{equation}
where 
\begin{equation*}
\mathcal{F}_{\mu\nu} = \partial_\mu\mathcal{A}_\nu - \partial_\nu\mathcal{A}_\mu - \ii[\mathcal{A}_\mu, \mathcal{A}_\nu].
\end{equation*}
The connection convention above gives $\mathcal F=\dd\mathcal A-\ii\mathcal A\wedge\mathcal A$, with the Chern--Simons exterior derivative $\tr(\mathcal F\wedge\mathcal F)$. Using the occupied-band projector
\begin{equation*}
P_-(\mathbf{k}) = \frac{1}{2}\bigl(\mathbb{I}_4 - \hat{d}_a(\mathbf{k})\Gamma_a\bigr)
\end{equation*}
(with unit vector $\hat{d}_a = d_a / |d|$), the trace identities
\begin{equation}
\tr(\mathcal{F}_{\mu\nu}\mathcal{F}_{\rho\sigma}) = -\tr\!\left(P_-[\partial_\mu P_-, \partial_\nu P_-][\partial_\rho P_-, \partial_\sigma P_-]\right), \qquad
\tr(\Gamma_a\Gamma_b\Gamma_c\Gamma_d\Gamma_e) = -4\,\epsilon_{abcde},
\end{equation}
with $\epsilon_{12345}=+1$, reduce the integral to the $S^4$ Jacobian pullback \eqref{eq:dtheta_bz_formula}:
\begin{equation}
\frac{\partial\theta_{\BZ}}{\partial\lambda} = -\frac{3}{4\pi}\int_{\mathrm{BZ}}\frac{\dd^3k}{|d(\mathbf{k})|^5}\,\epsilon^{abcde}\,d_a(\mathbf{k})\,\frac{\partial d_b}{\partial k_x}\,\frac{\partial d_c}{\partial k_y}\,\frac{\partial d_d}{\partial k_z}\,\frac{\partial d_e}{\partial\lambda}.
\end{equation}
For a single continuum Dirac fermion 
\begin{equation*}
d = (k_x, k_y, k_z, |m|\cos\lambda, |m|\sin\lambda),
\end{equation*} the $5\times 5$ determinant evaluates to 
\begin{equation*}
\det(d, \partial_{k_x}d, \partial_{k_y}d, \partial_{k_z}d, \partial_\lambda d) = -|m|^2,
\end{equation*} so 
\begin{equation*}
\partial\theta/\partial\lambda = (-\frac{3}{4\pi})(-\frac{4\pi}{3}) = +1
\end{equation*}
identically, confirming both the sign and the normalization factor $-\frac{3}{4\pi}$.

For the cubic Wilson--Dirac model \eqref{eq:wilson_dirac_H}, the mass parameterization with $\lambda = \theta_0$ is
\begin{equation*}
m_4(\theta_0) = m_0 + M\cos\theta_0, \qquad m_5(\theta_0) = M\sin\theta_0.
\end{equation*}
Expanding the negated $5\times 5$ determinant along its fifth column yields the explicit closed integrand used to compute Fig.~\ref{fig:wilson_dirac}:
\begin{align}
-\det\!\left(d, \partial_{k_x}d, \partial_{k_y}d, \partial_{k_z}d, \partial_{\theta_0}d\right)
&= M^2 t^3 \sin^2\theta_0\,\cos k_x\cos k_y\cos k_z \nonumber\\
&\quad + M t^3\cos\theta_0\,\Bigl[d_4(\mathbf{k})\cos k_x\cos k_y\cos k_z - r\bigl(\sin^2 k_x\cos k_y\cos k_z \nonumber\\
&\qquad\qquad\qquad + \cos k_x\sin^2 k_y\cos k_z + \cos k_x\cos k_y\sin^2 k_z\bigr)\Bigr].
\label{eq:app_lattice_det}
\end{align}
At any TRIM $\mathbf{k}_\Lambda \in \{0,\pi\}^3$, $\sin k_j = 0$ and 
\begin{equation*}
\cos k_x\cos k_y\cos k_z = (-1)^{n_\Lambda},
\end{equation*} directly explaining the alternating valley chiralities $\chi_\Lambda = (-1)^{n_\Lambda}$ in Eq.~\eqref{eq:eight_trim_sum} and the quantized integer-$\pi$ jumps at $M/r = 2, 4, 6$ seen in Fig.~\ref{fig:wilson_dirac}(a).

\end{document}